\documentclass[a4paper,UKenglish]{lipics-v2021}
\hideLIPIcs
\nolinenumbers
\title{Dimension and the Complexity of VASS Reachability}
\titlerunning{Dimension and the Complexity of VASS Reachability}
\author{Xukun Wang}{School of Mathematical Sciences, Soochow University, Suzhou 215006, China}{xukunwang@suda.edu.cn}{}{}
\author{Hu Tan}{Academy of Mathematics and Systems Science, Chinese Academy of Sciences, Beijing 100190, China}{tanhu2020@amss.ac.cn}{}{}
\authorrunning{X. Wang and H. Tan}
\AtBeginDocument{\hypersetup{pdfsubject={Dimension, witness length and complexity of VASS reachability}}}
\newcommand{\N}{\mathbb N}
\newcommand{\Z}{\mathbb Z}
\newcommand{\R}{\mathbb R}
\newcommand{\one}{\mathbf{1}}
\newcommand{\reach}{\xrightarrow{*}}
\DeclareMathOperator{\eff}{eff}
\newcommand{\binsize}{\lvert\mathcal V\rvert_2}
\newcommand{\unarysize}{\lvert\mathcal V\rvert_1}
\begin{document}
\maketitle
\begin{abstract}
We prove that reachability in binary vector addition systems with states (VASS) is PSPACE-complete in dimension three and belongs to EXPSPACE in dimension four. With three counters, a run of length and peak at most $(1+B)2^{O(s)}$ suffices, where $s$ is the binary system size and $B$ the largest endpoint coordinate. One family attains both bounds up to a constant in the exponent. With four counters, doubly exponential length is sufficient and sometimes necessary, but for each fixed system a polynomial in $B$ suffices for both length and peak.

We choose counter vectors jointly at all crossings between strongly connected components (SCCs). The route rank, which tracks how the flow equations constrain entry vectors modulo local cycle spaces, unifies our decision upper bounds. With arbitrarily many counters, reachability is PSPACE-complete if all cycle effects span at most three dimensions and in EXPSPACE if they span at most four. Imposing the latter bound separately in each SCC gives TOWER-completeness, with hardness already known.

For fixed $d\ge5$ we improve the upper bound for $d$-VASS reachability from $\mathcal F_d$ to $\mathcal F_{d-2}$ in the fast-growing hierarchy. We prove EXPSPACE-hardness with five counters, TOWER-hardness with six, and $\mathcal F_k$-hardness with $2k+1$ counters for fixed $k\ge4$. The last two bounds hold with unit updates.
\end{abstract}

\section{Introduction}\label{sec:intro}
A vector addition system with states (VASS) has a finite control graph and $d$ nonnegative integer counters. Each edge adds an integer vector, provided no counter becomes negative. There are no zero tests. Reachability asks whether a run can take one given configuration (a state and a counter vector) to another exactly. How does $d$ affect the length of a shortest such run and the complexity of deciding whether one exists?

Czerwi{\'n}ski et al.~\cite[Theorem~11 and Section~6]{CLLLM20} constructed binary $4$-VASS with doubly exponential shortest runs and asked whether three counters could already force such lengths. We prove that they cannot. Yet in their construction the cycle effects within each strongly connected component (SCC) span at most \emph{three} dimensions~\cite[p.~177:4]{CGOSZ26}. A single exponential suffices if the cycle effects of \emph{all} components together span at most three dimensions.

What does the local dimension miss? Suppose a run enters an SCC at state $q$ with vector $X$. On every return to $q$ the vector lies in $X+V$, where $V$ is the span of the cycle effects in that SCC. But changing what the preceding components supply can change the translate $X+V$ itself. Our \emph{route rank} counts one extra dimension for this visit precisely when the flow equations for the whole route allow $X$ to vary without bound modulo $V$.

\phantomsection\label{sec:results}
\paragraph*{Three and four counters} We can prescribe the \emph{route} of the run: the sequence of SCCs it visits and the edge it uses to cross from each to the next. A route is feasible if some run from the source $p(u)$ to the target $q(v)$ follows it. Write $\binsize$ for the binary size of the system $\mathcal V$ alone, $n$ for the total binary input length and $B=\max\{\|u\|_\infty,\|v\|_\infty\}$. The peak of a run is the largest counter value along it, including both endpoints.

\begin{theorem}\label{thm:low}
There are an absolute constant $c$ and a polynomial $P$ such that, for $d\in\{3,4\}$, every feasible route from $p(u)$ to $q(v)$ in a binary $d$-VASS $\mathcal V$ admits a run $\rho$ with
\[
 \max\{|\rho|,\operatorname{peak}(\rho)\}\le
 \begin{cases}
   (1+B)2^{c\binsize} & d=3,\\
   (2+B)^{2^{P(\binsize)}} & d=4.
 \end{cases}
\]
Neither exponential height can be lowered, even for length alone as a function of $n$.
\end{theorem}

For three counters both factors are necessary together. Start at $(B,0,0)$ and take a single edge adding $e_1$. Give the next state a loop $-e_1+2^m e_2$ and a zero edge to the target state, whose only loop is $-e_2$. Reaching zero forces $B+1$ and $(B+1)2^m$ iterations respectively, with peak $(B+1)2^m$. The system takes $O(1+m)$ bits. By Theorem~\ref{thm:low} and~\cite[Theorem~11]{CLLLM20}, four is the least dimension admitting doubly exponential shortest runs.

\begin{corollary}\label{cor:pspace}
Under binary encoding, reachability is PSPACE-complete for $3$-VASS and belongs to EXPSPACE for $4$-VASS.
\end{corollary}

For any fixed three- or four-counter system, bounded search uses nondeterministic space $O(\log(2+B))$. Doubly exponential length alone does not imply EXPSPACE-hardness.

\paragraph*{Higher fixed dimensions} Fu, Yang and Zheng~\cite[Theorem~6.5]{FYZ24} proved an $\mathcal F_d$ upper bound for fixed $d\ge3$. In the other direction, Czerwi{\'n}ski and Orlikowski~\cite[arXiv version, Theorems~2--4]{CO22} proved PSPACE-hardness for unary $5$-VASS, EXPSPACE-hardness for binary $6$-VASS and TOWER-hardness for unary $8$-VASS. Czerwi{\'n}ski et al.~\cite[Theorem~1]{CLLMO24} proved $\mathcal F_k$-hardness with $2k+3$ counters. We use the hierarchy and reductions of Section~\ref{sec:fg}, with $\mathcal F_3=\mathsf{TOWER}$.

\begin{theorem}\label{thm:fixed}
For each fixed $d\ge5$, binary $d$-VASS reachability belongs to $\mathcal F_{d-2}$. The following lower bounds hold with both endpoint vectors zero:
\begin{enumerate}[(i)]
\item Binary $5$-VASS reachability is EXPSPACE-hard.
\item Unary $6$-VASS reachability is TOWER-hard.
\item For each fixed $k\ge4$, unary $(2k+1)$-VASS reachability is $\mathcal F_k$-hard.
\end{enumerate}
In \textup{(ii)} and \textup{(iii)} all updates can be taken to be signed coordinate units.
\end{theorem}

\paragraph*{Global and local cycle spaces} The \emph{geometric dimension} $g$ is the dimension of the span of all cycle effects~\cite{FYZ24}. The \emph{SCC dimension} $g_{\rm scc}$ is the maximum of the dimensions computed separately in each SCC~\cite{CGOSZ26}. Thus $g_{\rm scc}\le g\le d$.

\begin{theorem}\label{thm:scc}
With $d$ part of the binary input, reachability is PSPACE-complete for $g\le3$, in EXPSPACE if $g\le4$ or $g_{\rm scc}\le3$, and TOWER-complete for $g_{\rm scc}\le4$.
\end{theorem}

Zheng~\cite[Theorems~4.2 and~6.1]{Zheng25} proved PSPACE-completeness at geometric dimensions one and two. For $g\le3$ a single exponential suffices for length (Proposition~\ref{sm:flow}), whereas for $g_{\rm scc}\le3$ a double exponential suffices and is sometimes necessary (Theorem~\ref{ds:bounds} and the four-counter example). This difference in length does not separate the decision problems. In contrast, $g\le4$ gives EXPSPACE membership, whereas for $g_{\rm scc}\le4$ our TOWER upper bound matches the lower bound of Czerwi{\'n}ski et al.~\cite[Theorem~29]{CGOSZ26}.

Thus the least SCC dimension permitting non-elementary reachability is four, whereas the least number of counters is either five or six. Table~\ref{tab:results} summarises the bounds. For $d\ge7$ take $k=\lfloor(d-1)/2\rfloor$, use Theorem~\ref{thm:fixed}\textup{(ii)} if $k=3$ and \textup{(iii)} otherwise, and add idle counters as needed.

\begin{table}[ht]
\centering
\caption{Reachability with binary data. Lower bounds denote hardness, upper bounds membership. The last four rows bound the dimension of the span of cycle effects globally ($g$) or separately in each component ($g_{\rm scc}$), with no bound on the number of counters.}\label{tab:results}
\begin{tabular}{@{}lll@{}}
\hline
Restriction & Lower bound & Upper bound\\
\hline
$d=3$ & PSPACE & PSPACE\\
$d=4$ & PSPACE & EXPSPACE\\
$d=5$ & EXPSPACE & TOWER\\
$d=6$ & TOWER & $\mathcal F_4$\\
Fixed $d\ge7$ & $\mathcal F_{\lfloor(d-1)/2\rfloor}$ & $\mathcal F_{d-2}$\\
\hline
$g\le3$ & PSPACE & PSPACE\\
$g_{\rm scc}\le3$ & PSPACE & EXPSPACE\\
$g\le4$ & PSPACE & EXPSPACE\\
$g_{\rm scc}\le4$ & TOWER & TOWER\\
\hline
\end{tabular}
\end{table}

\paragraph*{The rank of a route}
All the upper bounds in Table~\ref{tab:results} follow from one bound on a prescribed route. The flow equations balance edge counts and counter displacements along the route. A visit to an SCC with cycle space $V$ has weight $\dim V$ if these equations bound the entry vector modulo $V$, and $\dim V+1$ otherwise. The \emph{route rank} $h$ is the maximum of these weights~\eqref{sm:route}. It satisfies $h\le\min\{g,g_{\rm scc}+1\}$. If the route splits into two consecutive parts whose respective cycle spaces have dimension at most $k$, then $h\le k$ even when their sum has larger dimension.

On every feasible route with $h\le k$, Theorem~\ref{ds:bounds} bounds length and peak by a single exponential for $k=3$, a double exponential for $k=4$ and $F_{k-2}(C_k(n+1))$ for fixed $k\ge5$, where the constant $C_k$ depends only on $k$. In particular $h\le g_{\rm scc}+1$ gives PSPACE for $g_{\rm scc}\le2$ and EXPSPACE for $g_{\rm scc}\le3$, proving both upper bounds conjectured in~\cite[Conjecture~34]{CGOSZ26}. For fixed $m\ge5$ we obtain membership in $\mathcal F_{m-1}$ for $g_{\rm scc}\le m$ and in $\mathcal F_{m-2}$ for $g\le m$, improving the $\mathcal F_m$ bound of Fu, Zheng and Yang~\cite[Theorem~1]{FZY25} for the latter.

For $d\ge5$ the bound also depends on how many visits of weight $d$ need other components. In the homogeneous flow equations~\eqref{sm:cone} we split the flow at a variable cut. The test~\eqref{ds:full} asks for positive flow on every internal edge and a positive rate at that cut on every counter changed by a cycle in the component. Let $t$ count the weight-$d$ visits that pass on the route but fail in isolation, with both entry and exit rates set to zero. In five dimensions, existence of a successful route with $t$ bounded by a fixed constant is decidable in elementary time, even with arbitrarily many SCCs. For fixed $d\ge6$, requiring $t=0$ gives membership in $\mathcal F_{d-3}$. Both improvements apply to strongly connected graphs (Corollary~\ref{ds:joint}).

\paragraph*{Related work} Mayr~\cite{Mayr84} proved decidability of the equivalent Petri net reachability problem, with subsequent proofs by Kosaraju~\cite{Kosaraju82} and Lambert~\cite{Lambert92}. Leroux and Schmitz~\cite{LS19} obtained an Ackermann upper bound in general and an $\mathcal F_{d+4}$ upper bound for fixed $d$. Czerwi{\'n}ski and Orlikowski~\cite{CO21} and Leroux~\cite{Leroux21} independently proved Ackermann-hardness. This leaves open how complexity grows with the number of counters. For single-state systems (VAS), Chen, Fu and Zheng~\cite[Theorem~1.1]{CFZ26} obtained the $\mathcal F_{d-2}$ upper bound for fixed $d\ge5$, improved to $\mathcal F_{d-3}$ for fixed $d\ge6$ by Chen, Fu and Fu~\cite[Theorem~1.5]{CFF26}. Theorem~\ref{thm:fixed} gives the former bound with arbitrary finite control.

For two counters, Hopcroft and Pansiot~\cite{HP79} proved effective semilinearity of reachable sets, and Leroux and Sutre~\cite{LS04} showed that finitely many linear path schemes suffice to describe the entire reachability relation. Bounds on scheme and witness lengths give PSPACE membership for binary inputs and NL membership for unary inputs~\cite{BFGHM15,ELT16,BEFGHLMT21}. Both bounds are tight. The PSPACE lower bound follows from Fearnley and Jurdzi{\'n}ski's result on bounded one-counter automata~\cite{FJ15}: represent a counter $x\in[0,M]$ by $(x,M-x)$. Already with three counters a reachable set need not be semilinear~\cite{HP79}. Even flat unary $3$-VASS of size $O(m^2)$ can force runs of length exponential in $m$~\cite[Theorem~3]{CLLLM20}. Reachability for these flat systems is nevertheless in NP: it suffices to guess the cycles visited and solve linear constraints on their repetition counts. Chistikov et al.~\cite{ChistikovEtAl24} proved NP-hardness even for simple linear path schemes.

For $3$-VASS, Yang and Fu~\cite{YF23} obtained a TOWER upper bound. Czerwi{\'n}ski, Jecker, Lasota and Orlikowski~\cite{CJLO25} proved the first elementary upper bound via triply exponential length. Chen et al.~\cite[Theorem~1.1 and Proposition~1.2]{ChenEtAl26} reduced the length bound to doubly exponential, giving EXPSPACE membership. Theorem~\ref{thm:low} shows that a single exponential suffices, as suggested in~\cite[p.~153:18]{CJLO25}.

\paragraph*{The difficulty is at the crossings} In a strongly connected $3$-VASS the distance between reachable configurations is polynomial in the unary size of the system and the two configurations~\cite[Lemma~9]{CJLO25}. For a fixed number of components the bound remains polynomial, but its degree depends on their number~\cite[Lemma~2]{CJLO25}. To use the single-component bound along an arbitrary route, we need small vectors at \emph{all} crossings on the same run.

For example, consider one counter, initially and finally zero, with a $+1$ loop in the first component and a $-1$ loop in the last. Two zero-update edges enter the middle component at $q_0$ and leave it at $q_1$. For $M\ge1$, the two edges from $q_0$ to $q_1$ add $+M$ and $-M$; the return edge adds $M$. The crossing values $(a,b)$ can be $(0,M)$ or $(M,0)$, but not $(0,0)$: every middle path has odd length, so $b-a\equiv M\pmod{2M}$.

\paragraph*{Choosing all crossing vectors together} Fix a run on the prescribed route. At a crossing with update $\delta$, one component must end at $Z$ and the next must start at $Z+\delta$. We need not describe the full reachability relation of either component. It suffices to retain a subrelation containing the entry and exit pair of the given run, provided the resulting constraints still admit a small simultaneous solution.

We split the flow in each component at a variable counter vector (Section~\ref{sec:central}). The cut can move to any position of the run by changing only the right sides of the state balance equations. A single dual certificate can therefore bound a counter at \emph{every} position by bounding it at the cut. It also identifies edges of bounded multiplicity.

In three dimensions, if the split bounds an edge or a counter, setting aside the bounded edge occurrences leaves at most two independent cycle effects. We replace the intervening paths by short linear path schemes~\cite[Theorem~3.3]{FYZ24}. Otherwise the two halves supply circulations that build up the necessary counter values from the entrance and, in reverse, from the exit (Section~\ref{sec:circulation}). This works provided each counter reaches a graph-dependent height. A counter that stays low can instead be stored in the control. Under a strict circulation balance and with enabled positive end walks, Proposition~\ref{prop:lattice} gives a lattice criterion and a length bound linear in the net displacement.

The planar pieces let us reduce vector choices to scalar ones. On the plane $x_3=x_1+x_2$, for example, fixing $x_1=X$ leaves just $(X,z,X+z)$ with $z\in\N$. We choose compatible scalars from finite arithmetic progressions ending at the values on the given run (Section~\ref{sec:ends}). Taking cuts on parallel rays keeps the step bounds independent of the number of pieces. We also bound the total number of cycle repetitions across the pieces (Section~\ref{sec:charts}). Retaining the old flow equations for the size estimates lets us charge each component only once. This gives the factor $2^{O(\binsize)}$ while keeping the dependence on the endpoints linear (Section~\ref{sec:scale}).

\paragraph*{What changes with dimension} Why does an unknown translate cost one unit of rank? When the flow equations bound the entry vector $X$ modulo the cycle space $V$, we can fix $X+V$ to its value on the given run. A drop in rank by one then needs only one further linear measurement to fix the new translate. Otherwise even planar paths may have to be described in many translates at once. Section~\ref{sec:small} keeps both endpoint vectors as variables and tests how many repetitions the counters can support in the prescribed order.

With four counters a bounded linear form can leave three independent cycle effects. It now matters how often a run must travel between states to use different cycles. In the critical case of nearly maximal gain we can choose a run with the same endpoints in which the costly exchanges are confined to a few short intervals of accumulated travel cost. With enough slack we can instead reorder cycles to pay for travel. The argument applies in any four-dimensional cycle space with a fixed translate (Section~\ref{sec:four}).

In both three and four dimensions the progressions have finite upper limits. We first decrease large values simultaneously at a common scale. This leaves room to add a multiple of an integral solution of the homogeneous equations, supplying the counter units needed to execute the paths. For a base of size $M$ we need only order $\sqrt M$ copies up to a controlled factor: dividing the work into $K$ equal parts balances a remainder of order $K$ against a cost of order $M/K$ per part.

In higher ranks we replace a visit by visits of lower weight. A visit passing~\eqref{ds:full} in isolation keeps its own circulation as the rest of the route changes. Hence after the initial reductions in dimension $d\ge5$ at most $t$ further replacements at weight $d$ enter the recursion (Section~\ref{sec:descent}).

\paragraph*{Lower bounds} Our reductions exploit the same requirement that consecutive parts of a run agree on the entire counter vector. For five counters even the control graph is fixed: only two edges depend on the input, each adding the same binary integer to a different counter (Proposition~\ref{fv:hard}). We run a generator forwards and a machine simulation backwards. Neither program alone enforces the intended values at their common exit. An incomplete division in the generator reduces the number of simulated zero tests available to the machine, and the two programs can agree only if all divisions and tests are exact (Section~\ref{sec:five}).

With six counters we use one controlling counter~\cite{CO21,CO22} to enforce zeros at cuts fixed in advance for each instance. The other five counters perform successive amplifications. An inaccurate division may return too large a quotient, but the error also reduces the number of doublings in the same stage. The resulting strict inequality persists until the final configuration forces equality (Section~\ref{sec:six}). All three reductions use the same division round. The recursion in Section~\ref{sec:higher} starts from a different six-counter program. Exchanging the roles of a timer and a work counter lets us add just two counters per level.
\section{Preliminaries}\label{sec:prelim}
\paragraph*{Paths and runs} A $d$-VASS $\mathcal V$ is a finite directed multigraph with states $Q$ and edges $E$ labelled by updates $\delta_e\in\Z^d$. Write $q(x)$ for the configuration $(q,x)\in Q\times\N^d$, where $0\in\N$. Vectors are columns unless specified as rows. Comparisons and maxima are componentwise; $x>0$ means that all coordinates are positive. We write $\one$ for the all-ones vector and $e_i$ for the $i$th unit vector.

A control path $\pi$ has length $|\pi|$ equal to its number of edges and effect $\eff(\pi)=\sum_{e\text{ in }\pi}\delta_e$, counting occurrences. Its guard $g_\pi$ is the least enabling vector and accounts for every prefix, including the empty one. For a path from $p$ to $q$,
\[
 g_\pi=\max_{\sigma\text{ prefix of }\pi}(-\eff(\sigma)),\qquad
 p(x)\xrightarrow{\pi}q(y)\quad\Longleftrightarrow\quad x\ge g_\pi\ \text{ and }\ y=x+\eff(\pi).
\]
A \emph{run} is a control path together with an initial configuration enabling it. For example, the path with updates $-1,+1$ has effect zero but needs one unit to start. Translating both ends by the same nonnegative vector preserves a run. In the reverse graph the path $\pi^{-1}$ has guard $g_{\pi^{-1}}=g_\pi+\eff(\pi)$. An \emph{integer path} need only satisfy the endpoint equation; intermediate vectors may lie in $\Z^d$. Write $p(x)\reach q(y)$ when some run, possibly empty, joins the configurations; their distance is the least such length.

\paragraph*{Size} We use the $1$-norm by default; $\|\cdot\|_2$ and $\|\cdot\|_\infty$ denote the Euclidean and maximum norms. Following~\cite[Section~2]{BEFGHLMT21}, subscripts distinguish unary and binary system sizes. Our unary parameter is
$\unarysize=2+d+|Q|+|E|(1+W)$, where $W=\max(\{1\}\cup\{\|\delta_e\|_\infty:e\in E\})$.
The binary size $\binsize$ counts the explicit graph and its signed updates; the total bit length $n$ also counts the two configurations. We count at least one symbol per state, edge and coordinate. For endpoints $p(u),q(v)$ write $B=\max(\|u\|_\infty,\|v\|_\infty)$. The peak of a run is the largest coordinate seen along it, including both endpoints. A counter reaches a height if its value is at least that height at some position. Thus $\log_2\unarysize=O(\binsize)$, $\binsize\le n$ and $\log_2(1+B)=O(n)$.

\paragraph*{Routes and cycle effects}
A \emph{route} fixes a path in the condensation of the control graph and, for each consecutive pair of strongly connected components (SCCs), the edge used to cross between them. It is feasible for given endpoints if some run between them follows it. A crossing edge with update $\delta$ fixes the relation between its two vectors, $Z$ and $Z+\delta$ in $\N^d$, but not the value of $Z$.

A closed walk is a control path that returns to its initial state. A cycle is a nonempty closed walk; it is simple if only its first and last states coincide. The dimension of the rational span of all cycle effects is the \emph{geometric dimension}~\cite[Definition~2.1]{FYZ24}.

For an SCC $C$ let $V_C$ and $K_C$ be the real span and the nonnegative real cone of its simple-cycle effects. Real and rational ranks agree. We use the parameters
\[
 g=\dim\Bigl(\sum_C V_C\Bigr),\qquad
 g_{\rm scc}=\max_C\dim V_C,\qquad g_{\rm scc}\le g\le d
\]
of~\cite{Zheng25,CGOSZ26}. The first inequality may be strict even when every counter changes. Two consecutive components with loops of effects $e_1,e_2,e_3$ and $e_2,e_3,e_4$, respectively, have $g_{\rm scc}=3$ and $g=4$.

For an internal edge count vector $f$ write $\partial f$ for its incidence vector (head minus tail) and $\eff(f)=\sum_e f(e)\delta_e$. In particular $K_C$ is the set of effects of real nonnegative circulations on $C$, by cycle decomposition. If a row $p$ is nonnegative on $K_C$, shortest-path potentials $\varphi$ for the edge weights $p\delta_e$ give
\begin{equation}\label{eq:cost}
 a_e=p\delta_e+\varphi(q)-\varphi(q')\ge0\qquad (e:q\longrightarrow q').
\end{equation}
One may take distances from a fresh source with zero edges to all states. The sum of the $a_e$ on a path is determined by its endpoint configurations. For integral $p$ it bounds the number of occurrences with $a_e>0$.

\paragraph*{Linear path schemes}
A linear path scheme is a path expression $\alpha_0\beta_1^*\alpha_1\cdots\beta_s^*\alpha_s$, where each $\beta_i$ is a cycle. Its length counts each displayed path and cycle once. If the geometric dimension is at most two, every reachable pair admits a scheme over the original edges of length $\unarysize^{O(1)}$. The scheme can be chosen positive, with $\beta_i^+$ in place of $\beta_i^*$: the witnessing run uses every displayed cycle at least once~\cite[Theorems~3.3--3.4]{FYZ24}. We use this statement only for fixed $d$. Section~\ref{sec:small} needs an exponent independent of $d$.

\paragraph*{Integer solutions}
Nonnegative integer solutions of linear Diophantine equations admit bases and periods, with the periods bounded independently of the right-hand side~\cite[Proposition~4]{CH16}. We need two further features: linear dependence of the base on the right-hand side and control of the number of distinct periods used for a \emph{given} solution. We use standard polyhedral facts on basic solutions, duality and extreme rays~\cite{Schrijver86}.

Let $C\in\Z^{m\times\ell}$, $b\in\Z^m$, and let $\Delta(C)$ be the largest absolute square minor of $C$, including the empty minor $1$. Write $Cz\sim b$ for a system whose rows are equalities or inequalities. Put $r=\min(m,\ell)$ and $J=(\ell+1)(r+1)\Delta(C)$. Every solution $z\in\N^\ell$ has a decomposition
\begin{equation}\label{eq:pieces}
 z=z_0+\sum_{j=1}^a n_j h_j,\qquad
 \|z_0\|_1\le (1+\|b\|_1)J,\qquad \|h_j\|_1\le J,\qquad a\le\ell+1,
\end{equation}
where $z_0,h_j\in\N^\ell$, $n_j\in\N$, $Cz_0\sim b$ and $Ch_j\sim0$. In the base bound one may replace $\|b\|_1$ by $r\|b\|_\infty$. Decreasing any of the multiplicities preserves feasibility and can only decrease the entries of $z$. In particular, given a feasible $z$, we can always take the small solution $z_0\le z$. Coordinatewise upper bounds already met by $z$ need not appear in the system.

Indeed, express $(z,1)$ as a nonnegative combination of at most $\ell+1$ extreme rays of
$\{(x,t)\ge0:Cx\sim tb\}$.
Rays with $t>0$ normalise to $(x,1)$ with $x$ a vertex. On its support at most $r$ tight rows determine $x$. By Cramer's rule each entry is at most $\Delta(C)\min(\|b\|_1,r\|b\|_\infty)$, expanding the numerator along the single column from $b$. The normalised coefficients sum to one. Each remaining ray has a primitive generator $(h,0)$ with at most $r+1$ nonzero entries, each at most $\Delta(C)$ by cofactors of independent tight rows on its support. Remove the integer parts of their multipliers. The remainder $(z_0,1)$ is integral and the two estimates give~\eqref{eq:pieces}.

For every integer $K\ge1$ one can therefore write
\begin{equation}\label{eq:residue}
       z=\bar z+Ku,\qquad \|\bar z\|_1\le J(1+\|b\|_1)+KJ^2,
       \qquad C\bar z\sim b,\quad Cu\sim0,
\end{equation}
with $\bar z,u\in\N^\ell$. Keep the remainder of each multiplicity modulo $K$ with $z_0$. There are at most $J$ such remainders; the other copies form groups of $K$ identical periods, any of which may be deleted.

For entries of magnitude at most $D\ge2$, $J\le(2+(m+\ell)D)^{O(m+1)}$; for fixed $\ell$ it is $D^{O_\ell(1)}$ regardless of $m$. Appending $u-si=a$ with a fresh nonnegative index $i$ and $s\ge1$ multiplies the minor bound at $s=1$ by at most $s$, since the column of $i$ has just one entry $-s$. The first term $a$ affects only the right-hand side.

\begin{lemma}\label{lem:conductor}
Let $S\subseteq\Z^d$ have rank $k$ and $\|s\|_\infty\le U$ for $s\in S$, where $U\ge 2+d$. Write $C,\Lambda,S^*$ for its nonnegative real cone, integer span and additive monoid, respectively. For $P=U^{O_k(1)}$ there is $a\in S^*$ with $\|a\|_1\le P$ and
$a+(C\cap\Lambda)\subseteq S^*$.
Every $v\in S^*$ is a sum of at most $P(1+\|v\|_1)$ elements of $S$.
\end{lemma}
\begin{proof}
Project onto $k$ coordinates separating the span. There are at most $(2U+1)^k$ distinct columns. Applying~\eqref{eq:pieces} to the projected system gives the length estimate, and using both signs gives the same estimate for signed representations in $\Lambda$. Projection loses no equality on the span.

For $v\in C\cap\Lambda$, round down the coefficients of a conic representation on at most $k$ columns. The remainder $r\in\Lambda$ has maximum norm at most $kU$, so there are at most $(2kU+1)^k$ possible remainders. For each write $r=r^+-r^-$ with $r^+,r^-\in S^*$ using the short signed representation. Take $a$ to be the sum of all the $r^-$. Then $a+r\in S^*$ for every remainder, as required.
\end{proof}

For simple-cycle effects this lemma bounds the number of cycles needed for a correction. Their order and the guards along the paths between their roots still have to be checked.

\phantomsection\label{sec:fg}
\paragraph*{The fast-growing hierarchy}
We use the finite levels of the fast-growing complexity hierarchy~\cite{Schmitz16,LS19,FYZ24}. Superscripts on functions denote iteration. Put
$F_0(x)=x+1$ and $F_{i+1}(x)=F_i^{x+1}(x)$.
For $k\ge3$, $\mathcal F_k$ consists of the languages decidable in deterministic time $F_k(f(n))$ for a function $f$ computable in time $F_{k-1}^c(n)$ for some constant $c$. We use many-one reductions computable within the latter bound. At level three this means elementary reductions and $\mathcal F_3=\mathsf{TOWER}$. We use polynomial-time many-one reductions for the usual space classes unless a smaller reduction bound is specified. In particular, replacing a binary weight by a path of unit steps is not in general a polynomial-time transformation.
\section{Choosing all crossing values on one run}\label{sec:central}
We prove Theorem~\ref{thm:low} for three counters. Fix a reference run on the prescribed route. Its internal edge counts satisfy the flow equations, but another solution of the same equations need not give an executable path. We split each flow at a variable stock. The split identifies the visits to replace by planar paths and supplies the circulations needed to execute the others.

\subsection{Flow equations and planar records}\label{sec:records}
A \emph{visit} specifies a strongly connected graph and its entrance and exit states. The counter vector at a position is its \emph{stock}; the entrance and exit stocks are the \emph{ports} of the visit. Use separate variables $X_i,Y_i$ for the two ports of visit $i$. Fix the two exterior ports and impose $X_{i+1}=Y_i+\delta_e$ for each crossing edge $e$. These equations will never be removed.

For a visit from state $u$ to state $v$, omit its index and write $\Delta$ for the matrix of its updates. Introduce private nonnegative edge counts $f$, used only in the rows
\begin{equation}\label{tt:flow}
        \partial f=e_v-e_u,\qquad X+\Delta f-Y=0,
\end{equation}
where $e_v,e_u$ are state unit vectors. Call this visit \emph{open}. A component without internal edges needs just $X=Y$ and is already closed.

To \emph{close} a visit we replace~\eqref{tt:flow} by a \emph{record}. This consists of constraints on the ports and auxiliary variables, together with a rule for recovering a run. The constraints must admit the reference ports, and \emph{every} satisfying integral assignment must yield a run between its own ports. Thus we may change the word inside the visit while retaining a common reference assignment at the crossings. The same definition applies to a subpath.

\paragraph*{Scalar cuts}
At a cut on a ray $\beta+\N w$, with $\beta,w\in\N^d$, one integer specifies the vector. For a singleton use $w=0$ and parameter zero. A \emph{link} $T\subseteq\N^2$ relates the parameters of two such cuts. We need only certain finite arithmetic progressions in its images, not a description of all of $T$.

For $I=\{a+ri:0\le i\le K,\ i\in\N\}$ with $r\ge1$ write $T(I)=\{v:\exists u\in I,\ (u,v)\in T\}$. Give singletons step one. Say that $T$ \emph{transfers progressions} with constants $D\ge1,A_0\ge0$ if for every $v\in T(I)$ there is a progression $I'\subseteq T(I)$ ending at $v$, of first term $a'\le a+A_0(1+r)$ and step $r'\le\max(r,D)$.

\paragraph*{Planar records}
Consider a list of fixed edges and positive path schemes in $d$ counters. Let $U\ge 2+d$ bound the update norms, individual cycle lengths and norms of their prefix effects. Let $F$ count one plus the number of instructions, fixed length and fixed variation, counting each displayed cycle once and charging its guard and effect as in~\eqref{eq:norm}. Let $L$ be the span of the repeatable effects. Its dimension is the \emph{free rank} of the list. In rank two let $L_0$ bound the norm of a representative of $X_*+L$ at the reference entrance $X_*$; in smaller rank take $L_0=0$.

For $\dim L\le2$ we use two facts proved in Section~\ref{sec:charts}. We call the resulting planar record a \emph{chart}.
\begin{itemize}
\item By Lemma~\ref{lem:scheme} a single affine system suffices in rank at most one. In rank two we need at most two affine systems joined only by a scalar link. Each system has $O(d+1)$ rows and variables. The link is closed under adding $(1,1)$ and transfers progressions in both directions. Coefficient magnitudes and $D$ are at most $U^{O(1)}$, whereas right sides and $A_0$ may be as large as $U^{O(1)}(1+F+L_0)$.
\item At any feasible ends $X,Y$, Lemma~\ref{lem:planar-linear} gives a run of length $U^{O(1)}(F+\|X\|_\infty+\|Y\|_\infty)$. Apply it to the \emph{whole} list, then expand each cycle at cost at most $U$ per copy. The new run need not preserve the internal cuts of the record.
\end{itemize}
The list length affects neither the number of links nor the step bound. Transfer suffices to select a small base; to make room below finite ceilings we also use the block decomposition of the link in Section~\ref{sec:charts}.

\subsection{Splitting a flow at a variable stock}
For a \emph{trial}, temporarily omit the scalar links. The remaining constraints form independent \emph{affine intervals}: no constraint or shared variable crosses an omitted link. A visit is \emph{separated} if, outside~\eqref{tt:flow}, its interval splits into systems on disjoint variables with $X$ on the left and $Y$ on the right. Separate conditions on the ports are allowed. In three dimensions all open visits will be separated. Later we shall also use comparisons between ports.

The flow equations can bound the number of occurrences of an edge. To bound a counter \emph{inside} a visit, introduce a nonnegative stock $M$ and split the private flow:
\begin{equation}\label{tt:split}
\begin{aligned}
 \partial f^-&=0,       &X+\Delta f^- - M&=0,\\
 \partial f^+&=e_v-e_u, &M+\Delta f^+ - Y&=0 .
\end{aligned}
\end{equation}
Adding the counts and forgetting $M$ recovers precisely the solutions of~\eqref{tt:flow}, over both the reals and the integers: take $f^-=0$, $M=X$ for the converse. We do not require $M$ to be reachable. Its use is that the cut can be moved to any position of the reference run by changing just two incidence right sides.

Write each interval in nonnegative standard form $Az=b$, $z\ge0$, including slacks. It has an integral reference assignment $z_*$. Call a column \emph{bounded} if its variable has finite supremum in this real system. A \emph{direction} is a nonnegative solution of $A\xi=0$; it is \emph{covering} if positive on every unbounded column. To \emph{pin} an entry is to fix its reference value. For a matrix with $\ell$ columns put
\[
 \omega(A)=1+\log_2(2+\ell)+\sum_j\log_2(2+\|A_{j,*}\|_2).
\]
Splitting costs at most a constant factor in $\omega(A)$: only the private columns and the flow rows are duplicated, with one additional stock per visit. We keep the original variables outside the trial.

\begin{lemma}\label{sm:trial}
Let $H\ge 2+\|b\|_\infty$. A covering integral direction $\xi$ and a signed integral row $y$ can be chosen to satisfy
\begin{equation}\label{tt:pair}
 A\xi=0,\qquad \xi\ge0,\qquad c=yA\ge0,\qquad \xi+c^{\mathsf T}\ge\one .
\end{equation}
Their norms and that of $c$ are at most $C=2^{O(\omega(A))}$. The positive charges $c_j$ are precisely on bounded columns. These columns have values at most $CH$, and after pinning them there is still a nonnegative integral solution of norm at most $CH$.

In a split visit let $p_-,p_+$ be the parts of $y$ on the two displacement rows of~\eqref{tt:split}, and $r,f^-,m,f^+,s$ the corresponding stock and flow rates in path order. Put $f=f^-+f^+$. Then:
\begin{enumerate}[(i)]
\item Both half-flows have the support of $f$. Each copy of an edge has charge $p_\pm\delta_e$ plus a potential difference, zero on this support and strictly positive elsewhere. At most $CH$ reference occurrences lie outside the support.
\item The row $l=p_+-p_-\ge0$ has support $J=\{j:m_j=0\}$. Both port rates vanish on $J$. At every reference stock $Z$ in the visit, $\sum_{j\in J}Z_j\le lZ\le CH$.
\item If the visit is separated then $|p_-Z|+|p_+Z|\le CH$ at every such position. Both rows annihilate both port rates of every direction of the original interval.
\end{enumerate}
\end{lemma}
\begin{proof}
A column is unbounded exactly when a direction is positive there. Sum one witness per unbounded column. For each bounded column take a dual certificate for its maximum, whose product with $A$ dominates the corresponding unit row~\cite{Schrijver86}. Summing and scaling gives feasibility of~\eqref{tt:pair}. Conversely $c\xi=yA\xi=0$, and a positive charge bounds its variable by $yb$ divided by that charge.

For the size bound let $I$ index the unbounded columns. Take a basic solution of $A_I t=-A_I\one$, $t\ge0$, and clear one determinant in $t+\one$, extending by zeros. For $y$ retain independent rows of $A$ and take a vertex of $yA\ge\one_{I^c}$, with the indicator written as a row. Row independence excludes lines. Clear one determinant and extend by zeros on omitted rows. Each numerator expands into at most $\ell$ minors, bounded by the product of the enlarged row norms. This gives $C$, allowing fixed enlargements. For the integral solution use~\eqref{eq:pieces} on $z_*$: every period vanishes on bounded columns.

In the homogeneous system we may split any circulation equally, with middle stock $(r+s)/2$. Hence both copies of an edge used by $f$ are unbounded, and $m_j=0$ forces $r_j=s_j=0$. The charges on the private columns have the claimed form by incidence, and that on $M$ is $l$. Pairing with $z_*$ counts each occurrence outside the support at least once, within $yb\le CH$.

Now cut the reference path at any state $q$ with stock $Z$. Use its actual prefix and suffix counts in~\eqref{tt:split} and put $M=Z$. The resulting assignment $z_q$ changes only the incidence right sides, by $e_q-e_u$ and $e_u-e_q$, respectively. With $b_q$ the new right side, the \emph{same} charges give $lZ\le cz_q=yb_q\le CH$. This proves (ii) without separation.

For a separated visit include the first half of~\eqref{tt:split} on the left. Only $M$ is shared. Pairing the left rows of $b_q$ with the corresponding entries of $y$ gives the charges on left-only columns against $z_q$, minus $p_-Z$. Those charges sum to a value in $[0,yb_q]$. This bounds $|p_-Z|$, and adding $lZ$ gives the other bound. On a direction all charges vanish. Put the entire circulation on either side in turn, so the middle rate equals either port rate. The same pairing with zero right side proves (iii).
\end{proof}

\subsection{The choice in three dimensions}\label{sec:choice}
Here $G$ denotes the unary size of the individual component, with its own maximum update. Use a separate-height threshold $Z_0=G^{O(1)}$ with the following property, also in reverse. If a nonnegative circulation gains strictly on a subset of counters and the reference path reaches $Z_0$ separately on them, there is a closed walk at the entrance of length $G^{O(1)}$ enabled and strictly increasing on that subset, testing only those counters.

For a component $C$ the construction works for any fixed $k=\dim V_C$, with bounds $G^{O_k(1)}$. Use at most $k$ simple effects on the projection, require gains at least one and clear a basic denominator. Minors of order at most $k$ give polynomial multiplicities. At any state connect their roots by simple paths and scale the multiplicities to pay for the journey. A polynomial floor enables this walk and a simple return to the entrance. Reach the floor by a short approach, repeat the walk enough to repay the approach as well, and return. For the empty subset use the empty walk. The approach follows in fixed dimension from~\cite[Lemma~5]{CJLO25}, and for variable dimension from Lemma~\ref{sm:heights} below.

If some counter never reaches $Z_0$, store its value in the control up to $Z_0-1$, fixing the true labels separately at the two ports. The other two counters admit a positive scheme of polynomial one-copy length~\cite[Theorem~3.3]{FYZ24}. Close the visit by the planar construction with $L_0=0$. The lifted edges check the stored counter.

Apply Lemma~\ref{sm:trial} on all intervals. We shall close a visit by a chart when the trial bounds an edge or a middle coordinate. The following local estimate will let us account for all such replacements together.

\paragraph*{A bounded edge or middle coordinate}
If some $f_e=0$, take $p=p_+$. A cycle through $e$ is strictly charged, so $p\ne0$. Retain all occurrences of bounded edges as fixed steps. Otherwise, if $J\ne\varnothing$, take $p=l\ne0$ and retain no steps at this stage. In both cases every remaining cycle lies in $\ker p$: the potentials cancel, and in the second case both prices vanish on all cycles. Moreover $p$ annihilates every entrance rate by separation.

Here we use dimension three. The kernel is a plane, so replace each intervening subrun at its reference ends by a positive scheme in the remaining graph~\cite[Theorem~3.3]{FYZ24}. Write $N$ for the sum of the bounded edge counts in~\eqref{tt:flow}, zero if there are none. The list has fixed cost at most $G^{O(1)}(1+N)$ at the reference assignment. In free rank two choose an integral normal $q$ by taking the cross product of two independent repeatable effects. It has size $G^{O(1)}$ and is proportional to $p$, so $qX$ vanishes on directions. Solving one coordinate gives $L_0\le |qX_*|$. In smaller rank take $q=0$.

Close by one chart. Its fixed cost, right-side magnitudes and link allowance are bounded at the reference assignment by
\begin{equation}\label{eq:chart-cost}
                   G^{O(1)}(1+N+|qX|).
\end{equation}
With the reference sign for $qX$ the linear part vanishes on every direction of the trial. The chart coefficients and step bound depend only on the local graph. Retest after closure.

\paragraph*{All edges and middle coordinates unbounded}
On each remaining visit $f>0$ and $m>0$. Since $\Delta f^-=m-r$, the first circulation gains strictly wherever the entrance rate vanishes. In reverse the second gains strictly wherever the exit rate vanishes, since $-\Delta f^+=m-s$. The height construction gives corresponding returns $P_-$ at the entrance and $P_+$ in reverse at the exit. Write $\alpha,\beta$ for their effects in these orientations.

\section{From flows to runs}\label{sec:circulation}
We first give an execution bound in terms of the size of an integral solution. We then find one such solution on all intervals and show how far it can be increased while respecting every link.

\subsection{Executing an open visit}\label{sec:execute}
Take the covering direction of Lemma~\ref{sm:trial}, projected back to the original variables. A \emph{base} is a nonnegative integral solution of the affine equations agreeing with the reference assignment on bounded columns. Let $x,f_0,y$ be its local entries. We shall use $f_0$ only once in total, even though it may have disconnected support.

Here $Q,E,W$ refer to this visit alone. Let $p_1,q_1$ count the original edges of $P_-,P_+^{-1}$. For this visit take $D_e=1+(1+W)(|P_-|+|P_+|)$. Then
\[
 h=D_e f-p_1-q_1>0,\qquad R^-=D_e r+\alpha\ge\one,\qquad R^+=D_e s+\beta\ge\one .
\]
Indeed each edge has positive integral rate, and on each counter the corresponding port rate is at least one or the return gains strictly.

There is a $C_e$ polynomial in the graph size $G$, the return lengths and the norm of the direction such that for every integer $T$ with
\begin{equation}\label{fo:bins}
                 T\ge C_e,\qquad T^2\ge C_e(1+\|f_0\|_1),
\end{equation}
we can realise
\begin{equation}\label{sm:euler}
 u(x+TD_e r)\ \xrightarrow{\ P_-^T\,\omega_1\cdots\omega_T\,(P_+^{-1})^T\ }\ v(y+TD_e s)
\end{equation}
with counts exactly $f_0+TD_e f$. The square in~\eqref{fo:bins} will matter when the room for an increase is limited by a finite progression.

Indeed the returns leave $x+TR^-$ and $y+TR^+$ at the two ends of the middle word. Where $r$ is positive, the copy boundaries of $P_-^T$ interpolate between two readings at least $T$, enough for one copy. Where $r$ vanishes, the pinned entrance agrees with the reference and the return is enabled and repeatable there. Argue from the exit in reverse for $P_+$.

For the middle word, $h$ is a covering circulation with $\Delta h=R^+-R^-$. Remove a simple entrance-to-exit path from $f_0$ by incidence balance, empty for equal controls. Decompose the remaining circulation into at most $|E|$ simple cycles with multiplicities, each time subtracting the largest possible multiple so that an edge disappears. Put one copy of $h$ in each round $j$, and for each cycle of multiplicity $k$ put
$\lfloor jk/T\rfloor-\lfloor(j-1)k/T\rfloor$ copies in that round. Put the path in the last round only. Coverage and balance give the required Euler walks $\omega_j$.

After $j$ rounds the stock differs from
$(1-j/T)(x+TR^-)+(j/T)(y+TR^+)$
by at most $W|Q|(|E|+1)$ in each coordinate, by rounding and postponing the simple path. The variation in one round is at most $W(\|h\|_1+\|f_0\|_1/T+|Q|(|E|+1))$. Since the interpolation is at least $T\one$,~\eqref{fo:bins} covers both losses. In fact the middle argument alone works even for signed $x,y$ if the two shifted ends are at least $(T/2)\one$, by doubling the margin in the choice of $C_e$.

Only the final multiplier need be common to all visits. It need not be divisible by any of the local factors $D_e$. For a factor $C_*$ polynomial in the same data, every integer
\begin{equation}\label{eq:amplify}
                       \lambda\ge C_*\sqrt{1+\|f_0\|_1}
\end{equation}
suffices to realise the counts $f_0+\lambda f$ at the ports $x+\lambda r,y+\lambda s$. Write $\lambda=TD_e+j$, $0\le j<D_e$, and add $j$ copies of the direction to the base. Bounded columns do not change, and~\eqref{fo:bins} holds with $f_0+jf$ by the choice of $C_*$. The length is at most $C_*(\|f_0\|_1+\lambda)$.

\subsection{Joining the intervals}\label{sec:ends}
The useful distinction is whether one or both ends of a scalar link can grow. If both can grow we match their increments. If just one can grow we keep a finite progression on that side. Its upper limit need never enter the affine system.

\paragraph*{Selecting small scalars}
Let $x_0,\ldots,x_k\in\N$ be linked by $k$ consecutive binary relations. Restrict $x_0,x_k$ to finite progressions and allow a lower bound at each cut. Assume feasibility. Suppose that in either direction, for every input progression of first term $a$ and step $r$ and every element of its image under relation $i$, the image contains a progression ending at that element with
\[
         a'\le c_i a+E_i(1+r),\qquad r'\le c_i\max(r,D_i),
\]
where $c_i,D_i\ge1$ and $E_i\ge0$. Let $R$ be the product of the $c_i$ times the largest of the $D_i$ and the two exterior steps. If $A$ bounds the floors and exterior first terms, the scalars can be chosen with
\begin{equation}\label{eq:select}
                  \max_i x_i\le 4R^3\bigl(1+A+k+\textstyle\sum_i E_i\bigr).
\end{equation}

Follow a witness from the left. Save at each cut a progression ending at the witnessed value, trimming below the floor. Every step is at most $R$; trimming takes the maximum of the first term and a number at most $A+R$. Hence the first terms are at most $M_0=R(A+R+(1+R)\sum_i E_i)$. At the last cut take the least common term with the right progression. Going backwards, each chosen value has a predecessor in the saved progression. Pass its singleton backwards up to that predecessor and take the least common term with the saved progression. Two intersecting progressions meet below the larger first term plus the product of their steps, by subtracting their common period from a known intersection. Thus the backward choices are bounded by $R(M_0+2\sum_i E_i+(k+1)R^2)$, giving~\eqref{eq:select}. The floors enter only through their maximum.

\paragraph*{Bases and matched increments}
Take independent affine intervals $A_i z_i=b_i$, $z_i\ge0$, with covering integral directions $\xi_i$. Consecutive intervals are joined at scalar variables by links closed under adding $(1,1)$ and transferring progressions in both directions with constants $D_j,A_{0,j}$ as in Section~\ref{sec:records}. Fix an integral reference assignment satisfying the links. Let $H\ge2$ bound all right-side magnitudes and allowances $A_{0,j}$. Put
\[
 w=\sum_i\bigl(\omega(A_i)+\log_2(2+\|\xi_i\|_1)\bigr)+\sum_j\log_2(2+D_j).
\]

Pin all bounded columns. At each link with just one unbounded end, pass the bounded singleton through the link to get a progression at the unbounded end terminating at its reference value. Call it an \emph{exterior progression}. Its step is at most $D_j$. For the choice of base we may trim these progressions at the top, provided a simultaneous integral solution remains after pinning. Save the original steps and ceilings even if trimming leaves a singleton.

\begin{lemma}\label{sm:links}
For $C=2^{O(w)}$ there is a base of total norm at most $CH$ satisfying all links and the chosen exterior progressions. The directions can be multiplied by positive integers so that their total norm is at most $C$ and adding a common nonnegative integer multiple preserves all links up to the original exterior ceilings.
\end{lemma}
\begin{proof}
Two bounded ends retain their reference pair. Consider each maximal chain of intervals joined by links with two unbounded ends. It has at most two exterior progressions, with first terms at most $CH$ by Lemma~\ref{sm:trial} and transfer from singletons. Use a dummy singleton zero at a missing end.

\emph{Choosing the base.} Apply~\eqref{eq:select} to the alternating chain of affine intervals and links. For interval $i$ the elementary estimate~\eqref{eq:linear-image} of Section~\ref{sec:charts} permits $c_i=D_i=2^{O(\omega(A_i))}$ and $E_i\le c_i CH$. Indeed pins add only unit rows and do not increase coefficient minors; their right sides are at most $CH$ by Lemma~\ref{sm:trial}. For link $j$ take multiplier one, step bound $D_j$ and allowance $A_{0,j}\le H$. Thus $R\le C$ and all chosen scalars are at most $CH$, enlarging $C$ by fixed powers. With these scalars fixed,~\eqref{eq:pieces} gives bases of total norm at most $CH$. All ceilings have been respected without using them as right sides.

\emph{Matching the increments.} Write $a_j,b_{j+1}>0$ for the two increments on link $j$ of the chain. Multiply the direction on interval $i$ by
$\prod_{j<i}a_j\prod_{j\ge i}b_{j+1}$,
with products confined to this chain. Adjacent increments now agree. Multiply further by the product of the original exterior steps. Each factor uses at most one entry per other interval and each step once, so the total norm is still at most $C$. Diagonal translation preserves the internal links. Exterior entries remain in their progressions up to their ceilings.
\end{proof}

\subsection{Choosing a common scale}\label{sec:scale}

The upper ends of the exterior progressions in Lemma~\ref{sm:links} may leave too little room for~\eqref{eq:amplify}. We shall fix small scalar ends individually and make room at all remaining ends together. Two costs must be kept separate: the size of the coefficients determines how far to search for a scale, whereas the right sides determine only where to start.

\begin{lemma}\label{fo:volume}
Let $Az=b$ have integral data and a given real solution $z\ge0$ in $m$ variables. Put $\epsilon=10^{-3}$ and take
\begin{equation}\label{fo:weight}
 w\ge 1+m+\sum_j\log_2(2+\|A_{j,*}\|_2).
\end{equation}
For $T\ge 2^{c w}(1+\|b\|_\infty)$ with $c$ a sufficiently large absolute constant, there is a scale $T\le t\le T2^{O(w)}$ at which the low entries $z_i\le t$ sum to at most $\epsilon t$. For the other, high entries there is a simultaneous approximation by a direction $d$:
\begin{equation}\label{fo:decrease}
 Ad=0,\qquad d_i=0\text{ on low entries},\qquad |d_i-z_i|\le\epsilon z_i\text{ on high entries}.
\end{equation}
\end{lemma}
\begin{proof}
Retain independent rows. For $s=\log_2 t$ give column $i$ weight $v_i=(\log_2 z_i-s)^+$, zero for a zero entry. For a column basis $I$ put $v(I)=\sum_{i\in I}v_i$ and consider
\[
 f(s)=\max_I\{v(I)+\log_2|\det A_I|\},\qquad g(s)=\max_I v(I).
\]
By integrality and Hadamard's inequality $0\le f-g\le w$. Off the breakpoints, $-g'$ is the rank of the high columns: by basis exchange a maximum-weight basis spans them by its high members. In contrast $-f'$ counts the high members of a maximiser for $f$, at most that rank. Thus $f-g$ is nondecreasing and the intervals where the rank is missed have total length at most $w$.

Each positive entry contributes only $1/\ln 2$ to the integral over $s\in\R$ of $2^{-s}\sum_{z_i\le 2^s}z_i$. Hence the set where this sum after normalisation exceeds $\epsilon/2$ has length $O(m)$. Choose $s$ outside both exceptional sets and the breakpoints in the asserted range.

Scale the columns by $2^{v_i}$ and take a maximising basis for $f$. It has maximum absolute determinant, so each low column has coefficients of absolute value at most one in this basis. The coordinates of $b$ are at most $2^{O(w)}\|b\|_\infty$ by Cramer's rule on the unscaled basis followed by division by the scale factors. The high part of $Az$ equals $b$ minus the low part. Its basis coefficients $c_i$ therefore satisfy $|c_i|\le\epsilon t$, and only high basis members are needed. Set $d_i=z_i(1-c_i/t)$ on these members, $d_i=z_i$ on the other high columns and $d_i=0$ elsewhere. Since a high column was scaled by $z_i/t$, this subtracts precisely the high part, proving~\eqref{fo:decrease}. The empty basis is allowed.
\end{proof}

\paragraph*{Recording replacements}
For the remainder of this section we use only links from planar charts. For the simultaneous decrease we need more than transfer of progressions: the blocks of a link admit the pair decomposition~\eqref{fo:block} and the submultiset and translation rule~\eqref{eq:translated-pairs}, proved in Section~\ref{sec:charts}. A single cut gives equality, with no intervening blocks.

Consider a sequence of trials on affine intervals with these links. In addition to fixing individual scalar ends at their reference values, we may replace an open visit by a chart at the same ports. We keep the old reference assignment on all surviving variables. For estimates only, keep an auxiliary system starting with the initial affine intervals. Retain all old rows and append each chart with fresh private variables. Represent each new numerical right side by its reference sign times a nonnegative variable, and the link allowance and private fixed cost by nonnegative variables too. Call these the new data. Do not include the scalar pins in the auxiliary system.

For each new datum append an upper bound by an affine expression in the variables just before replacement, using slacks. We require that the bound hold at the reference assignment and that its linear part vanish on every direction of the then current trial, \emph{including} the pins in force. A signed reading may be taken with its reference sign. No assertion is needed about other solutions extending through a replacement.

Before starting the sweep, take bounds $H,w$ uniform over all possible replacement sequences. Let $H\ge2$ cover the constant right sides of the auxiliary system, initial allowances and any required lower bounds on individual entries, called floors, true at the reference assignment. Reserve $w$ as in~\eqref{fo:weight} for the entire auxiliary system, also covering the sum of $\log_2(2+D)$ over the links. Enlarge each step bound $D$ to cover both entries of every pair in~\eqref{fo:block}, and its allowance to cover the sum of $1+A_i+B_i$ over its blocks, as permitted by Section~\ref{sec:charts}. Here $C$ denotes factors $2^{O(w)}$ independent of $H$ and the threshold, enlarged by fixed powers only.

\paragraph*{Sweeping the threshold}
Increase a threshold from $T=2^{C_0w}H$ to $T2^{C_1w}$, where $C_1$ covers Lemma~\ref{fo:volume} and $C_0$ is sufficiently large. Fix each individual scalar end as soon as its reference value is at most the threshold, including newly introduced ends. Do not automatically fix its opposite end. Retest after each change and make any required replacements before increasing the threshold further. There are only finitely many visits to replace and ends to fix.

At any stage of threshold $t$, temporarily restore the pins to the auxiliary system so far. Each direction of this system restricts to a direction of every earlier trial, using the lift $f^-=0$ in~\eqref{tt:split} where needed. Indeed this holds initially; at a replacement the bound forces zero change of the new data, so the new chart holds homogeneously with its numerical data fixed. Thus all data introduced so far are bounded by $Ct$ by one application of basic minors, with a single right-side column. The pins cost only unit rows. Lemma~\ref{sm:trial} now gives the same bound on bounded entries and absolute dual readings on separated visits in the live trials.

If the sweep is completed, apply Lemma~\ref{fo:volume} to the final auxiliary system \emph{without} the pins. Return to the stage at its scale $t$, discarding later changes. All pins then in force are low, so their entries of $d$ vanish. The same induction up to that stage projects $d$ to a direction of the live intervals. In particular each new datum then present is low, hence at most $\epsilon t$; the initial allowances and floors satisfy this bound by choice of $T$. Each low scalar end is fixed, and every high entry is unbounded. We need not have a covering direction yet.

\subsection{Room below the finite ceilings}\label{fo:room}

We decrease the high entries simultaneously. The fraction removed may vary by a constant factor at every interval and link. This costs only an exponential in their number, provided we round the contributions of repeated pairs cumulatively rather than separately in each block.

Let $s$ be two plus the number of intervals and links, and put $\sigma=2^{-2s-4}$. We have $s=O(w)$. Fix a modulus bound $C_{\rm mod}=2^{O(w)}$ before choosing $C_0$.

\begin{lemma}\label{fo:interpolate}
Let $(u,v)$ be a reference pair of a chart link with both entries high. For $1\le M\le C_{\rm mod}$ and $u'=(1-\eta)u\equiv u\pmod M$ with $\sigma\le\eta\le1/4$, the link admits $(u',v')$ with $v'\equiv v\pmod M$ and $\eta/2\le1-v'/v\le2\eta$.
\end{lemma}
\begin{proof}
Use~\eqref{fo:block} on a witnessing chain. Let $E\le\epsilon t$ be the allowance and put
\[
 J=2\eta E+2D\bigl((D+1)^2+C_{\rm mod}\bigr),\qquad \theta=1-\eta-2J/u .
\]
The second term in $J$ is at most $\epsilon\sigma t$ by the choice of $C_0$, so $J\le3\epsilon\eta t$ and $0<1-\theta\le2\eta$.

For each pair type $(\ell,r)$ keep exactly $\lfloor\theta n\rfloor$ of its first $n$ occurrences, in block order. Apply Lemma~\ref{lem:packets} below to the deleted gains modulo $M$. Restoring just the remainder, fewer than $M$ pairs, restores the total gain modulo $M$. At every block boundary the error in the cumulative gain relative to fraction $\theta$ is at most $J$. Indeed the unscaled base terms cost at most $(1-\theta)E$, the rounding discrepancy is below one copy per type and each restored pair costs at most $2D$. The same estimate holds for the input requirement of an individual block, since a difference of two rounded prefixes differs from its ideal value by less than one per type.

Start at $u'=\theta u+2J$ and carry surplus input diagonally using~\eqref{eq:translated-pairs}. At every boundary the stock differs from $\theta$ times its old value plus $2J$ by at most $J$, enough for the next input. The final stock has the required residue and satisfies $|v'-(1-\eta)v|\le3J+2Jv/u\le15\epsilon\eta v$, proving the claim.
\end{proof}

\begin{lemma}\label{fo:base}
At the selected stage there is an integral base on the live intervals of total norm at most $Ct$, respecting the links, floors and reference values of all bounded columns. There are integral directions on the intervals, positive precisely on their unbounded columns, of total norm at most $C$, such that adding a common nonnegative integer multiple up to $t/C$ preserves the links.
\end{lemma}
\begin{proof}
Leave low-low links unchanged. At a link with one high end take the progression there from the fixed low singleton, ending at the reference value. Its first term is at most $3\epsilon t$ by transfer. Each chain connected by high-high links has at most two such exterior progressions. Fix the bounded columns, which are low by~\eqref{fo:decrease}.

\paragraph*{Simultaneous feasibility}
Keep all low entries unchanged for now. Decrease the high entries along $d$, rounding subject to congruences. To prescribe a decrement at an incoming high end, append its coordinate row to independent rows of the interval matrix restricted to the high columns. This row is independent since $d$ is nonzero there. Choose a basis determinant of absolute value $D_0$ in these rows. To make all changes multiples of $M$, require the incoming decrement to be divisible by $MD_0$. Scale $d$ to that decrement, round nonbasic changes to multiples of $MD_0$ and solve on the basis. Cramer's rule gives multiples of $M$ with rounding error at most $C$. Without an incoming prescription omit the extra row, taking determinant one for no rows.

Choose moduli from right to left, including the exterior steps and transmitting each incoming requirement through the preceding link by Lemma~\ref{fo:interpolate}. There is only one determinant per disjoint interval, and their product times the steps is $2^{O(w)}$ by~\eqref{fo:weight}. This fixes $C_{\rm mod}$ independently of $C_0$.

Start with $2^{-s-2}d$ on the first interval, imposing any left exterior step on all changes there. At a prescribed incoming fractional decrement $\eta$, all high fractional decrements in the interval lie between $(1-3\epsilon)\eta$ and $(1+3\epsilon)\eta$ before rounding by~\eqref{fo:decrease}. Rounding costs at most $C/t\le\epsilon\sigma$. Thus each interval or link changes the fraction by at most a factor two in either direction. With fewer than $s$ such operations all fractions stay in $[\sigma,1/4]$, including the initial rounding. Intervals without high entries need no change. The exterior progressions and floors are respected, since high entries retain at least three quarters of their values.

\paragraph*{A small base and a separate increase}
Trim the exterior progressions above $1-\sigma$ times their original ceilings. The preceding assignment proves simultaneous feasibility. We now release the low entries except for the scalar pins and bounded columns. Impose the floors by lower bounds with slacks; they do not restrict directions. Use fresh covering directions from Lemma~\ref{sm:trial}. By disjointness and~\eqref{fo:weight}, the sum of the logarithms of their sizes and the matrix and step weights of Lemma~\ref{sm:links} is $O(w)$. Right sides and allowances are at most $Ct$. Lemma~\ref{sm:links} gives the small base and matched increments. Each exterior end has room at least $\sigma t$ below its original ceiling. Absorb $1/\sigma$ and the increment bounds into $C$.
\end{proof}

\begin{proof}[Proof of Theorem~\ref{thm:low} in dimension three]
Use the sweep of Section~\ref{sec:scale}, closing visits by Section~\ref{sec:choice}. Equation~\eqref{eq:chart-cost} supplies the bounds for the auxiliary system. Each visit closes at most once and contributes at most one link. The sweep therefore completes.

We can take $H=2+B+2^{O(\binsize)}$ and $w=O(\binsize)$. Indeed the initial right sides for the flow and crossing equations contain just unit entries, updates and endpoints. The initial height lifts and their charts use only local graph bounds. The incidence rows in~\eqref{tt:flow} contribute $O(|Q|+|E|)$ to~\eqref{fo:weight} by summing degrees, and the displacement rows charge each update only once. For a visited component $i$ let $G_i$ be its own unary size. Each chart, including its bounds~\eqref{eq:chart-cost}, adds constantly many rows and columns. Each added row has norm $G_i^{O(1)}$, even when summing all bounded edge counts. Its logarithmic cost and that of the step bound are $O(\log G_i)$. Since the components are disjoint, $\sum_i\log G_i=O(\binsize)$: charge the maximum update in each component to an edge attaining it. This accounts for the entire auxiliary system, not one trial at a time.

At the chosen scale $t\le (1+B)2^{O(\binsize)}$, Lemma~\ref{fo:base} supplies a base of size $Ct$ and room for an increase up to $t/C$. On each open visit all covering directions have the same edge support and zero-rate port coordinates, so the returns from Section~\ref{sec:choice} still apply. By~\eqref{eq:amplify} a single integer $\lambda\le 2^{O(w)}\sqrt t$ suffices for all of them, taking $w$ at least $\binsize$. This is at most $t/C$ by choice of $C_0$. Execute the open visits and shorten each whole closed list by Lemma~\ref{lem:planar-linear}. The costs in~\eqref{eq:chart-cost} at installation were recorded in the auxiliary system, so each list has fixed cost at most $Ct$. The total length is at most $2^{O(w)}t$, and the peak is at most $B+W|\rho|$. All crossings use the same pair $Z,Z+\delta_e$ in the two adjoining visits.
\end{proof}

\subsection{Lifting an integer path}
In~\eqref{sm:euler} a circulation supplies the stock needed to follow a path given only by its edge counts. There is a useful variant when a single circulation system carries stock along the entire route. Czerwi{\'n}ski et al.~\cite[full version, proof of Lemma~24]{CJLO25} lift an integer path in a wide, diagonal sequential $3$-VASS. With prescribed end walks and the balance condition below, we obtain a lattice criterion and a bound linear in the net displacement.

Fix a route of $k$ components in dimension $d$, with entrance state $p$ and exit state $q$. Let $E_i$ be the internal edges of component $i$, $\partial_i$ its incidence matrix (head minus tail), and $\eff(f_i)=\sum_{e\in E_i}f_i(e)\delta_e$. Take a closed walk $\sigma$ at the entrance and a closed walk $\tau$ at the exit in the reverse graph, of effects $\alpha,\beta>0$, respectively. Let $\mathbf r_i$ be the additional vector to be carried unchanged across crossing $i$. We seek circulations $f_i$ satisfying
\begin{equation}\label{eq:balance}
 \partial_i f_i=0,\qquad \mathbf r_{i-1}+\eff(f_i)=\mathbf r_i\quad(1\le i\le k),\qquad
 \mathbf r_0=\lambda\alpha,\quad\mathbf r_k=\mu\beta .
\end{equation}
The unknowns are the internal edge counts, the entries of $\mathbf r_1,\ldots,\mathbf r_{k-1}$, and $\lambda,\mu$. Let $\Lambda\subseteq\Z^d$ be the integer span of the internal cycle effects, and $\pi_0$ any control path along the route between the prescribed states.

\begin{proposition}\label{prop:lattice}
Suppose~\eqref{eq:balance} has a strictly positive real solution. For all $x,y\in\N^d$ with $x\ge g_\sigma$ and $y\ge g_\tau$, the route admits a run from $p(x)$ to $q(y)$ if and only if $y-x\in\eff(\pi_0)+\Lambda$. In that case the shortest such run has length at most $K(1+\|y-x\|_1)$, where $K$ depends only on the route, $\sigma$ and $\tau$.
\end{proposition}
\begin{proof}
Two paths with the same ends in a component can be closed by the same return path. Their effects therefore differ by an element of $\Lambda$, which proves necessity and makes the coset independent of $\pi_0$.

For the converse take a strictly positive integral solution of~\eqref{eq:balance}, of the size given by the covering-direction construction in Lemma~\ref{sm:trial}. The coset condition gives signed internal counts with the state balances of $\pi_0$ and displacement $y-x$, counting each crossing once. To the circulations $(f_i)$ add $\lambda$ copies of $\sigma$ in the first component and $\mu$ copies of $\tau^{-1}$ in the last. The result covers all internal edges and has total effect zero. Adding sufficiently many copies thus makes the signed counts nonnegative. By~\eqref{eq:pieces} we can now choose such counts of total size at most $K_1(1+\|y-x\|_1)$, using just the state balances and total displacement.

Propagate the stocks from $x$ by these counts and the signed crossings. Any negative part is at most $K_2(1+\|y-x\|_1)$. Use the middle construction of Section~\ref{sec:execute} with $h=f_i$ \emph{unaugmented} and rates $\mathbf r_{i-1},\mathbf r_i$. A common $T=\lceil K_3(1+\|y-x\|_1)\rceil$ suffices for~\eqref{fo:bins} and leaves at least $T/2$ on every shifted port, since the rates are positive integers. The shifts agree across crossings. Execute $\sigma^{T\lambda}$ first and undo $\tau^{T\mu}$ at the end; the assumed guards suffice. Summing the counts proves the estimate.
\end{proof}

\section{Finite progressions on planar path schemes}\label{sec:charts}
We prove the two facts used in Section~\ref{sec:central}. The fixed words of a path scheme may affect the first term of a progression but not the bound on its step. Only the span of the repeatable updates needs to be planar. We allow any number $d$ of physical counters, since the same argument will be used in Section~\ref{sec:small}.

For a repetition $c^{1+t}$ write $g=g_c$, $\delta=\eff(c)$. The first and last entrances $x,x+t\delta$ must dominate $g$. This suffices since each entrance coordinate varies monotonically with the copy number~\cite[Definition~4.1 and Lemma~4.2]{FYZ24}. Hence the equivalent instructions are
\begin{equation}\label{eq:norm}
                 -g,\quad \bigl(\eff(c)\bigr)^t,\quad g+\eff(c),\qquad t\in\N .
\end{equation}
These instructions end at $x+(1+t)\delta$. Their intermediate vector $x-g$ need not occur on the original cycle. At a cut inside these instructions we first join the two parts at the same working vector, then expand the cycle. For $\delta=0$ only the middle instruction is omitted. Keep fixed steps separate until the cuts are chosen. Within a batch each coordinate is monotone, so it suffices to test nonnegativity at instruction boundaries, called \emph{checkpoints}.

Consider a list of fixed steps and repeatable updates (\emph{batches}) obtained in this way, or any such list with nonnegative working vectors. Let $W_*\ge 2+d$ bound the $\infty$-norms of the repeatable updates and let $F$ be one plus the number of instructions plus the sum of the fixed-step $1$-norms. Write $L$ for the span of the repeatable updates. When $\dim L=2$, let $L_0$ bound the maximum norm of some real representative of $x_{\rm in}+L$ at the witnessed entrance. In three dimensions one may take $L_0=|\nu x_{\rm in}|$ for a primitive integral normal $\nu$, by solving the level equation in one coordinate. In two dimensions, or for $\dim L\le1$, take $L_0=0$.

A fixed word $\pi$ needs only the test $x\ge g_\pi$, $y=x+\eff(\pi)$. Its charge $c(\pi)=\|g_\pi\|_1+\|g_{\pi^{-1}}\|_1$ bounds $\|\eff(\pi)\|_1$ and is at most twice the sum of its step norms. Since $g_\pi\le x$ and $g_{\pi^{-1}}\le y$ on a run, $c(\pi)\le\|x\|_1+\|y\|_1$ as well.

\begin{lemma}\label{lem:scheme}
Suppose $\dim L\le2$. For each witnessed endpoint pair there is a subrelation of the list containing that pair with the following description. Each block has at most four free counts. Either there is one block or the internal cuts lie on parallel rays, and the blocks between the first and last cuts define a scalar relation $T$. The outer blocks (or the single block) have linear systems with $O(d+1)$ rows and variables each.

For $D=W_*^{O(1)}$ and $A_0=D(1+F+L_0)$, the coefficient magnitudes and cut direction norms are at most $D$. The outer right-hand-side norms, the number of internal blocks, their fixed-word charges and the $1$-norms of successive cut base differences sum to at most $A_0$. Both $T$ and $T^{-1}$ transfer progressions with constants $D,A_0$ and are closed under adding $(1,1)$. Each chain through the internal blocks admits the decomposition~\eqref{fo:block} with pair entries at most $D$, $\sum_i(1+A_i+B_i)\le A_0$ and the submultiset rule~\eqref{eq:translated-pairs}.
\end{lemma}

\subsection{Cuts on parallel rays}
At the given endpoints choose the lexicographically least feasible tuple of batch counts in path order. Delete zero batch vectors. In the proof, polynomial bounds have absolute exponents, also when $d$ varies.

\emph{Collinear updates.}
If the nonzero repeatable updates lie on a line, write them as $d_i=h_i\eta$ with $\eta$ primitive, $0<|h_i|\le W_*$. Call a count $n_i\ge W_*$ large. For consecutive large positions $i<j$, let $E_{ij}$ be the sum of the $\infty$-norms of all steps strictly between their batches, with multiplicity. If $n_i\ge W_*+E_{ij}$, subtract $s=|h_j|/\gcd(|h_i|,|h_j|)$ from $n_i$ and add $s h_i/h_j$ to $n_j$. The changes are integral, have magnitude at most $W_*$ and cancel in effect. In the intervening word only coordinates $k$ with $(d_i)_k>0$ decrease; each remains at least $(n_i-s)(d_i)_k-E_{ij}\ge0$. Both changed batches have nonnegative endpoints, contradicting minimality. The disjoint gaps contain only fixed steps and small counts, so $\sum E_{ij}=O(FW_*^2)$. Fixing all counts except the last large one, if any, therefore gives total fixed-step $1$-norm $O(dFW_*^3)$. A single system suffices, even with no batches: at most two fixed-word tests and at most one equation $y=x+n d_i$.

\emph{Which coordinates can be small?}
Suppose $\dim L=2$. Use two independent batch vectors as a basis. All restrictions of coordinate rows to $L$, their ratios when parallel, and inverses of independent pairs in this basis have numerators and denominators bounded by a polynomial in $W_*$, by two-by-two minors. At each checkpoint the working vector $Z$ lies in $o+L$, where $o$ is a representative chosen at entrance plus the fixed prefix effect. Thus
$\|o\|_\infty\le L_0+F$ and $\sum\|\Delta o\|_1\le F$.
A coordinate vanishing on $L$ is unaffected by changes of counts. The other coordinate rows span the dual plane. Group them by \emph{positive} proportionality on $L$.

The cone $L\cap\R^d_{\ge0}$ is pointed. If it is zero, each nonempty section $(o+L)\cap\R^d_{\ge0}$ is bounded. At any vertex two independent coordinates vanish, so every stock has norm at most $W_*^{O(1)}(1+F+L_0)$. Keep the whole witnessed word, whose charge is bounded by its two endpoint norms. Otherwise we distinguish two cases.
\begin{enumerate}[(i)]
\item If the cone is two-dimensional, the coordinate restrictions generate a pointed cone with two extreme classes $A_1,A_2$. Choose coordinate rows $x\in A_1$, $x'\in A_2$ and put $y=x'$. Every nonzero restriction outside these classes is a strictly positive combination of $x,x'$.
\item If the cone is a ray, the rows vanishing on that ray but not on $L$ form two opposite classes $A_1,A_2$. Both signs must occur, or one could perturb the ray transversely. Choose $x\in A_1$, $x'\in A_2$ and let $y$ be any coordinate positive on the ray.
\end{enumerate}
In both cases $x,y$ separate $L$, and $L\cap\ker x$ has a primitive integral generator $w\ge0$ with $yw>0$, of norm $W_*^{O(1)}$.

Put $K=8W_*^3$, $H=W_*K$. If a nonzero restriction outside $A_1\cup A_2$ has reading at most $H$, then
$\|Z\|_1\le W_*^{O(1)}(1+F+L_0)$.
Indeed in case (i) its positive combination bounds both extreme readings up to the offsets from $o$. In case (ii) the two opposite rows bound $xZ$, and the low row is independent of $x$. In either case invert the two readings on $L$.

Mark the first and last such checkpoints, if any, and keep the intervening word as one fixed block, charging only its endpoint norms. On each remaining portion cut at every interior checkpoint with a reading at most $H$ in $A_1$. These cuts and any internal marks are the block boundaries. Subdivide each nonfixed block at its interior checkpoints with a reading at most $H$ in $A_2$. These subdivisions are used only to choose the free counts.

\emph{One shared row and one private row per subblock.}
Let $y'$ be $x$ in case (i) and $y$ in case (ii), so $x',y'$ separate $L$. In a block consider changes $z_i$ to counts $n_i>K$ with updates $\delta_i$. Impose
\[
   \sum_{i\in J} x'\delta_i z_i=0\quad\text{for each subblock }J,
       \qquad \sum_i y'\delta_i z_i=0\quad\text{on the block}.
\]
A nonzero integral solution with $\|z\|_1\le K$ would allow both signs. The block endpoints are unchanged. At interior checkpoints every reading that can change exceeds $H$: at a subdivision boundary the $A_2$ readings are preserved. No change exceeds $H$, so one sign would improve the lexicographic choice.

Before imposing the shared row, the kernel is the direct sum of the private single-row kernels. Each has an integral basis over $\R$ consisting of vectors supported on at most two entries of magnitude at most $W_*$: use unit vectors at zeros and cancel each nonpivot entry against a pivot. If the sum had dimension at least two, take two such vectors $v_1,v_2$. Their shared-row values $r_1,r_2$ have magnitude at most $2W_*^2$. Take $v_j$ if $r_j=0$, and $r_2v_1-r_1v_2$ otherwise. This is the forbidden change of norm at most $K$.

Fix all counts at most $K$. Apart from the block between the marks, the total fixed cost so far is $W_*^{O(1)}F$. In each block, all but at most one subblock now have at most one free count, with nonzero $x'$-effect. In such an interior subblock we can fix that count too. Indeed, for a coordinate row $e_i^{\mathsf T}\in A_2$ write $e_i^{\mathsf T}=c_i x'$ on $L$, $c_i>0$. The minimum
\[
 \min_{e_i^{\mathsf T}\in A_2}\frac{Z_i}{c_i}
      =x'Z+\min_{e_i^{\mathsf T}\in A_2}(o_i/c_i-x'o)
\]
is between zero and $W_*^{O(1)}H$ at both ends. The second term varies by at most $W_*^{O(1)}$ times the \emph{local} fixed variation. This bounds the free count by a polynomial in $W_*$ times one plus the local fixed cost. Summing over disjoint subblocks costs $W_*^{O(1)}F$. The two end subblocks and the possible exception leave at most four counts per block. Compress the intervening fixed instructions into at most five maximal fixed words per block. Impose their guard and effect tests and the batch equations in order.

\emph{The scalar at a cut.}
If there is no internal cut, keep the single system. Otherwise number the distinct internal cuts $0,\ldots,m$. At cut $i$ fix the witnessed reading of $x$ and the translate $o_i+L$. The possible stocks lie on a line parallel to $w$. Let $v_i$ be its point with $yv_i=0$. The nonnegative real ray begins at
$v_i+w\max_{j:w_j>0}(-v_{i,j}/w_j)$.
The coordinates with $w_j=0$ are legal by the witness. The maximum is $1$-Lipschitz in maximum norm, and the first integral point $\beta_i$ is less than one step $w$ farther, by primitivity. The integral stocks are precisely $\beta_i+\N w$.

The minimum formula above, now for $A_1$, bounds the change of the $x$-reading between consecutive unmarked cuts by $W_*^{O(1)}$ times one plus the intervening fixed variation. At the first and last cuts and at or next to a mark, the $x$-reading is at most $W_*^{O(1)}(1+F+L_0)$: either the stock is bounded at a mark or an $A_1$ reading is low and the offsets are bounded. There are only constantly many such cuts. Inverting $x,y$ on $L$ bounds the total variation of the $v_i$; rounding to integral points adds at most two steps per difference. Thus
\begin{equation}\label{eq:variation}
 \|\beta_0\|_1+\|\beta_m\|_1+
 \sum_{i=0}^{m-1}\|\beta_{i+1}-\beta_i\|_1\le W_*^{O(1)}(1+F+L_0).
\end{equation}
Attach the first and last ray equations to the two outer blocks, leaving the external vectors variable. Only these systems use absolute cut bases. Let $T_i$ be the full relation between parameters of $\beta_i+u w$ and $\beta_{i+1}+v w$ realised by the chosen block, and $T$ their composition (equality between two separate scalar variables for a single cut). The witnessed pair is retained. Consecutive blocks use the same working vector at a common cut, so they expand into one run. Translation by $w$ gives closure under adding $(1,1)$.

\subsection{Finite progressions on the cut rays}
For one-turn simple linear path schemes in two counters, Claim~38 of the full version of~\cite{CJLO25} bounds the steps of the progressions obtained between two vertical lines in terms of the input step and the entire scheme size. Here the common direction $w$ lets us bound the step independently of the total fixed-word cost, even over many blocks.

\paragraph*{Passing a progression through a linear system}
We give the estimate used in Lemma~\ref{sm:links} and for the two outer blocks. For the internal blocks we will need a stronger one that does not multiply the step. All variables are nonnegative integers. When applying~\eqref{eq:pieces} directly to inequalities we count only the original variables.

\begin{lemma}\label{lem:packets}
Let $h\ge1$ be an integer. Any finite multiset of integers splits into packets of at most $h$ elements with sums in $h\Z$ and a remainder of fewer than $h$ elements. If every element has absolute value at most $D$ and one of $h,-h$ occurs at least $D$ times, the remainder can be chosen so that the subset sums of the retained elements contain every multiple of $h$ between zero and their sum.
\end{lemma}
\begin{proof}
Among the $h+1$ prefix sums of any $h$ elements two agree modulo $h$. Remove the intervening packet and repeat. For the second assertion reserve at least $D$ copies of the repeated value, partition the rest and discard the remainder. In units of $h$ the reserved copies give an integer interval of length at least $D$ containing zero. Each packet adds a choice of either zero or an integer $d$ with $|d|\le D$; the interval and its translate by $d$ cover an interval. The final interval contains both zero and the total.
\end{proof}
Consider a linear system $Cz\sim d$ with scalar input $u$, output $v$, and a solution with $u\in I=\{a,a+r,\ldots,a+rK\}$. Let $J$ be the factor in~\eqref{eq:pieces} after adjoining $u-j=a$ with fresh $j\in\N$. The image of $I$ contains a progression ending at $v$ with step $r'$ and first term $a'$ satisfying
\begin{equation}\label{eq:linear-image}
             r'\le Jr,\qquad a'\le (2+J)^{O(1)}(1+\|d\|_1+a+r).
\end{equation}
Use~\eqref{eq:residue} with modulus $r$ after adjoining $u-j=a$, not $u-rj=a$. The remainder has norm at most $J(1+\|d\|_1+a)+rJ^2$. Deleting any of the groups of $r$ copies preserves $j\equiv0\pmod r$ and $0\le j\le rK$. Thus the input stays in $I$.

In units of $r$, the groups contribute integers $t\in\{0,\ldots,J\}$ to the output. If each positive $t$ occurs fewer than $J$ times, their sum is at most $J^3$ and we take the singleton $\{v\}$. Otherwise use a repeated value as $h$ in Lemma~\ref{lem:packets}. Keeping the remainder and choosing among the other groups gives a progression ending at the total, of step at most $J$ and first term at most $J^2$. Restoring the units and the base gives~\eqref{eq:linear-image}.

\paragraph*{Translation along a cut ray} In block $i$ put $\omega_i=1+\sum_\pi c(\pi)+\|\beta_{i+1}-\beta_i\|_1$, summing over its fixed words. Use a variable left base $b\in\N^d$ and right base $b+\Delta_i\ge0$, where $\Delta_i=\beta_{i+1}-\beta_i$. Impose the net equation from $b+uw$ to $b+\Delta_i+vw$ and all prefix tests by substituting the initial vector plus the cumulative effect. The right sides have total norm $O(\omega_i)$. Apart from the columns of $u,v$ and at most four free counts, the matrix consists of the columns of $b$. These have disjoint supports and unit entries: a prefix test uses just one coordinate of $b$. Expanding any minor on the at most six other columns therefore bounds it by $W_*^{O(1)}$, since there are $O(d+1)$ rows. This is why the estimate is uniform in the number of guards.

For any $(u,v)\in T_i$, decompose a solution with $b=\beta_i$ (without imposing this equality) by~\eqref{eq:pieces}. Its scalar coordinates give a base $b_*$ of norm at most $C\omega_i$ and homogeneous pairs $(\ell_j,t_j)\in\{0,\ldots,C\}^2$, where $C=W_*^{O(1)}$ works in every block and both orientations. In particular each witnessed chain has decompositions
\begin{equation}\label{fo:block}
       (u_i,u_{i+1})=(A_i,B_i)+\sum_j(\ell_j,t_j)
\end{equation}
with $(A_i,B_i)=b_*$ in block $i$. By~\eqref{eq:variation} we have $\sum_i(1+A_i+B_i)\le W_*^{O(1)}(1+F+L_0)$.

Absorb some of these summands into $b_*$ to give a new base $b'$, and choose a subset $\mathcal J$ of the rest. The new full solution has bases below the prescribed ones with unchanged difference. Translating by the common decrease in the two bases restores them. A further translation along $w$ gives
\begin{equation}\label{eq:translated-pairs}
 u'\ge b'_1+\sum_{j\in\mathcal J}\ell_j
 \quad\Longrightarrow\quad
 \left(u',\ u'+b'_2-b'_1+\sum_{j\in\mathcal J}(t_j-\ell_j)\right)\in T_i .
\end{equation}
Each selected difference costs its own input $\ell_j$. This permits deletion from the given multiset, not arbitrary repetition. We may omit zero differences, since translating at the original $u$ restores their common input and output.

\emph{One block.} Given $u\in I=\{a,a+r,\ldots,a+rK'\}$ and $(u,v)\in T_i$, seek a progression in $T_i(I)$ ending at $v$. Let $s=\max(C,r)$. If each nonzero difference occurs fewer than $s$ times, absorb all of them into $b'$. There are at most $2Cs$ such summands. Every $u'\in I$ between $b'_1$ and $u$ now gives $u'+b'_2-b'_1$. These outputs end at $v$, with step at most $r$ and first term at most $a+b'_2+r$.

Otherwise reserve $s$ copies of one difference $\pm h$, $1\le h\le C$. Apply Lemma~\ref{lem:packets} to the nonzero differences with these copies reserved, absorbing its remainder into $b'$. At input $u$ every subset satisfies~\eqref{eq:translated-pairs}. The step-$h$ interval in the proof of the lemma thus joins $v$ to the entire interval obtained from the reserved copies alone, of span $sh$.

Keeping only the reserve available, decrease $u$ in steps of $\lambda=\operatorname{lcm}(r,h)$ while the input remains at least $a$ and covers $b'_1+\sum_{\rm reserve}\ell_j$. It stays in $I$, and successive output intervals still meet since $\lambda\le rh\le sh$. At the least such input $u_0$, omitting all reserved copies gives $u_0+b'_2-b'_1\le a+b'_2+Cs+\lambda$. Take the grid segment from this term to $v$, or just $\{v\}$ if the term exceeds $v$. In both cases $b'_2\le C\omega_i+2C^2s$. The resulting step is at most $\max(r,C)$ and the first term at most $a+C^{O(1)}(\omega_i+r)$.

\emph{Composition.} Put $G=1+F+L_0$. By~\eqref{eq:variation} and the fixed-word charges, $\sum_i\omega_i\le W_*^{O(1)}G$; each $\omega_i$ includes one unit for its block. For $v\in T(I)$ choose a witnessing chain. Start with the prefix of $I$ ending at its input and pass a progression to each successive output of the chain. Every step is at most $\max(r,C)$. The total increase in first terms is therefore at most
\[
    C^{O(1)}\sum_i\bigl(\omega_i+\max(r,C)\bigr)\le E G(1+r),\qquad E=W_*^{O(1)}.
\]
With just one cut $T$ is equality. Reversing the same blocks exchanges their endpoint rays and preserves both the fixed-word charges and the norms of the base differences. The same estimates therefore hold for $T^{-1}$.

Taking $D=W_*^{O(1)}$ to cover $C,E$ and the block bounds proves Lemma~\ref{lem:scheme} with $A_0=DG$.

Parallelism is essential. Between the rays $(u,0,u)$ and $(0,v,v)$ the sole loop $(-1,2,1)$ forces $v=2u$. For $r>D$ the image of $0,r,\ldots,nr$ has step $2r$, so no progression of step at most $r$ ending at $2nr$ can have first term bounded independently of $n$.

\subsection{Linear dependence on the endpoints}\label{sec:linear}
A bound on the heights at block boundaries alone would count the initial vector once per block. To avoid this loss we first bound the height, then charge short replacements to disjoint portions of the fixed steps, allowing a bounded overlap between scales.

\paragraph*{Matching the changes of one coordinate}
We use the following decomposition both to shorten a planar word and to vary its displacement. Fix an expansion of the batches. A packet using two batches is \emph{open} at the cuts between them, from just after the first batch to just before the second. These cuts form its \emph{span}. Its transfer is the change due to the copies in the first batch.

\begin{lemma}\label{lem:layers}
Consider an integer height $z$ starting at zero. Its changes consist of $m$ batches, with change per copy of magnitude at most $M\ge1$, and fixed steps of total absolute change $f$. Write $z_*$ for its final height. Apart from at most $f+|z_*|+O(mM^2)$ copies, the batches split into packets of zero net change, each a single zero step or at most $2M^2$ copies from two opposite batches. The nonempty spans are disjoint or nested, allowing equality. At each cut between instructions the transfers of the open packets have the sign of $z$ there and total magnitude at most $|z|$. Thus erasing any set of packets moves each such height towards zero without crossing it. With no fixed changes, erasing all packets leaves every such height between $0$ and $z_*$ up to $O(mM^2)$.
\end{lemma}
\begin{proof}
Make each copy of a zero step a singleton packet. Expand the other changes into unit moves and append artificial moves back to zero. Match each departure across an integer level away from zero to its first return. At each cut the pending departures have one sign and number exactly $|z|$. The matching is noncrossing. At most $f+|z_*|$ batch moves meet fixed or artificial moves. Only $O(m)$ different batch pairs are matched: contract each batch interval, discard the other vertices and merge parallel edges to get a simple outerplanar graph.

For a linked pair of absolute step sizes $a,b$ group its matches in sets of $\operatorname{lcm}(a,b)\le M^2$, leaving fewer than $M^2$ unused. Each group uses an integral number of copies at both ends. Within a batch the moves have one sign, so regrouping into copies preserves monotonicity. The span assertions follow from noncrossing and the pending departures. If $f=0$, the moves matched to the artificial end all have the sign of $z_*$; only the unused matches contribute the stated error.
\end{proof}

For packets carrying integer gains of magnitude at most $J\ge1$ we will also use a cancellation bound. Keep a smallest subcollection of the same total gain. It contains no nonempty zero sum, so the smaller of the positive and negative totals in absolute value is at most $2J^2$. Indeed, starting at zero, add a gain opposing the current sum until one sign runs out. If either sign is absent there is nothing to prove. Otherwise the successive sums lie in $[-J,J]$ and are distinct, so the exhausted sign contributed at most $2J$ terms.

\begin{lemma}\label{lem:planar-linear}
Consider a list of fixed steps and batches $\delta^t$, $t\in\N$, in $d$ coordinates. Let $F$ be one plus the number of instructions and the sum of the norms of the fixed steps. Suppose the batch vectors have infinity norm at most $M\ge 2+d$ and span a space $V$ of dimension at most two. If the list takes $x$ to $y$, it does so in at most
$M^{O(1)}(F+\|x\|_\infty+\|y\|_\infty)$
steps, counting every copy of a batch vector separately.
\end{lemma}
\begin{proof}
Discard zero batch vectors. In rank at most one the collinear case of Lemma~\ref{lem:scheme} fixes all but at most one count at cost $M^{O(1)}F$. The remaining count is bounded using any coordinate it changes. Suppose now that the rank is two. Call two coordinate forms independent if their restrictions to $V$ are independent. Each restricted form is a linear combination of any independent pair with coefficients of magnitude at most $2M^2$, by a two-by-two minor. This estimate remains valid on sublists, even if the span drops.

\emph{Small endpoints allow small height.}
Put $B_*=F+\|x\|_\infty+\|y\|_\infty$. We first show that there is an expansion of peak $M^{O(1)}B_*$. Here and in the rest of the proof we use checkpoints both before and after each instruction. Apply the construction of Lemma~\ref{lem:scheme} to the lexicographically least expansion, with $L_0=\|x\|_\infty$. If $V\cap\R^d_{\ge0}=\{0\}$, all stocks already satisfy the bound. Otherwise mark \emph{every} checkpoint with a low nonzero restriction outside $A_1\cup A_2$ and add the two endpoints. Their norms are $M^{O(1)}B_*$. Work between consecutive marks, keeping the same plane even if the span drops. No long middle word is frozen: the block construction leaves at most four free counts per block and freezes steps of total cost $M^{O(1)}F$ on the piece. Indeed its restriction is still lexicographically least at its own ends.

When there are internal cuts, substitute the fixed outer vector and the adjacent cut ray in each outer block. Only the cut scalar and at most four counts remain, so~\eqref{eq:linear-image} gives a progression ending at the witnessed scalar with step $M^{O(1)}$ and first term at most $M^{O(1)}B_*$. For the internal blocks the multiplier in~\eqref{eq:select} is one, all step bounds are $M^{O(1)}$ and the allowances sum to $M^{O(1)}B_*$ by~\eqref{eq:variation}. Thus all scalars can be chosen at most $M^{O(1)}B_*$. If all witnessed scalars are at least $V_*$, we can keep this lower bound and use $M^{O(1)}(B_*+V_*)$ as upper bound: the floor enters~\eqref{eq:select} only once. Fix the block endpoints and substitute prefix effects for all intermediate vectors. At most four variables remain, so~\eqref{eq:pieces} gives counts of the same order even for a single block. The fixed steps and these counts bound all intermediate vectors in each block. This proves the height bound.

\emph{One class of guards.}
Let $D=F+\|y-x\|_\infty$. Temporarily require nonnegativity only in
rows whose nonzero forms are proportional to one coordinate $U$,
and in rows vanishing on $V$. We claim that a feasible list for
these guards has an expansion with the prescribed displacement and
length $M^{O(1)}D$. One may also impose no varying guards and take
any nonzero $U$. Choose a second coordinate $U'$ independent of $U$.
The pair of net changes in $U,U'$ determines all net changes since
the fixed steps are prescribed.

In a guarded row with nonzero form write its content as $\alpha U+c$. The coefficients
$\alpha$ and their reciprocals have magnitude at most $2M^2$.
The offsets are fixed by the initial point and fixed steps.
Consequently the allowed integer values of $U$ form a nonempty
interval at each position, possibly unbounded on one or both sides.
Its finite bounds change only at fixed steps, with total variation
$M^{O(1)}F$ by taking maxima and minima of the individual bounds
and rounding. Rows vanishing on $V$ are automatic.
Let the baseline be the initial value of $U$ clipped to this interval
at each position. Its variation is also $M^{O(1)}F$. Subtract the
baseline and denote the resulting integer height by $z$.
It starts at zero, ends at magnitude $M^{O(1)}D$ and the permitted
intervals for it contain zero.

Apply Lemma~\ref{lem:layers}. The fixed changes of $z$ cost $M^{O(1)}F$, so apart from $M^{O(1)}D$ copies we have packets, each with zero $U$-effect and an integral $U'$-gain of magnitude at most $2M^3$. Their total gain is bounded in absolute value by $M^{O(1)}D$, by subtracting the fixed and unpaired steps from the prescribed displacement. The cancellation bound leaves at most $M^{O(1)}D$ packets of the same total. All tested heights remain legal by the lemma and monotonicity within each batch. This proves the one-class estimate.

\emph{Choosing short pieces.}
For each position $v$ put
$h(v)=1+\min_{i,j}\max(v_i,v_j)$, where the minimum ranges over independent pairs of rows.
Add one zero marker at the end of each batch, also for a batch with
zero copies. Define a nondecreasing time $\tau$ along an expansion
by charging one for each marker and $1+\|e\|_1$ for each fixed
step $e$, charging nothing for individual batch copies. Its total
is at most $F$. For a segment between any two positions, the
sublist cost is at most $3+\Delta\tau$, allowing for partial
batches. The height bound gives a realisation with all
$h\le H_*$ for an integer $H_*=M^{O(1)}B_*$. Among realisations with heights
$h\le H_*$, lexicographically minimise the histogram of $h$ at
all positions, counting first the positions of largest height
and so on downwards. This minimum exists by well-ordering.
A replacement strictly reducing the maximum of $h$ on a sublist
would improve the histogram. Markers outside the sublist and all outside
unit positions are unaffected. If a cut splits a batch, its two
parts concatenate as repetitions of the same update.

Select a minimising independent pair at each position, using a
fixed rule to resolve ties. Say a position has scale $R$ when
$R\le h<2R$ for a power of two $R\ge1$. Fix a small
$\epsilon=M^{-O(1)}$ with $0<\epsilon<1/10$, chosen below.
For a given scale and selected pair $i,j$, record a cell by the
two integers
$\lfloor v_i/(\epsilon R)\rfloor,\lfloor v_j/(\epsilon R)\rfloor$.
There are $O(d^2\epsilon^{-2})$ choices including the pair.

Starting at the first position $u$, take the last position $v$
of the same scale, pair and cell with
$\tau(v)-\tau(u)\le\epsilon R$, allowing $v=u$.
Keep the single step immediately after $v$ if it exists and resume
at its destination. Perform all these selections on the original
minimiser. For each chosen segment the endpoint distance is at most
$C\epsilon R$ for $C=M^{O(1)}$, since the fixed effects have total
norm at most $\epsilon R$ and the pair controls the batch plane.
If $\epsilon R<1$, the pair agrees exactly and there is no fixed
step or marker. The segment is empty or can be erased.
Otherwise the parameter $D'$ of the one-class estimate on this segment satisfies $D'\le (4+C)\epsilon R$. At the start of the segment
the rows of value below $R/2$ have rank at most one on $V$, since
$R\ge 1/\epsilon> 2$. Apply the one-class estimate with only those
guards. All intermediate displacements are at most $C'\epsilon R$
for $C'=M^{O(1)}$. Take $\epsilon$ small enough that $C'\epsilon<1/2$.
The other rows stay nonnegative, and the resulting segment costs
at most $M^{O(1)}R$ steps including the one preserved step.
These replacements need not preserve the histogram. They are made
on disjoint segments after making all the selections.

\emph{Charging visits at different scales.}
Starts for a fixed scale, pair and cell are more than $\epsilon R$
apart in time by the last-visit rule. To avoid a logarithmic factor
in summing over scales, we use offsets determined solely by the fixed
steps of the list. For an independent pair $i,j$ write
$v_k=a_k v_i+b_k v_j+c_k(\tau)$
at all positions of the minimiser. Here $|a_k|,|b_k|\le 2M^2$,
and the offset is well-defined at a given time since batch updates
preserve it. Interpolate linearly on intervals with no intermediate
time values, and extend constantly outside the time domain.
Each function $c_k$ is $(1+4M^2)$-Lipschitz by the time charge for
fixed steps. Throughout this paragraph the offsets depend on $i,j$.

Consider a selected start $u$ of scale $R\ge1/\epsilon$ with chosen
pair $i,j$. Call a position small for this start if it has the same
chosen pair and $h\le\epsilon R$. If on one side in the order of
positions there is no small position within time $2\epsilon R$,
charge the interval of times on that side at distances between
$\epsilon R/2$ and $\epsilon R$ from $\tau(u)$. Call this a charge
of the first kind. At a common time, for the same pair, two such
charges of scales $R$ and $R'\le\epsilon R/2$ cannot occur.
Indeed the smaller start would lie strictly on the chosen side of
the larger start within time $2\epsilon R$, and would have
$h<2R'\le\epsilon R$. Thus the number of simultaneous scales of
the first kind for any pair is at most $2+\log_2(2/\epsilon)$.

In the remaining case choose two small positions $l,r$ bracketing
$u$, both within time $2\epsilon R$. Their vectors differ by at
most $C''\epsilon R$ in maximum norm, for $C''=M^{O(1)}$, by
the two selected rows and the total fixed drift.
The intervening sublist has cost at most $7\epsilon R$.
For a sufficiently large $L=M^{O(1)}$, some coordinate satisfies
$R/L\le l_k\le R$.
Here $l_k$ means the value at the earlier position.
To prove the assertion, suppose there is no such coordinate.
Retain the rows with $l_k<R/L$. They include $i,j$ when
$\epsilon<1/L$. On these rows the initial and final $\infty$-norms are respectively below $R/L$ and at most $R/L+C''\epsilon R$. Apply the height bound to the projected sublist. There is a realisation with
all retained values at most $C_1(R/L+\epsilon R)$ for an absolute
polynomial $C_1$ in $M$. If the sublist has rank at most one use
the rank-one argument at the beginning of the proof.
Lift using the same counts. The final vector is unchanged by
injectivity on $V$. At every position, subtract the fixed prefix
effects and express the resulting displacement by rows $i,j$.
Thus the distance from $l$ in all coordinates is bounded by
$C_2(R/L+\epsilon R)$ with $C_2=M^{O(1)}$. Choose $L$ large
and then $\epsilon$ small so both bounds are at most $R/3$.
Every omitted row starts above $R$, so the lift stays nonnegative.
The new $h$ is at most $1+R/3<R$ throughout this sublist,
contradicting histogram minimality because the old sublist contained
$u$. All constants here are independent of $L$ and $\epsilon$.

In this case charge the time interval
$[\tau(u),\tau(u)+\epsilon R/2]$ and call this a charge of the
second kind. By $l_i,l_j\le\epsilon R$ and the Lipschitz bound,
the selected coordinate $k$ satisfies
$R/(2L)\le c_k(t)\le 2R$
at every charged time $t$, on decreasing $\epsilon$ by another
polynomial factor if necessary. At fixed $t$ and fixed pair,
a given $c_k(t)$ can belong to this range for at most
$2+\log_2(4L)$ dyadic scales. There are only $d$ choices of $k$.
This gives a polynomial bound on the number of simultaneous scales
of the second kind as well.

For each scale, pair and cell, the separation of starts permits at
most three charges at a time. The total multiplicity is therefore
$M^{O(1)}$, since $L$ and $1/\epsilon$ may both be chosen polynomial
in $M$. All charges lie in $[-\epsilon H_*,F+\epsilon H_*]$ and
each has length $\epsilon R/2$. Integrating shows that the sum of
the charged scales with multiplicity is at most
$M^{O(1)}(F+H_*)$. The smaller scales $R<1/\epsilon$ satisfy this
same bound by direct separation in time, summing at most
$1+F/(\epsilon R)$ starts per cell per scale. Combining the cost
of the selected segments proves the lemma.
\end{proof}
\section{Components of small cycle dimension}\label{sec:small}

We now allow the number of physical counters to be part of the input. If all cycle effects lie in one three-dimensional space, the source and the crossing edges determine its translate at each visit. One more independent reading then fixes a translate of a plane, and Lemma~\ref{lem:scheme} reduces the internal cuts to scalar choices. When successive components use unrelated three-dimensional spaces, even the first translate may be unknown. We must then describe both endpoint \emph{vectors} of an ordered list of planar paths without introducing a system of equations for every path.

For a visit as in Section~\ref{sec:central}, write $V$ for its cycle space, $\dim V$ for its rank and $C$ for its cone of cycle effects. A row is active on a space if its restriction is nonzero. At a state $q$ the stock of a visit starting at $X$ belongs to
$X+o(q)+V$,
where $o(q)$ is the effect of any simple path to $q$ from the entrance. Indeed, close two control paths by a common return. For a chain, the \emph{joint space} is the sum of the visit spaces and the \emph{joint rank} is its dimension. The same observation holds with this space and offsets along the prescribed crossings. We call a visit \emph{anchored} if a basis of $V^\perp$ has prescribed readings at entrance; these give separate equations at exit by the offsets. We never replace the physical guards by nonnegativity in a basis of $V$.

As in Section~\ref{sec:central}, fix a successful reference run. In a record we call the information used to join it to other records \emph{public} and the data used only to recover the individual paths \emph{private}. A replacement must retain a reference assignment at the same ports, even if the path between them changes.

A \emph{support refinement} retains the edges of the reference path and takes its SCC itinerary in this subgraph, keeping the particular crossing edges. There are at most $|Q|$ visits after such a refinement of a route. In each resulting visit the local path visits every state and traverses every edge. We call such a visit \emph{supported}. Unless noted otherwise $G$ denotes a unary graph size, including $d$ but not stocks, and polynomial bounds in $G$ have absolute exponents.

\subsection{Heights and short schemes}

\begin{lemma}\label{sm:heights}
Project a visit onto any subset of counters for which the projected cycle space has dimension at most $k$. For $U\ge1$ there are $H_k,L_k$, polynomial in $G+U$ for fixed $k$, independent of the initial stock, with the following property. If a run in the projection from that stock reaches $H_k$ separately on each retained counter, a run of length at most $L_k$ from the same projected configuration reaches $U$ simultaneously on all of them. There is no final-state requirement.
\end{lemma}
\begin{proof}
Write $q=|Q|$. Take $H_0=U+qW$, $L_0=0$ by the state offsets. For $k>0$ put
\[
 b=U+WL_{k-1}+1,\quad M=q(1+db)^k,\quad
 L_k=M+L_{k-1},\quad H_k=b+H_{k-1}+W(M+1).
\]
When the rows below $b$ have rank $k$ on the projected space, the projected configuration is specified by the state and $k$ such independent readings with their names. There are at most $M$ possibilities for the fixed source. Stop when this rank first falls below $k$. If it never does, any two projected configurations of the run can be joined in their order by at most $M$ steps by erasing exact repetitions. A row low at the end could not have reached $H_k$. Likewise the prefix to the stopping point shortens to length at most $M$, and every earlier stock in the original prefix is within $W(M+1)$ in maximum norm of the stopping stock. Thus every row low there still reaches $H_k$ in the suffix. Apply induction from there to just these rows, on the same control graph. All other tested rows can pay the new suffix from $b$.
\end{proof}

Here and below a basis of at most $k$ physical coordinates separates a $k$-space. For fixed $k$, simple effects in it have only $G^{O_k(1)}$ different projections, and all other coordinates are recovered by minors of order at most $k$. This gives the same polynomial bound for integral relative facet normals, for a form exposing any face (sum the incident normals), and for a minimal nonnegative dependence among coordinate restrictions (support at most $k+1$). The construction in Section~\ref{sec:choice} now gives short positive returns for every specified projection admitting a strictly increasing circulation, under the separate-height hypothesis. For an approach at a prescribed floor to a prescribed state, prepay the final simple journey in Lemma~\ref{sm:heights}.

The fixed-dimensional scheme bound of~\cite[Theorems~3.3--3.4]{FYZ24} allows the exponent to depend on $d$. We need a uniform exponent, even when consecutive visits use different planes.

\begin{lemma}\label{sm:scheme}
On a feasible route whose individual visits have rank at most two there is a positive path scheme through the given endpoints respecting the route, of one-copy length $G^{O(1)}$.
\end{lemma}
\begin{proof}
Refine by support. Rows vanishing on the space of a visit now have legal state offsets and need not be tested in choosing the scheme. In rank zero a simple path suffices. We prove the assertions for ranks one and two successively.

First suppose that both endpoints are \emph{deep}: all active readings reach or exceed a polynomial threshold to be chosen below. Apply Lemma~\ref{lem:conductor} to the set of simple effects, with group $\Lambda$ and conductor $a$. Let $\gamma$ be a simple entrance-to-exit path and $\theta$ a short closed tour from the entrance visiting every vertex. Put $v=Y-X-\eff(\gamma)-\eff(\theta)-a\in\Lambda$, by closing paths with a common return. If $v\notin C$, a relative facet of $C$ has a small integral inward normal $p$ with $pv<0$. Charge the edges by~\eqref{eq:cost}. The total charge on the reference run is polynomial by the inequality for $v$ and the simple-path bound on the potential. Retain the positive edges and the actual zero-charge itineraries. Their cycles all lie in $V\cap\ker p$; apply the lower-rank assertion. In rank two this gives a list with \emph{joint} free rank at most one.

Otherwise intersect $C$ with the closed orthant of $v$, imposing equality on its zero coordinates. Each extreme ray of this pointed cone has an actual return along it of polynomial length at some vertex. On the relative boundary of $C$ this follows by generation on a supporting line. In the relative interior take a small nonzero lattice vector $w$ on the ray, by minors in a simple-effect basis. For a polynomially large integer $m$, $mw-\eff(\theta)-a$ belongs to $C\cap\Lambda$ by the relative facet inequalities. Insert a short representation of $mw-\eff(\theta)$ on $\theta$, by Lemma~\ref{lem:conductor}. Write $v$ conically using at most two such actual return effects, floor their coefficients and call the remainder $r$. Insert a short representation of $a+r$ on $\theta$, as well as the indicated return powers at their own roots, then follow $\gamma$. At copy boundaries the loss below the lesser endpoint in each coordinate is at most the fixed variation, since the powers agree in sign coordinatewise. One further copy variation pays inside a return. A polynomial threshold $D$ covering these bounds therefore suffices for depth. Omit unused powers.

Use this construction between the first and last deep configurations, isolating adjacent edges. On the remaining shallow parts first erase repetitions of configurations. In rank one the vertex and one low active reading with its name specify the configuration, giving polynomial length. In rank two mark configurations where two independent rows are at most $D+W$. Again there are only polynomially many possibilities. Isolate marks and incident edges. On an unmarked gap choose a row below $D$ at each configuration. Successive choices are parallel on $V$, or the first configuration would be marked. Normalise the chosen rows by $e_i^{\mathsf T}=c_i e_a^{\mathsf T}$ on $V$ using one of them, $a$. The absolute ratios and their reciprocals are polynomially bounded. The difference $Z_i/c_i-Z_j/c_j$ varies by polynomial amounts on the visit by state offsets. At a change of chosen row it is itself polynomially bounded, hence so it is everywhere for that pair. Add these differences along a simple path in the connected graph of changes, of length at most $d-1$. Thus $Z_a$ is polynomially bounded throughout the gap. Store it exactly in control, retaining all physical updates. Every new cycle restores it, so the rank-one result applies in this polynomial lift. Combining the schemes proves the assertion.
\end{proof}

\subsection{Planar cuts with many physical guards}

We use $U,F$ as in Section~\ref{sec:records}, taking $F\ge2$. Call a position of a repeatable update in~\eqref{eq:norm} a \emph{slot}. On a route of \emph{joint} rank at most two, Lemma~\ref{sm:scheme} gives $U,F\le G^{O(1)}$ with all slots in a single plane. At ends of maximum norm $M$ the length bound of Lemma~\ref{lem:planar-linear} is therefore $G^{O(1)}(1+M)$.

\begin{corollary}\label{sm:public}
A rank-two visit with all rows active, or with all its vertices visited, has a record with $(2+d)^{O(1)}$ affine rows and variables, no link, and entries bounded by $G^{O(d+1)}$. Its decoded length is bounded by $G^{O(d+1)}(1+\|z\|_1)$ on assignment $z$. The same holds for a chain of joint rank at most one without either proviso.
\end{corollary}
\begin{proof}
Use Lemma~\ref{sm:scheme} and the collinear reduction for joint rank one. If the visit has inactive rows, all vertices have been visited. For each such row retain the largest lower bound on the entrance value imposed by the state offsets, together with its net equation. We can then omit it from the tests. Apply the deep and shallow constructions of Lemma~\ref{sm:scheme} to the original visit, \emph{without} first refining its support. Otherwise we might need a public system for each of many rank-two visits. The deep part has at most two powers or a collinear list. Once the joint rank has fallen to at most one, a support refinement is harmless: a single collinear reduction covers the whole list. On each shallow part join the first remaining mark to the last of its independent-pair type and resume strictly afterwards. There are at most $\binom d2$ joins, with intervening unmarked gaps handled as before by a polynomial lift and the collinear reduction.

On a join the two named readings at both ends are polynomial. Test these two rows first. By the joint planar length bound in that projection there is a polynomial-length word. It has the right net on all rows by injectivity and the state offsets. If a guard fails, its entrance is at most $W$ times this length and its exit differs by a polynomial amount. Add this row at its true endpoints and repeat. The length estimate multiplies one plus the tested endpoint bound by only a polynomial in $G$ each time. After at most $d$ additions keep the resulting fixed word by its net and deficits. This does not require the replacement to stay shallow.
\end{proof}

\subsection{The flow cone and simultaneous choices}\label{sec:surviving}

For a route of $s$ visits start with~\eqref{tt:flow} in dimension $d$, including the exterior configurations and the signed crossing equations. Write $\partial_i,\Delta_i$ for the incidence and effect matrices of visit $i$. Both sides of crossing $i$ have the same rate $r_i$. The recession cone, the \emph{route flow cone}, is
\begin{equation}\label{sm:cone}
 r_0=r_s=0,\qquad \partial_i f_i=0,\qquad r_i=r_{i-1}+\Delta_i f_i,\qquad f_i,r_i\ge0 .
\end{equation}
In particular crossing updates disappear only from homogeneous equations. Write $R_i$ for the projection onto $r_i$, $V_i$ for the visit space, and $W_i$ for the cycle space on the union of edges of visit $i$ which can have positive count in~\eqref{sm:cone}. One can test support and containment of $R_i$ in a specified subspace by polynomially many rational linear programs, testing both signs on an annihilator basis. The spaces themselves follow by linear algebra, for instance by taking the image of the incidence kernel inside each SCC (a positive circulation there allows every signed circulation to be expressed as a difference).

\paragraph*{The surviving face}
In later trials we retain~\eqref{tt:flow} on the open visits and all affine rows of the records, omitting scalar links and any deferred tests. Apply Lemma~\ref{sm:trial} before pinning private counts. We give the geometric interpretation in any dimension. Suppress the visit index and use the notation $r,f^-,m,f^+,s,f,J,l$ of the lemma. Let $F$ be the smallest face of the cycle cone $C$ containing $s-r$ and put $H=\operatorname{span}F$.

Both $p_-$ and $p_+$ expose exactly $F$. Indeed, on cycles the potentials cancel. Both prices are nonnegative on $C$, vanish on $s-r=\Delta f$ and charge strictly every cycle containing a bounded edge. Conversely one can subtract from $f$ a small positive multiple of any cycle on its support. The effect of this cycle therefore belongs to $F$. By cycle decomposition the zero face of either price is exactly $F$. In particular $F$ is proper if and only if some edge is bounded, since every edge lies on a cycle. Any exposing form for $F$ gives zero toll on the support of $f$ in~\eqref{eq:cost}.

The same $F$ is obtained from \emph{any} covering direction of the original system, since its flow has the same support. For its entrance rate $r'$ the coordinates outside $J$ are precisely those that can be positive in $(r'+H)\cap\R^d_{\ge0}$. Indeed $l$ annihilates $H$ and $lr'=0$ by the equal split. Conversely $m-r=\Delta f^-\in H$ and $r'-\epsilon r\ge0$ for sufficiently small $\epsilon>0$, so $r'+\epsilon(m-r)$ works on all these coordinates at once. The translate matters: between a loop $e_1$ and a loop $-e_2$, with zero-update crossing edges and zero exterior stocks, a loop $e_2-e_1$ can transport arbitrarily much stock, although its span contains no positive vector.

\paragraph*{When every edge is unbounded}
Now $H=V$. If $J$ contains an active row, restrict $l$ to the active rows and take a minimal positive dependence on this support. This gives a nonnegative integral annihilator of graph-bounded size supported on at most $1+\dim V$ active rows. All these readings are bounded throughout by Lemma~\ref{sm:trial}(ii), and $f>0$ has zero effect on them \emph{coordinatewise}, since both port rates vanish there.

Otherwise apply Section~\ref{sec:execute} on the active rows once the separate heights hold. For any covering integral direction the same returns work: its zero-rate sets agree with those of the split direction. An inactive row has equal rates at the two ports. At positive rate it satisfies the same prefix estimates. At zero rate the pinned entrance and state offsets give exactly the reference readings, legal on a supported visit. Thus~\eqref{sm:euler} and~\eqref{fo:bins} still apply.

\paragraph*{Inheriting an anchor}
Suppose the surviving face $F$ of a separated, anchored visit of rank $k$ is a facet of $C$. Let $p$ be a graph-sized integral exposing row, nonnegative on $C$. On $V$ we have $p_+=\gamma p$ for $\gamma>0$; indeed both have kernel $H$ there. On any simple effect $v$ outside the facet, $1/\gamma=pv/(p_+v)\le pv$. Take a small solution $x_0$ of the entrance anchor equations by minors, not the reference stock. At state $q$ use $x_q=x_0+o(q)$ as representative. Then
\begin{equation}\label{sm:level}
                 pZ=px_q+(p_+Z-p_+x_q)/\gamma .
\end{equation}
Thus Lemma~\ref{sm:trial}(iii) bounds the absolute reading of $p$ as well, with the cost of $x_q$ determined by the graph, anchor matrix and anchor readings. Both port rates lie in $V$ and are annihilated by $p$. Obtain this estimate \emph{before} adding comparisons between the ports. For example, on a single $+1$ loop the comparison $Y=X+1$ fixes the count without bounding $X$.

Cut at bounded edges. Each child of rank $k-1$ spans $H$ and at its own entrance $q(Z)$ inherits the translate $(x_q+V)\cap\{z:pz=pZ\}$. Pin the corresponding readings separately at its ports. Similarly, storing an active coordinate in the control places all child cycles in the kernel of that row on $V$; in rank $k-1$ the old anchor and the entrance label determine the new translate.

\paragraph*{The rank of a route}
For a subspace $S\subseteq\R^d$ put $\varepsilon_i(S)=0$ if $R_{i-1}\subseteq S$, and $\varepsilon_i(S)=1$ otherwise. Define
\begin{equation}\label{sm:route}
       h_i(S)=\dim S+\varepsilon_i(S),\qquad
       h=\max_i h_i(V_i).
\end{equation}
We call $h$ the \emph{route rank}. It is computed on the original route, before any support refinement. The extra unit records whether the flow equations allow unbounded variation of the entrance translate modulo $S$, not the dimension of that variation. Indeed, when the affine system is feasible, its image modulo $S$ is bounded exactly when the projected recession cone vanishes. This need not mean that the translate is unique. Nor does a flow direction assert the existence of a run.

Always $h\le\min\{g,g_{\rm scc}+1\}$. More generally, if the route splits into two consecutive intervals each of joint rank at most $m$, then $h\le m$. Only visits of rank $m$ need checking, and each fills the space of its interval. By~\eqref{sm:cone}, $r_{i-1}$ is both the sum of the preceding circulation effects and the negative sum of the effects from visit $i$ onwards. Use the first expression in the first interval and the second in the second. The same argument works for a single interval.

For example, take three successive states with zero-update crossing edges and zero outer stocks. The first has a loop $e_{m+1}$, the middle has loops $\pm e_1,\ldots,\pm e_m$, and the last has a loop $-e_{m+1}$, where $m\ge2$. The middle can carry any nonnegative multiple of $e_{m+1}$, so $h=m+1$. Changing the last loop to $+e_{m+1}$ forces this rate to vanish and gives $h=m$, without changing any of the three cycle spaces. If instead we delete the negative loops in the middle, $h$ stays at $m+1$ but $W_2=\{0\}$: no positive change in the first $m$ coordinates can be undone.

\paragraph*{Preparing the visits}
We can use $V_i$ directly or first cut visit $i$ down to $W_i$. In the latter case retain every occurrence outside the union support as a fixed step. Their total number is at most $(1+B)2^{\mathrm{poly}(\binsize)}$ by Lemma~\ref{sm:trial}. Refine the intervening paths by their actual supports, retaining all crossings. For the direct choice just refine the original path. Thus for the chosen $S=V_i$ or $W_i$ all resulting cycles lie in $S$. The directly refined visits number at most $|Q|$ over the route. After cutting, each interval between fixed steps still gives at most $|Q|$ visits, for a total of at most $2^{\mathrm{poly}(n)}$.

If $\varepsilon_i(S)=0$, choose an integral basis of $S^\perp$ of polynomial bit length. The entrance readings of these rows are bounded in both signs by $(1+B)2^{\mathrm{poly}(\binsize)}$: they vanish on recession, so apply the initial basic minor bound. Pin their reference values. The same bound, with a larger polynomial, holds at each new entrance: between retained steps, erasing cycles leaves these readings unchanged and reduces each path to a simple one. Thus every child whose space is $S$ inherits an anchor of polynomial bit length. If its space is smaller, even without an anchor its rank plus one is at most $\dim S$.

\paragraph*{Anchored visits of rank three}
Consider a supported visit with entrance anchor $B_1X=a$. Keep the anchor at both ports, using the state offset at exit. Write $D=(G(2+\|B_1\|_1))^{O(d+1)}$ for a bound independent of $a$. Minors give representatives of the prescribed translates of norm at most $D(1+\|a\|_1)$ at all states.

If $V$ has no vector positive on its active rows, a minimal nonnegative dependence on them bounds an active coordinate throughout by $D(1+\|a\|_1)$. Store it in control. If instead a separate height fails in either orientation, store a low active coordinate using only $G^{O(1)}$ labels. Either lift has joint rank at most two. Use Lemma~\ref{sm:scheme} with the true end labels and close by one chart. In free rank two the anchor and the entrance label determine the translate.

Otherwise keep the visit open and separated. If every edge is unbounded, positivity excludes a bounded active middle coordinate, so use~\eqref{sm:euler}. If not, retain the $N$ occurrences of bounded edges and apply Lemma~\ref{sm:scheme} to all gaps, including both ends. The fixed cost is $G^{O(1)}(1+N)$. All repeatable effects lie in the surviving face, necessarily a facet in free rank two. For its small integral normal $q$, minors give a representative of $X+(\ker B_1\cap\ker q)$ of norm at most $D(1+\|a\|_1+|qX|)$. In smaller rank set $q=0$. One chart suffices, with coefficients and step bound depending only on the graph. At the reference assignment each new datum of Section~\ref{sec:scale} is bounded by
\begin{equation}\label{sm:chart}
                   D(1+\|a\|_1+N+|qX|).
\end{equation}
With the reference sign for $qX$ the linear part vanishes on every current direction: $N$ is the sum of bounded private edge counts and~\eqref{sm:level} applies by separation.

\begin{proposition}\label{sm:flow}
Every feasible route with $h\le3$ admits a run of length and peak at most $(2+B)^{\mathrm{poly}(\binsize)}$. It suffices more generally that each visit satisfy $h_i(V_i)\le3$ or $h_i(W_i)\le2$.
For $g\le3$ one may bound length and peak by $(1+B)^{O(1)}2^{\mathrm{poly}(\binsize)}$.
\end{proposition}
\begin{proof}
Use $V_i$ whenever possible. On directly refined visits use Corollary~\ref{sm:public} in ranks at most two and the anchored rule above in rank three. On a visit cut down to $W_i$ keep the fixed steps privately and apply Lemma~\ref{sm:scheme} between them. One chart covers the whole list: in free rank two the plane is $W_i$ and $h_i(W_i)\le2$ supplies the anchor.

Write $S=2^{\mathrm{poly}(\binsize)}$, allowing fixed powers. The anchor matrices and $D$ in~\eqref{sm:chart} are bounded by $S$; the anchor readings, initial lift sizes and costs of the lists for $W_i$ are bounded by $S(1+B)$. Each original visit cut down to $W_i$ and each directly refined visit contributes at most one record besides the original flow. By Section~\ref{sec:records} and Corollary~\ref{sm:public} these have polynomially many public rows and columns in $\binsize$. Their coefficient and step bounds are independent of $B$ except for the initial lifts for lack of positivity, where they are polynomial in the lifted size. Thus $H\le S(1+B)^{O(1)}$ and $w\le\mathrm{poly}(\binsize)\log(2+B)$ in Section~\ref{sec:scale}. The three-counter proof now applies on active rows, with the inactive offsets as above: Lemma~\ref{fo:base} and~\eqref{eq:amplify} give common crossing values, and we shorten each entire private list at the selected ports. This costs $2^{O(w)}H$ in length and peak.

If no lift for lack of positivity is needed, $w$ is polynomial in $\binsize$ and $H\le S(1+B)$, giving the bound $S(1+B)$. For $g\le3$ a rank-three survivor spans the whole joint space. If this space lacks positivity on its active rows, a single nonnegative dependence bounds an active coordinate by $G^{O(1)}(1+B)$ along the entire route, by the state offsets from the source. Store it once and use the joint planar length bound on the lift. This gives the claimed absolute exponent of $1+B$.
\end{proof}

\subsection{Long ordered lists without a prescribed translate}

We now consider ordered lists whose length can be much larger than the graph defining the available steps. Our aim is to bound the number of public constraints independently of this length, except for a few capacity tests. We use the rendered lists and the parameters $U,F$ of Section~\ref{sec:records}. In proving the lemma we may test only a subset of the rows; other coordinates are signed but their displacements must be exact. Put $D=\|Y-X\|_\infty$. A deviation bound covers the maximum norm of every prefix displacement from $X$. It includes rendering overhead: within a copy the actual prefix differs from the corresponding working stock by at most the debit and one-copy variation.

Each completed packet contributes one to the count and adds a fixed integer $q\ge0$ to the supply at later positions. With initial supply $u$ and target count $z$, both nonnegative integers, start at $n'=0$ and at each productive position $i$ choose $k\in\N$ by
\begin{equation}\label{sm:calendar}
                 l_i k\le u+C_i+q n'-A_i,\qquad n'\gets n'+k.
\end{equation}
Here $l_i\ge0$ and $C_i,A_i$ are fixed integers, with $u+C_i-A_i\ge0$ enforced by the affine part. The \emph{capacity test} asks whether the final count can equal $z$. With $j$ positions it expands into $O(1+j)$ sparse affine rows by using consecutive counts. Only right sides need the offsets.

The attainable counts form an initial interval: each count can be kept, and the possible increments form an initial interval growing with the count. Thus taking the largest increment up to the remaining demand is exact. A position with $l_i=0$ suffices by itself. Otherwise suppose $u+C_i-A_i\ge b\ge 2l_i$ and $l_i\le D_0$ at all positions. Until truncation the increment is at least $(b+qn')/(2D_0)$. For $q=0$ the same supply can be reused, giving capacity at least $jb/(2D_0)$. For $q>0$ the quantity $b+qn'$ grows by a factor at least $1+q/(2D_0)$ per position. The ordered lists below use positive supply gain. In Section~\ref{fc:planar} disjoint exchanges return their inputs without increasing the supply, even though they produce a positive gain in a different coordinate.

\begin{lemma}\label{sm:list}
For joint free rank at most two there is a record with the following bounds, for $P=U^{(2+d)^{O(1)}}$ and $b_F=1+\lceil\log_2(2+F)\rceil$:
\begin{enumerate}
\item At most $P$ ordinary affine rows, $P b_F$ columns and $P b_F$ bits per entry, including right sides.
\item At most $(2+d)^{O(1)}$ capacity tests. Each is satisfied if it has at least $P\lceil\log_2(2+z)\rceil$ productive positions or a zero-input productive position. Expansion uses at most $P$ bits per coefficient and $P b_F$ bits per right side.
\item Length at most $2^P(2+F+\|z_{\rm sol}\|_1)^P$ for every admitted assignment $z_{\rm sol}$. There is an affine deviation bound valid on every such assignment, taking, on some representation of the reference pair, a value at most
\begin{equation}\label{sm:dev}
                      2^P(2+F)^P+P D .
\end{equation}
\end{enumerate}
In particular for four physical rows the number of capacity tests is bounded by an absolute constant and $P$ is polynomial in $U$.
\end{lemma}

Since each failed test restarts the sweep in Section~\ref{fo:scale}, we need a bound on the number of tests independent of $F$. On failure we need to expand only $O(P\log(2+z))$ productive positions, not the whole list.
\begin{proof}
We give the local constructions first, then count the calls to them. Write $p=U^{O(1)}$ for enlargable absolute polynomials. In the local constructions $A(F)$ denotes an additive bound $2^p(2+F)^{O(1)}$. We distinguish these constants: multiplying a variable scale by $2^p$ instead of $p$ would be too expensive for the mesh below.

\paragraph*{Preprocessing}
In free rank one the collinear reduction of Lemma~\ref{lem:scheme} applies with just the tested rows. For the remaining count $m$ and step $\delta$ we have $m\|\delta\|_\infty\le D+pF$ at the reference ends. Thus $m\|\delta\|_1\le d(D+pF)$, and adding the fixed variation gives the desired allowance since $d\le U$. In rank two keep one plane $L$ throughout, even for sublists using fewer directions. Require $Y-X-c\in L$ for fixed net $c$; similarly at any exposed intermediate port use its own fixed prefix. Two independent readings then determine all signed displacements. A tested row vanishing on $L$ needs only its worst fixed floor.

Merge positive parallel restrictions once. For each class choose a representative with least normalised entrance reading in the reference assignment. For $e_i^{\mathsf T}=c_i e_a^{\mathsf T}$ on $L$, $c_i>0$, the difference $Z_i-c_i Z_a$ is an entrance difference plus a known fixed-prefix change. If the entrance difference pays every adverse change, impose this inequality. Otherwise fix the actual difference, nonnegative and at most $pF$ after clearing denominators. Subtract from the representative the maximum of zero and the resulting rounded lower floors at each prefix. This is constant on free copies, at most $pF$, and changes by at most $p$ per fixed step. Modify the fixed updates and exterior equations accordingly, retaining the signed nets. Reinstating the floors adds at most $pF$ to deviations. This single polynomial enlargement of the dictionary leaves distinct positive rays and the same free plane.

\paragraph*{No test or one test}
First ignore guards. At lexicographically least counts for the given net, the columns with counts above $8U^3$ are independent by two-row minors. Freeze the rest. The at most two remaining counts cost $p(F+D)$ by inversion. If a guard $x$ fails, both its endpoint readings are therefore at most $p(F+D)$.

Minimise again with just this guard. Cut at $x\le8U^4$ and use the private-row argument of Lemma~\ref{lem:scheme}: preserve the $x$-displacement per block and one independent signed displacement overall. Ordinary interior blocks freeze at total cost $pF$. At most four counts remain: one per ordinary end block, bounded by its nonzero $x$-effect and the endpoint bounds, and at most two in the exceptional block, determined by its $x$-displacement and the remaining signed displacement. Together they cost $p(F+D)$.

If either word works, retain its fixed words and free slots with all tests, using the affine length times the step bound as allowance. Otherwise the second failed guard also has both ends at most $p(F+D)$.

\paragraph*{Two independent tests}
For tests $x,y$ take the low-$x$ cuts and private low-$y$ subdivisions of Lemma~\ref{lem:scheme} at lexicographically least counts. Each block has at most four free slots, and fixed costs $F_i$ including a unit per block sum to at most $pF$. Keep the outer blocks literally, or the sole block. At each internal cut fix the small $x$ reading; the scalar is $y$. The height argument in Lemma~\ref{lem:planar-linear}, applied just to $x,y$, gives compatible scalars at most
\begin{equation}\label{sm:trim}
                 p(F+M+V_*),
\end{equation}
where $M$ bounds the tested exterior stocks and $V_*$ is any common lower bound on the reference scalars to be preserved (zero by default).

In each interior block use~\eqref{eq:pieces} on its true two-row system at these scalars. This has constantly many variables and rows. We have a base of size $p(1+F_i)$ and homogeneous programs of size at most $p$ with scalar pairs $(l,t)$, including their intermediate tests: at fixed steps the homogeneous change is zero, and in free slots the homogeneous counts act as usual. They start at $(0,l)$ and end at $(0,t)$. They can be superposed, or one can just carry extra $y$ unchanged. Only polynomially many different programs occur per block. If a program with $l,t>0$ reaches $(0,0)$ at a boundary, split there into programs with pairs $(l,0),(0,t)$, putting zeros on the unused part. This preserves the sum and gives genuine homogeneous programs. A linear slot cannot have zero mass strictly inside unless both ends have zero mass. Replace equal input and output by pure carry whenever desired.

For nonzero differences $t-l$ take a common packet gain $q=\operatorname{lcm}(1,\ldots,p)$, increasing the integer polynomial $p$ first. Group equal programs into packets of $q/|t-l|$ copies, folding the remainders into the base at their own positions. Thus packet nets are $\pm q$, their two entries and lengths at most $p q$; $q$ has polynomially many bits. The resulting base pairs $(A_i,B_i)$, their lengths and the total absolute offsets cost $A(F)$ in sum. Choose a uniform bound $D_F$ on $\sum_i(A_i+B_i)+\max_i(A_i+B_i)$, and $L_0\ge1$ on packet inputs in either orientation. These bounds of order $A(F)$ may be fixed before selection of the scalars.

Between the first and last cut scalars at least $V=8(1+D_F+L_0+q)$ keep a central interval. If there is no such scalar it is empty. Outside it, freeze low-to-low chains by small solutions at their fixed cut values, charging $A(F)$ for the whole of them. Keep the at most two threshold-crossing blocks literally; they can have arbitrarily large counts. Only constantly many literal blocks and low chains are public. When there is only one high cut no central step is needed.

For a nonempty centre orient the \emph{whole} centre so that, with entrance and exit $u,v$ in this orientation,
\[
 C_i=\sum_{j<i}(B_j-A_j),\qquad C'=\sum_j(B_j-A_j),\qquad
                 v=u+C'+qz,\quad z\in\N .
\]
In reverse interchange all inputs and outputs. Keep $u,v\ge V$. Use just the least-input positive packet at each block having one; these are the productive positions in~\eqref{sm:calendar}. To see that the chosen pair is retained, keep the earliest $z$ positive packets, deleting negative packets. Until truncation the scalar entering each block dominates the old one, and the selected inputs cost no more. After truncation the exit $v$ pays all remaining base changes. On any assignment satisfying~\eqref{sm:calendar}, superpose the base, the required packets and the unused input as a diagonal carry. The new scalar changes by exactly $B_i-A_i+qk$. Impose only the full exterior net condition in $L$ in addition to the tested program and any exposed port equations. This suffices: the two readings determine the free displacement, and any interior signed stocks are obtained by replaying that same program from the prescribed entrance. Here $u+C_i-A_i\ge u/2\ge 2l_i$ and $l_i\le p q$. Thus~\eqref{sm:calendar} with $b=u/2$, $D_0=pq$ multiplies $u/2+qn'$ by at least $1+1/(2p)$ per positive-input position until truncation. Since $u\ge q$, this proves the logarithmic threshold. With no productive position require $z=0$.

At the selected ends choose small literal counts by \eqref{eq:pieces} with a fixed number of variables. An affine length bound consists of $A(F)$, $p$ times the literal counts and $pqz$ for packets, with polynomial factors for decoding. Since $qz=v-u-C'$, this costs at most $A(F)+p(M+V_*)$ on the selection, even after multiplying by the maximum step norm $U^{O(1)}$ to bound deviations. This proves the two-test case, keeping the coefficient of $D$ polynomial. In particular we have not multiplied an exterior stock by the number of positions.

\paragraph*{Far intervals with interior guards}
We need a refinement when the guard forms generate a pointed cone of rank two. Let $x,y$ be its two extreme rows. Write each interior test at fixed prefix $c_j$ as
\begin{equation}\label{sm:intercept}
 \alpha_i x_j+\beta_i y_j\ge T_i(j):=
 \alpha_i X_x+\beta_i X_y-X_i+\alpha_i c_{j,x}+\beta_i c_{j,y}-c_{j,i},
 \qquad \alpha_i,\beta_i>0.
\end{equation}
Here $x_j,y_j$ denote the readings. Use one nonnegative integer $h$ majorising all $T_i(j)$, least possible in the reference assignment; only a fixed-prefix maximum per row is required. Set $S=h+A_0(F)$, with $A_0$ of order $A(F)$ sufficiently large. For the cuts below use \emph{copy checkpoints}: the entrance and the working vectors after each fixed step and each free copy. We locate them without recording all copies: an interval splits at most its two end slots. Call copy checkpoints with $x+y\le p_0 S$ near, for a sufficiently large polynomial $p_0$ in $U$. On a contiguous far interval of a lexicographically least word for all these tests, apply the two-test construction as follows.

The sparse perturbations still work since the additional rows are above their perturbation loss by~\eqref{sm:intercept}; a split end slot is reassembled before comparing counts. Keep the outside blocks with \emph{all} tests; on the inside use the projected systems. At a fixed exterior end the adjacent scalar still has an inner progression of polynomial step and first term at most $p(F+M+h)$, with $M$ now bounding just the two extreme readings at the exterior ends. Indeed substitute those readings, retaining constantly many counts and one scalar. In~\eqref{sm:intercept} replace negative thresholds by zero in this calculation only. The positive parts are bounded by $h$; use~\eqref{eq:pieces} with a fixed number of variables, regardless of the number of inequalities. The same bound pays small outside counts at selected scalars, adding $p$ times those scalars. With no cuts work directly in the single literal block.

Take a common affine floor $V_*\ge V$ of size at most $A(F)+p(1+h)$, as follows (take the sum of the required nonnegative bounds and round coefficients up). Every positive-net packet with positive input has mass $x+y$ at least $1/p$ times its input throughout its homogeneous program: each unfolded constituent has integral mass at least one at every boundary by the zero split, and input at most $p$. This holds also in reverse. Birth packets require no input. At scalar $s_i$ the mass throughout the block is therefore at least $(s_i-A_i)/p$, accounting also for unspent carry. It suffices to impose
$V_*\ge D_F+p(1+h)/\min_i\{\alpha_i,\beta_i\}$
in addition to $V_*\ge V$, since $s_i-A_i\ge u-D_F$. Choose $A_0,p_0$ so that every reference low-$x$ cut in a far interval pays this floor. Trim as in~\eqref{sm:trim} (adding $h$ to $M$ there), then split and fold at the selected projected programs. Use one centre comprising \emph{all} interior blocks and impose the floor at both ends. Every admitted schedule now pays~\eqref{sm:intercept} on the inside; the intermediate projected selection itself need not pay it. Freezing copies does not change the intercepts since their effects are in $L$. Thus there is at most one capacity test and a deviation allowance at the reference pair at most $A(F)+p(S+M)$.

If both far ends are adjacent to near points then $M\le p_0 S+2U$. Trim also at $S$; the two selected inner scalars, if present, have ratio in $[1/p,p]$ by~\eqref{sm:trim} with enlarged $p$. Impose this ratio by linear inequalities, not the value of $S$. There is now no deferred test. Indeed $qz\le(p+2)u$, so the same growth estimate applies with a target at most a polynomial multiple of the initial supply. Polynomially many productive steps suffice on every assignment; if fewer occur expand them immediately as ordinary rows. The same reasoning works if both exterior masses are merely at most a fixed polynomial times $S$.

\paragraph*{Complementary rows}
Suppose $\lambda=a e_1^{\mathsf T}+b e_2^{\mathsf T}$ annihilates $L$, with $a,b>0$ coprime, and all other active tests transverse to $e_1^{\mathsf T}$. Select a signed coordinate $s=\pm e_k^{\mathsf T}$ independent of $e_1^{\mathsf T}$ on $L$. We first construct a record when transverse rows have a margin at both ends of $A(F)+p\lambda X$, or when there are none. This construction has no capacity test.

A nonvertical slot has pair effect $(bt,-at)$, $0<|t|\le U$. Put $q=\operatorname{lcm}(1,\ldots,U)$ and $L_1=Uq$. Fold the reference count modulo $q/|t|$ into its fixed prefix. Each remaining packet switches one unit between two colours of respective sizes $bq,aq$. Vertical copies are separate events. The \emph{report} of a switch or vertical event is its signed $s$-effect, of magnitude at most $L_1$. Reports add along a path. For the new fixed net $c_*$ choose the sign of $s$ so that $S'=s(Y-X-c_*)\ge0$. Fix the reference entrance residues modulo $bq,aq$. At each fixed step the residues change deterministically, with colour-count changes $\lfloor(r+\delta)/m\rfloor$ for the old residue $r$, step $\delta$ and unit size $m$. Thus we can follow individual units in time, matching units at fixed steps with just the prescribed births and deaths and permitting a stay or the specified switch in a packet slot. The number $N'$ of unit paths is the initial count plus internal births, at most $\lambda X/q+A(F)$.

On each path pair its first two switches, then the next two, and so on. Each pair can be deleted at its actual positions: the unit stays in its old colour until the second switch. An odd last switch is left unmatched. Treat pair gains and vertical events as integers of magnitude at most $2L_1$. By the cancellation bound following Lemma~\ref{lem:layers}, we may preserve the sum with the smaller of the two sign totals contributing at most $8L_1^2$ in magnitude. Since $S'\ge0$, the remaining negative paired and vertical mass $D_-$ satisfies
\begin{equation}\label{sm:negative}
                 D_-\le L_1N'+8L_1^2 .
\end{equation}
Every prefix and every suffix has nonfixed report at least $-D_--2L_1N'$: per path at most one incomplete pair and one unmatched switch contribute in addition to completed pairs. No second least common multiple is used.

Keep paths born or dying internally as a fixed collection. Their number and their total data cost $A(F)$, since each path has at most one switch per slot. For through paths retain columns with four end-colour indicators, signed total and negative paired mass. A representation of the reference aggregate of minimum support has at most $p b_F$ distinct columns: for $k'$ used columns of entry bound $M'\le A(F)$, $2^{k'}>(2k'M'+1)^6$ gives equal subset sums. Cancel common members and transfer multiplicities until a column disappears. Keep one actual path per column. Retain vertical counts at one permitted position per signed effect type, at most $2U+1$ types since $s$ separates the vertical line. Impose the two end colour decompositions with residues and $Y-X-c_*\in L$. Let $g_0$ sum the switch reports on the fixed paths, and let $g_j,v_t$ be the reports of through paths and vertical events with multiplicities $n_j,m_t$. Require
\[
             s(Y-X-c_*)=g_0+\sum_j g_j n_j+\sum_t v_t m_t\ge0
\]
and impose~\eqref{sm:negative} on the negative paired and vertical mass computed with the same multiplicities. Superposing the paths realises exactly the same births and deaths at each fixed step. All switches in one slot go the same way. This gives a legal pair track and the exact full net by the two separating rows.

For every other row write $e_i^{\mathsf T}=\alpha_i e_1^{\mathsf T}+\beta_i s$ on $L$. The pair invariant bounds the absolute free first-coordinate change on a prefix or suffix by $A(F)+p\lambda X$. Also $L_1N'\le A(F)+U\lambda X$. For $\beta_i>0$ use the lower report bound from the entrance, and for $\beta_i<0$ use it on the suffix from the exit. Including fixed changes, the stated transverse margins with sufficiently large constants suffice. These affine margins are imposed on new assignments. Applying both estimates bounds every prefix deviation by
\begin{equation}\label{sm:buffer}
                          A(F)+p(\lambda X+S').
\end{equation}
The length is at most $A(F)(1+\|z_{\rm sol}\|_1)$ by the path lengths. In the pair-only case first try deleting a guard paid by the one-guard allowance. Otherwise both entrance readings are at most $A(F)+pD$, so~\eqref{sm:buffer} gives~\eqref{sm:dev} with polynomial slope. Thus if the tested rows have rank at most one, no capacity test is needed.

\paragraph*{Subdividing among many guards}
Induct on the number of remaining active tests, keeping the same plane and the dictionary after the single parallel-row reduction. Frozen counts contribute to fixed costs, not to the free dictionary. Let $B_-(F)+KD$, $K\ge p$, bound the reference allowance on all smaller subsets. If an entrance reading pays this, delete that guard on the whole list and impose payment of the resulting actual affine allowance by its entrance. Otherwise every tested end reading is at most
\begin{equation}\label{sm:ends}
                              B_-(F)+(K+1)D .
\end{equation}
Choose a positive dependence on a minimal triple if there is one, then two independent opposite pairs if available, then a unique opposite pair; otherwise the cone of tests is pointed. These cases exhaust rank two by minimal dependence in a plane. For a triple take $S=2+F+\lambda X$ with its primitive positive annihilator; for two pairs use the larger of their two such scales. For a unique pair use its own scale. In the pointed case use $S=h+A_0(F)$ as above, taking lexicographically least counts at the given ends before making any cuts. In all cases
\begin{equation}\label{sm:scale}
                       S\le B_1(F)+p(K+1)D
\end{equation}
for an additive bound $B_1$ absorbing $pB_-$. At large scale, at every copy checkpoint some tested reading is at least $S/p$: the positive sums vary only by fixed offsets, or one intercept attains $h$ up to rounding and varies by at most $pF$.

Here are the small-scale rules, for any additive cutoff specified below. In the triple and two-pair cases two independent readings are bounded throughout by $pS$. Freeze the word after deleting zero slots: every nonzero slot is monotone and nonconstant on at least one of these rows, hence has count at most $2pS$. In the unique strip freeze just the nonvertical counts by the same argument, applying the collinear reduction to the rest. In the pointed case join the first to the last near point, if any, by a fixed word, leaving at most two exterior far intervals. Indeed the two extreme readings at the near ends are at most $p_0 S$. In the projected list of tested rows we may cap any larger interior entrance at a sufficiently large $p(S+F)$, changing its exit by the same amount: at the cap its right side in~\eqref{sm:intercept} is nonpositive throughout. Lemma~\ref{lem:planar-linear} at these bounded ends gives length polynomial in $U,F,S$. Restore the common stocks; all signed nets are forced by the two extremes. The exterior far intervals use the previous construction with their end masses bounded by~\eqref{sm:ends} or $p_0S+2U$. Isolate steps adjoining cuts as necessary.

For large scale we separate the corners \emph{before} making a mesh. In two separating coordinates $v$ of the cumulative free displacement, write
$Z_i=L_i(v)+c_i$, where $L_i(v)=X_i+a_i v$ and $|c_i|\le F$.
Row norms and inverses of independent pairs cost at most $p$. For each independent tested pair let $v_{ij}$ solve $L_i=L_j=0$, even if infeasible. There are at most $m=\binom d2$ labelled centres. Take $R$ a sufficiently large polynomial in $p,1+K,d$ and choose $a$ among $R^{-2-j}$, $0\le j\le m^2$, such that no centre distance in maximum norm lies in $(aS,RaS]$. This is possible by disjointness. Raise the large-scale cutoff so that $1+F+B_-(F)\le aS$ even for the smallest choice. Distance at most $aS$ now gives an equivalence relation on centres by the triangle inequality and the gap.

Mark every copy checkpoint where two independent tested readings are at most $aS$. The parameter is within $O(paS)$ of their centre, so all choices there give the same class. Join the first remaining mark to the last remaining mark of its class and resume strictly afterwards, including singletons. Keep on the join just the rows occurring in pairs of that class. Both endpoints are within $O(paS)$ of the same centre. Hence the net and every kept entrance reading are at most $p^{O(1)}aS$ in absolute value. Every independent pair of kept rows has its centre in the same class, by evaluating its forms at the first point, inverting and using the gap. Conversely any omitted reading at most $(1+K)p^{c_0}aS$ there, together with one of the independent marking rows, would put its row in the class by the same inversion. Choose $c_0$ to dominate the displacement bound, then $R$ to dominate this last inversion. A reading at least $S/p$ cannot be kept. Thus the subset is proper and its inductive allowance pays all omitted rows. Impose the actual allowance on their entrances. These joins need not remain in the original cells. The independent pair sets of different children are disjoint, a property of row names which persists under further deletions.

In the gaps no marks remain. For a triple or two pairs mesh all copy checkpoints, using two independent readings bounded by $pS$. In a strip use, \emph{in each gap}, the first-to-last portion where at both cuts all transverse tests have reading at least $p_1 S$, with $p_1$ polynomial large enough for the margins of~\eqref{sm:buffer} on any subinterval. Use that construction there. Mesh the remaining points using a pair member and a named transverse row below $p_1S$. In the pointed case mesh just the near points using $x,y$. For each type divide the indicated two ranges into cells of side $S/J$, for $J$ sufficiently large polynomial in $p,1/a$. From the first designated point still ahead join to the last of the same cell and type still ahead, then continue. The net of such a join is bounded by $p^{O(1)}(S/J+F+1)$ by inversion. Test only rows at most $aS$ at entry. They have rank at most one; the allowance for rank at most one fits under $aS$ by choice of $J$ and a sufficiently large cutoff. Require payment by all other entrance readings.

Keep isolated intervening steps. Between near joins use the far construction: only the two ends of a gap can need deferred capacity tests. In fact an end next to a mark also has $x+y\le p^{O(1)}S$, since the marking pair is either the extremes or includes a strictly positive combination with threshold at most $h$. At a strip cut next to a mark or an unbuffered point, one transverse reading is at most $p^{O(1)}S$; an independent marking pair must include a transverse row. This and a pair member control the displacement from the parent entrance by~\eqref{sm:ends} and inversion, even if the transverse rows differ at the two cuts. This bounds the post-fold report by the same estimate with an extra additive $A(F)$. The conclusions for exterior cuts follow directly from the given endpoints. All cuts through slots are made on the original copy sequence; only retained fragments and isolated copies are exposed. A perturbation in an interval changes only that fragment, and on decoding adjacent counts in a split slot are added before undoing~\eqref{eq:norm}.

\paragraph*{Accounting}
Do not sum deviations over the mesh. For each piece with entrance $Z^j$ and allowance $H_j$ impose both signs of
$H\ge H_j\pm(Z_i^j-X_i)$ for $1\le i\le d$.
Include the fixed rendering overhead. All reference starts just considered differ from the parent entrance by at most $B_2(F)+p^{O(1)}(S+(K+1)D)$ by the same two-row inversions. A corner child costs at most $B_-+Kp^{O(1)}aS\le p^{O(1)}S$, a mesh join at most $aS$. Together with~\eqref{sm:scale} and the local estimates this gives new slope at most $p^{O(1)}(1+K)$, not a power of $K$. Hence slopes are at most $U^{O(d+1)}$. The gap factor $1/a$, mesh sizes and number of ordinary local rows per call are at most $P$. With $P_0=U^{(2+d)^{O(1)}}$ large enough all successive additive cutoffs and bounds are majorised by
\[
 \widehat B_0(F)=2^{P_0}(2+F)^{P_0},\qquad
 \widehat B_j(F)=\big[2^{P_0}(2+F+\widehat B_{j-1}(F))\big]^{P_0} .
\]
Indeed the only numerical freezing uses polynomial costs in $F$ and the cutoff, and packet folds use the original dictionary. After at most $d$ levels this still costs at most $2^P(2+F)^P$ on increasing $P$. One can use the same $F$ enlarged by polynomial factors throughout for individual sublists and fragments. Neither a mesh origin nor a reference large scale enters the matrix.

At each depth the recursive calls capable of creating capacity tests have disjoint independent pair sets, by the class property or the single-child deletion. Each has at most $m+1$ gaps, with at most two deferred capacity tests per gap or a constant number in the base cases. Thus $2(d+1)(1+m)^2$ suffices up to an absolute factor. All other pieces use local affine rows only. In particular the possibly numerous through-path columns occur in constantly many aggregate rows, not one row per path. The immediately expanded comparable-end tests cost polynomially many ordinary rows per call. Combining at identical full stocks and using the displayed maximum inequalities gives the asserted row, column and bit bounds, including offsets in~\eqref{sm:calendar}. The length estimate follows by summing the local bounds, counting each packet by its actual number of copies and each through path by at most one switch per slot. This proves the lemma.
\end{proof}

\subsection{A conservation law in rank three}

A conservation law may bound a reading without making it small enough to keep a public system at each state of the resulting lift. A positive circulation lets us bound the number of components visited instead.

\begin{lemma}\label{sm:law}
In a supported rank-three visit let $l\ge0$ be a nonzero integral annihilator of $V$ on active rows, of polynomial norm and support $R$ of size at most four. Suppose the reference entrance readings on $R$ are at most $M$ and a strictly positive circulation has zero effect on $R$. Then the visit has an affine record with $G^{O(1)}$ rows and variables and no capacity tests. Entries and the length factor multiplying $1+\|z\|_1$ on assignment $z$ are at most $(G(2+M))^{O(d+1)}$.
\end{lemma}
\begin{proof}
Pin the $R$-readings at both ports. The value of $l$ changes only by a state potential, so all these readings can be stored exactly in a lift of polynomial size in $G+M$. If their restrictions have rank at least two, all cycles now belong to a common space of rank at most one. Apply Corollary~\ref{sm:public} to the actual lifted itinerary.

Otherwise choose $x\in R$ and let $I$ consist of all rows vanishing on $L=V\cap\ker e_x^{\mathsf T}$. At each state $q$ we have
\begin{equation}\label{sm:offset}
 Z_i=X_i+\alpha_i(Z_x-X_x)+b_i(q)\qquad(i\in I),
\end{equation}
where $e_i^{\mathsf T}=\alpha_i e_x^{\mathsf T}$ on $V$ and $b_i$ is the state offset for $e_i^{\mathsf T}-\alpha_i e_x^{\mathsf T}$. All rational data are polynomially bounded by minors. Use the whole consistent labelled graph with nonnegative $R$-values, determined by the state and $x$ via~\eqref{sm:offset}. Impose this equation at exit. For an inactive row keep its worst state floor, valid by support. For other $i\in I\setminus R$ a bound $G^{O(1)}(1+M)$ covers the shift in~\eqref{sm:offset}. If the reference entrance covers this bound impose the sufficient floor; otherwise pin its value and filter labels for nonnegativity by~\eqref{sm:offset}. Use the remaining rows as physical tests. Integrality of the omitted readings follows on actual paths by their updates.

Since $x$ is active, some simple cycle changes it. Subtract a sufficiently small positive multiple of this cycle from the strictly positive circulation. The remainder is a nonnegative circulation with the opposite change on $x$, so some simple cycle has that sign. Thus every original edge begins a closed word of polynomial length restoring $x$. Follow the edge by a simple return, of combined effect $c$ on $x$. If $c\ne0$, make a polynomial length return at the root of opposite effect $j$ by repeating an opposite simple cycle to cover travel costs. Concatenate $|j|$ copies of the first and $|c|$ of the second. This restores all of $I$. Thus if every active labelled or filtered row at a source is at least the polynomial one-word loss bound $J$, the lifted edge lies on a cycle in the filtered graph. The upper bounds on $R$ are consequences of the invariant and nonnegativity; no artificial cap obstructs the cycle. This is why we use the full consistent graph, without filtering on the remaining tests. At an exceptional source some active labelled or filtered reading is below $J$. Its value, row and state determine $x$ by~\eqref{sm:offset}. There are at most $|Q|dJ$ such sources and hence at most $1+|Q|dJ$ successive SCCs on the itinerary. In any rank-two survivor the space before omitting $I$ is exactly $L$, so \emph{all} remaining rows are active. Apply Corollary~\ref{sm:public} separately to these possibly large SCCs, including the lower ranks, with actual crossings. The number of systems is polynomial in $G$, independently of $M$. Their entry and length bounds follow from the polynomial size of the lift.
\end{proof}
\section{One rank decrease or a short run}\label{sec:four}

With four counters a bounded edge may leave three independent cycle effects. More generally this can happen in any visit of rank four. If the visit is anchored, one further independent reading fixes a translate of a three-space. We show that this suffices to treat the visit without a recursive call.

Fix a reference run on a chain of visits with named crossing edges, exact exterior configurations and possibly integral affine constraints at individual ports. Let $n$ be the explicit bit size of the chain and its constraints, excluding the reference run. Call a visit \emph{high} if its rank is at least five or it has rank four and is not anchored. We may also designate any anchored rank-four visits as high. Require support except on high visits. On these it suffices that $X_{*,j}+o_j(q)\ge0$ for every inactive row $j$ and every state $q$, where $X_*$ is the reference entrance. We call one application of the following proposition an \emph{inspection}.

\begin{proposition}\label{ds:inspection}
For every fixed rank bound $k$ there is a polynomial $p_k$ such that, on any such chain of maximum rank at most $k$, one of the following holds:
\begin{enumerate}
\item There is a successful run of length and peak at most $2^{2^{p_k(n)}}$.
\item Replacing just one high visit by visits of strictly smaller rank gives a chain with supported replacement visits and bit size at most $2^{2^{p_k(n)}}$. The reference run lifts to it and every success projects edge for edge. If the parent was anchored, all children of rank exactly one less can be anchored too. All other visits are unchanged.
\end{enumerate}
The bound does not require fixing the number of physical counters.
\end{proposition}

We prove the proposition in the rest of this section. We first identify which visits to replace. On a three-dimensional face, travel between cycle roots limits production. Proposition~\ref{fc:alternative} gives three options: store bounded readings, split the run into short lists and planar pieces, or keep the visit open. Near maximal production we obtain the split by concentrating the costly exchanges (Proposition~\ref{fc:concentration}); with enough slack we can instead pay for travel in an open visit (Lemma~\ref{fc:pay}). We then choose a common scale $t$ at which the large entries can be decreased simultaneously. This leaves room below the finite ceilings to add a multiple of a different, covering direction. Both kinds of open visit will need only order $\sqrt t$ copies up to a controlled factor.

Call an open visit handled by Section~\ref{sec:execute} an \emph{Euler visit}. If all ranks are at most three, we need only the low-rank rules below and the estimates from Section~\ref{fo:scale} onwards. There are no scalar links, and only Euler visits remain open.

\subsection{The visits left by an affine trial}\label{fo:trial}

As in Section~\ref{sec:surviving}, omit scalar links and deferred capacity tests but retain all affine rows, in particular the permanent port constraints and both ends of every signed crossing. Test for replacements before pinning private counts. We distinguish the original visits of the input chain from those introduced during the inspection.

Write $G$ for the initial unary graph size, including $d$. Except in the local face analysis, $P$ denotes enlargable factors $2^{(2+n)^{O_k(1)}}$ fixed by the input, not by later choices of stocks. For an ordinary four-counter route we can take $P=G^{O(1)}$. We use the graph bounds after Lemma~\ref{sm:heights}, including the separate heights in both orientations needed for the projected returns of Section~\ref{sec:choice}. In an anchored rank-four visit treated internally also require the heights for the inward paths preceding Lemma~\ref{fc:pay}. Their arrival floors depend on the graph alone.

\paragraph*{High visits}
Fix each high visit's threshold from its own graph for all active subsets and both orientations (Section~\ref{sec:choice}). It stays fixed as other visits change. Replacing a high visit ends the inspection. We call this outcome a \emph{high return}. It occurs only in the following cases.
\begin{enumerate}[(i)]
\item An active coordinate fails the separate-height test. Store it in the control.
\item A private edge is bounded. Retain all bounded occurrences and the intervening component itineraries, including their crossing edges. Their cycles lie in a proper face.
\item All private edges are unbounded but an active middle coordinate is bounded. Store that coordinate, using the bound throughout the visit from Lemma~\ref{sm:trial}(ii).
\end{enumerate}
Return only this replacement, refined by the reference support. A lift retains all physical guards and updates, with the true end labels and readings imposed separately. Keep the permanent exterior conditions and discard all other trial records. Rank drops in each case. For an anchored parent of rank $j$, Section~\ref{sec:surviving} gives the anchors of rank-$(j-1)$ children: use the stored coordinate in (i) and (iii), and~\eqref{sm:level} in (ii), since a drop of one forces a facet. The pins are true on the reference run even when the trial is discarded. Support is unnecessary: the height and moving-cut bounds use the given path and the face argument uses the whole SCC. If no test fails, use~\eqref{sm:euler}. On inactive rows positive rates pay for the prefixes; at zero rate the pinned entrance gives legal readings by hypothesis even at unvisited states.

\paragraph*{Original visits of rank at most three}
Use explicit schemes from Lemma~\ref{sm:scheme} with~\eqref{eq:norm} at ranks at most two. If a rank-three visit fails a separate height required for the returns of Section~\ref{sec:choice}, store the low active coordinate in the control with its true end labels. The lift has polynomial unary size in $G$ and again only ranks at most two.

In the remaining rank-three visits a bounded edge leaves a face of dimension at most two. Keep all bounded occurrences and use Lemma~\ref{sm:scheme} on each intervening itinerary. All repeatable effects lie in the span of that face. Apply Lemma~\ref{sm:list} once to the whole ordered list. With $N$ bounded occurrences its fixed cost is at most $G^{O(1)}(1+N)$ and its dictionary bound $U$ is polynomial in $G$, independently of $N$.

If all edges are unbounded but an active middle coordinate is bounded, Section~\ref{sec:surviving} gives a nonnegative dependence on at most four active rows and a strictly positive circulation restoring each of them. Lemma~\ref{sm:trial}(ii) bounds their entrance readings. Close the visit by Lemma~\ref{sm:law}. Neither closure creates open visits. Retest with the affine part of the new record, deferring any capacity tests. If all edges and all active middle coordinates are unbounded, use~\eqref{sm:euler}.

\paragraph*{Anchored rank-four visits treated internally}
Let $V$ be the cycle space. Solve the anchor equations by minors and add simple path offsets to obtain representatives of the translates at all states, of norm at most $A\le P$. If $V$ has no vector positive on all active rows, a small nonnegative dependence on these rows bounds an active reading throughout by $P$. Store it in the control. Do the same for an active coordinate failing a required height. Each such initial lift has size at most $P$. Take its supported itinerary with the true end labels and the named crossing edges. Close all visits of rank at most two by explicit schemes. Every rank-three child is anchored: the parent translate and the stored reading determine its translate at its own entrance. Use the anchored rule below, not the rule for original visits.

On the remaining rank-four visits positivity excludes the dependence of Section~\ref{sec:surviving} when all private edges are unbounded, so~\eqref{sm:euler} applies. Otherwise let $F$ be the surviving face. If $\dim F\le2$, close by one ordered list as in rank three, using Lemma~\ref{sm:list}. If $\dim F=3$, take a small inward normal $p$ and use~\eqref{sm:level} to pin $pX,pY$ separately \emph{before} comparing the ports. Both bounds use the separated trial. The pins keep subsequent rate differences in $F$; a drop to a proper subface gives the planar case.

\paragraph*{The three-dimensional face}
Write $H=V\cap\ker p$ and $\tau$ for the primary toll defined in Section~\ref{fc:faces}. If $H$ has no vector positive on its active rows, the distance estimate after~\eqref{fc:primary} and a small nonnegative dependence bound an $H$-active reading by $P(1+A+|pX|+\tau)$ throughout. Otherwise impose the inward path conditions separately at the two ports and use Proposition~\ref{fc:alternative} with $L$ chosen below.

Whenever an $H$-active reading $i$ is bounded, including case (i) of that proposition, store both the cumulative toll and this reading with their true end labels. The cycles of the lift lie in the plane $H\cap\ker e_i^{\mathsf T}$, and the anchor, $pX$ and $X_i$ determine its translate. Apply Lemma~\ref{sm:scheme} to the supported itinerary and Section~\ref{sec:records} once to the whole list. In free rank two use that plane, with a representative of norm at most $P(1+A+|pX|+X_i)$ by minors. The unary size of this lift may be large. Close it immediately by one chart; only the logarithm of its size enters the bit bound.

In case (ii) use Lemma~\ref{sm:list} once per complementary plane list, with dictionary bounded by the original graph. On each short list retain all crossing edges and refine each occurrence by its own support. Use explicit schemes at ranks at most two. Every rank-three survivor spans $H$, so the parent anchor, state and date determine its translate by~\eqref{fc:primary}. Pin only the readings of a basis of $H^\perp$ at each port, not the full stocks. Use one run at the reference ports, restored to the original orientation. On replacement discard the local comparisons. In case (iii) install the primary pins, inward path conditions and all comparisons as one batch, then retest. Every local nonnegative homogeneous solution then satisfies~\eqref{fc:discount}.

\paragraph*{Anchored rank-three children}
Apply the anchored rule of Section~\ref{sec:surviving} separately to each supported child on the run at which it is installed. The graph and anchor matrix give $D\le P$ in~\eqref{sm:chart}. Only children of initial lifts can lack positivity, since short lists require it on $H$. For these initial children $\|a\|_1\le P$ too. On a short list $a$ may depend on a large date, but a height lift uses only the graph, and~\eqref{sm:chart} charges the readings only on the right. No child introduces a deferred capacity test.

\subsection{Three-dimensional faces}\label{fc:faces}

Consider two states $u,v$ with loops $e_1,-e_1+e_2+e_3$ at $u$ and $e_1-e_2$ at $v$. The edge from $u$ to $v$ adds zero; the return adds $e_4$. The two exchange loops sum to $e_3$. Yet from $u(M,0,0,0)$ to $u(M,0,z,r)$ we have $z\le Mr$: the $e_1$ loop would increase the sum of the first two counters, and each visit to $v$ can restore at most $M$ units. Exchanging all $M$ units on each trip attains equality. We measure such travel by the toll exposing the face.

Here $V\subseteq\R^d$ is the cycle space of an anchored rank-four visit. In this subsection and Section~\ref{fc:planar}, $G$ is its unary graph size including $d$, and $P$ denotes bounds $G^{O(1)}$ with absolute exponents. In particular we distinguish a cost of magnitude at most $P$ from a denominator of at most $P$ bits. Write $\mathcal K$ for the cycle cone, $F$ for the surviving facet, $p$ for a primitive integral inward normal of norm at most $P$ and
$H=V\cap\ker p=\operatorname{span} F$.

Write the primary toll of $e:u\to v$ as
$c_e=p\delta_e+h(v)-h(u)\ge0$.
Here $h$ is the negative of the shortest-path potential in~\eqref{eq:cost}; both $h$ and the tolls are integral of magnitude at most $P$. For the reference run from $u_*(X_*)$ to $v_*(Y_*)$ put $\tau=p(Y_*-X_*)+h(v_*)-h(u_*)$. Obtain the absolute reading bound on $pX_*$ before comparing the two ports. Pin $pX,pY$ separately at their reference values. In every nonnegative homogeneous solution the anchor and pins give port rates $r,s\in H$, and the private circulation gives $s-r\in F$.

The \emph{date} of a position is the primary toll so far. Cut at positive-toll edges and at crossings between SCCs of the zero-toll graph. Call the intervening visits to these SCCs \emph{occurrences}. Each has a single date, with at most $P$ occurrences per date by acyclicity of the condensation. At a stock $Z$ in state $v$ at date $t$,
\begin{equation}\label{fc:primary}
 pZ=pX_*+t+h(u_*)-h(v),\qquad |pZ|\le |pX_*|+\tau+P.
\end{equation}
In four counters a one-signed $p$ with at least two nonzero entries thus bounds two counters throughout. In the other four-counter cases $p$ is mixed or supported on one coordinate, so $H=\ker p$ contains a vector positive on every row active on $H$.

The following two estimates do not require positivity on $H$. Let $A$ bound the norms of representatives of the prescribed translates of $V$ at all states ($A=0$ in four counters). Subtracting a representative and correcting the $p$-reading along a simple effect not killed by $p$ gives
\[
 \operatorname{dist}_\infty(Z,H)\le P(1+A+|pX_*|+\tau),\qquad
 \operatorname{dist}_\infty(Z-X_*,H)\le P(1+\tau).
\]
For the second estimate the effect of a simple path to $v$ suffices as representative modulo $V$.

For the rest of the face analysis assume that $H$ contains a vector positive on all its active rows and that rows inactive on $V$ have legal state offsets, as on a supported visit. A row active on $V$ but inactive on $H$ is \emph{protected}: on $V$ it equals $\lambda p$, where $1/P\le |\lambda|\le P$. Its change is $\lambda t$ up to a state offset of magnitude at most $P$, by~\eqref{fc:primary} and a simple path. Thus for any word with the correct net, a polynomial floor at the end from which this row increases suffices, reading backwards if $\lambda<0$.

\paragraph*{Rays and physical coordinates}
Intersect $F$ with each closed physical orthant and take the primitive integral generators of the extreme rays, counting each oriented ray once. There are at most $P$ generators, each of norm at most $P$. Indeed in separating coordinates on $V$ the simple effects, even with a root specified, have only polynomially many distinct values. Relative facets and coordinate restrictions use minors of bounded order. In $H$ two independent tight restrictions from these lists determine the line of each ray, regardless of the number of orthants. We use basic conic representations on at most four independent effects; for polynomially bounded integral data the numerators and denominators are at most $P$.

\begin{lemma}\label{fc:rays}
For a generator $a$, let $E$ be its smallest face in $\mathcal K$, $U=\operatorname{span}E$ and $J=\{i:a_i=0\}$. Write $a=a^+-a^-$ with disjoint nonnegative parts. Consider the following tests.
\begin{enumerate}[(i)]
\item There is a nonnegative rational middle $z$, positive on all rows active on $U$, with $z-a^-,a^+-z\in E$.
\item The ray is generated conically by simple effects in a single zero-primary component.
\end{enumerate}
When a test succeeds the middle, if used, and the coefficients in the cycle representations can be chosen with numerators and denominators at most $P$. If both fail then $\dim E=2$ and the $J$-rows on $U$ have rank one, with both signs present.
\end{lemma}

\begin{proof}
The kernel on $U$ of projection to $J$ is $\R a$. Otherwise, since $a\in\operatorname{relint} E$, one could perturb $a$ in both directions in $E$ without leaving the orthant, contradicting extremality. Thus the projected rank is $\dim E-1$. If a vector of $U$ is positive on all active $J$-rows, add a small positive multiple of it to $(a^-+a^+)/2$. The two increments remain in $E$ as perturbations of $a/2$ in $U$. This proves (i), automatically in dimension one and also in dimension three since then $U=H$. In dimension two failure requires opposite nonzero rows.

For (i) maximise a common positive margin capped at one, using the variable $z-a^-\in U$ and the facet description of $E$. Neither $a^-$ nor $a^+$ need belong to $H$. A basic solution in these fixed-dimensional variables and basic cycle representations give the bounds. For (ii) use just the specified component. All effects used with positive coefficients to represent a point of $E$ belong to $E$ by the face property.
\end{proof}

Call rays failing both tests \emph{exceptional}. In a single zero-primary component a nonnegative sum of cycle effects on $\R a$ then has nonpositive coefficient of $a$. In particular no closed walk has effect a positive multiple of $a$: it would have zero primary toll and pass test (ii).

For such a ray the $J$-rows have rank two on $H$. Indeed two rows opposite on $U$ must be independent on $H$ by positivity, and all $J$-rows kill $a$. Their cone on $H$ is pointed, again by positivity. Choose representatives $i,j$ of its two extreme rays. Their restrictions to $U$ are nonzero and opposite since their nonnegative combinations have both signs there. Choose coprime positive weights killing $U$ in the sum, and put
\begin{equation}\label{fc:colours}
 M(z)=(\lambda_i z_i,\lambda_j z_j),\qquad W(z)=M_1(z)+M_2(z),\qquad
 \phi=e_k^{\mathsf T}/a_k\quad(a_k\ne0).
\end{equation}
Locally $W$ denotes mass, $M_1,M_2$ the two colours and $\phi$ the report. On $H$ every $J$-row is a nonnegative combination of the colours, and $M_1,M_2,\phi$ are coordinates since $\phi a=1$. All coefficients and those of the inverse map have magnitude at most $P$ by fixed-order minors. In particular $\|z-(\phi z)a\|_1\le P\|M(z)\|_1$ for $z\in H$.

For $r,s\in H\cap\R^d_{\ge0}$ and $g=s-r$ this gives $\|g-(\phi g)a\|_1\le PW(r+s)$. If $a$ has mixed signs, nonnegativity forces $|\phi z|\le PW(z)$ separately for $z=r,s$, so $|\phi g|\le PW(r+s)$.

Read each one-signed exceptional ray in its \emph{production orientation}, with $a\ge0$. If necessary interchange the ports and their rates, reverse the edges and negate their updates, replace $\mathcal K,F,E,a$ by their negatives and negate $p,h$. Each edge retains its toll. All notation for this ray, including $\phi$, refers to this orientation. Since $W$ is nonzero on $H$ and kills the facet $E$ of $F$, we have the two cases
\begin{equation}\label{fc:sign}
 \begin{array}{c|c|c}
 &\text{sign of } W\text{ on } F\setminus E & B(X,Y)\\ \hline
 \text{growth}&\sigma=+1&W(Y)\\
 \text{loss}&\sigma=-1&W(X).
 \end{array}
\end{equation}
Thus $B(r,s)$ is the larger mass for $s-r\in F$. On a run we use the indicated port, not a maximum along the run. Within each zero-primary component the cycles have effects in $F$. Apply~\eqref{eq:cost} there to $\sigma W$ to obtain nonnegative integral \emph{secondary} tolls. These and their state potentials have magnitude at most $P$. The physical colours are never negated.

\paragraph*{The price per unit of mass}
Make two copies of each control, one for each colour. Each original edge preserves colour, with cost $c_e$ and reward $R_e=0$. At a root of a simple cycle of effect $u\in E$ with $M(u)=(-b,b)$, $b>0$, put a switch from colour one to colour two of cost zero and reward $\phi u/b$. For $M(u)=(b,-b)$ put the opposite switch of cost zero and reward $\phi u/b$. A switch records a possible use of a cycle, not a new transition. Write $R_e,c_e$ also for the reward and cost of a switch, and $R(\gamma),c(\gamma)$ for the totals on a circuit $\gamma$.

\begin{lemma}\label{fc:price}
There is a positive rational
\begin{equation}\label{fc:mu}
 \mu=\max_{\gamma\text{ simple circuit},\ c(\gamma)>0} R(\gamma)/c(\gamma)
\end{equation}
with $1/P\le\mu\le P$ and at most $P$ bits. For a run from $X$ to $Y$ of primary toll $\tau$ put $B=B(X,Y)$ and write $Z_e$ for the stock just before an edge occurrence $e$. At all positions $Z$,
\begin{equation}\label{fc:erasure}
 W(Z)\le B+P(1+\tau).
\end{equation}
For any segment $\pi$ of this run of primary toll $s_1$,
\begin{equation}\label{fc:dated}
 \phi\eff(\pi)\le \mu\sum_{e\text{ in }\pi} c_e W(Z_e)+P(1+B+\tau)
 \le \mu s_1 B+P(1+B+\tau^2).
\end{equation}
\end{lemma}

\begin{proof}
A zero-cost closed walk in the two-colour graph has nonpositive reward. It stays within one zero-primary component, and the switch effects divided by their transfer amounts sum to a vector of $U$ with both colours zero, hence to the reward times $a$. Positive reward would give test (ii). On the other hand, represent $a$ by simple effects in $E$. Effects with zero transfer are on $\R a$ and have nonpositive report. The two orientations of nonzero transfers balance, so some pair of opposite switches has positive sum of rewards, by matching transferred amounts. Join their roots both ways by simple paths. This gives a positive-reward closed walk of positive cost, hence a simple circuit of at least this ratio. The pair has reward at least $1/P$ since just two polynomial denominators are involved. This proves the lower bound. The upper and bit bounds follow by summing along a simple circuit; its exact denominator need not have polynomial magnitude.

There are potentials $\Pi_i(v)$, $i=1,2$, of magnitude at most $P$ such that on every edge of this graph
$R_e-\mu c_e\le \Pi_{\rm head}-\Pi_{\rm tail}$.
Take longest path weights from a new source with zero-weight edges to all vertices: no cycle has positive adjusted weight. For each colour the potential is constant within a zero-primary component. Write $\Pi=(\Pi_1,\Pi_2)$ on this component. For a simple effect $u$ in it, the switch inequalities give $\phi u\le \Pi\cdot M(u)$ on $E$, including the zero transfers. Off $E$ we may add $P\sigma W(u)$ on the right since $\sigma W(u)\ge1$. Erasing simple cycles leaves a simple path. Thus on an occurrence, or part of one, of effect $z$ and secondary toll $\kappa$,
\begin{equation}\label{fc:occurrence}
 \phi z\le \Pi\cdot M(z)+P(1+\kappa),\qquad |\kappa-\sigma W(z)|\le P.
\end{equation}
There are at most $P(1+s_1)$ pieces and separating edges on $\pi$. In particular
\begin{equation}\label{fc:secondary}
 0\le\sum_{\pi}\kappa\le \sigma W(\eff(\pi))+P(1+s_1).
\end{equation}
Use the suffix from $Z$ for growth and the prefix to $Z$ for loss to get~\eqref{fc:erasure}. On the whole run the sum of the secondary tolls is at most $B+P(1+\tau)$.

For a separating edge $e:u\to v$, the two colour-preserving inequalities give
\[
 \Pi(v)\cdot M(Z_e+\delta_e)-\Pi(u)\cdot M(Z_e)
 \ge -\mu c_e W(Z_e)-P
\]
since $M(Z_e)\ge0$. Telescope with~\eqref{fc:occurrence}. The endpoint terms, the separating edges' reports and the secondary tolls cost at most $P(1+B+\tau)$ in total. This proves the first bound in~\eqref{fc:dated}; the second uses~\eqref{fc:erasure}.
\end{proof}

\paragraph*{Integer schedules}
We specify what will be used between the two inward preparations of a visit. A schedule starts and ends at a given control, with simple cycles inserted along a control walk $\theta$ called the travel. In the \emph{nominal} stocks count all steps of the cycles, including their prefixes, but set the updates on $\theta$ to zero. A schedule for $(x,y)$ has nominal effect $y-x$; its floor is a bound on the deficit below zero starting nominally at $x$. We count the actual length and primary toll of $\theta$. The actual effect of the schedule is $y-x+\eff(\theta)$. The stocks $x,y$ may be parts of larger stocks; only their difference need belong to $H$.

The same grouping argument works both for nominal schedules and for the actual preparations at the two ends. In the former we ignore travel updates temporarily. In the latter we must pay for them as we go.

\begin{lemma}\label{fo:cover}
Let one unit consist of a list of cycles of total length and absolute variation at most $A_0\le P$, with $A_0\ge1$. To execute a group, visit the roots in order and multiply each prescribed multiplicity by the group size. Suppose the connecting tour per group has length at most $P$ and variation at most $D_0\le P$ on the rows being tested, taking $D_0=0$ for a nominal schedule. Assume that after $j$ of $N$ units the nominal stock, before adding any floor, is at least $j$ on these rows. Then an additional initial floor of at most $P$ suffices, the total travel length is at most $P(1+\log(2+N))$, and for large $N$ at least $3N/4$ remains on every tested row.
\end{lemma}
\begin{proof}
Choose $h=1+\lceil8D_0\rceil$. After $j$ units take a group of size
\begin{equation}\label{fc:groups}
                \min\{N-j,\max(h,\lfloor j/(4A_0)\rfloor)\}.
\end{equation}
Earlier groups have spent at most $D_0j/h$ on travel, since only the last group can be smaller than $h$. The next group loses at most $A_0h+j/4+D_0$, so a floor of $A_0h+D_0$ suffices. The total travel loss is at most $D_0(1+N/h)$. After $8A_0h$ units the number completed grows by a factor of at least $1+1/(8A_0)$ per nonfinal group.
\end{proof}

The hypothesis holds if each unit gains at least one on the tested rows. It also holds for either half of the middle in test (i) of Lemma~\ref{fc:rays}. Clear the cycle lists by a polynomial factor and work from the corresponding end, reversing the cycles on the output side. After $j$ units the stock contains $j$ cleared middles besides the unused inputs or outputs. On a row where every completed cycle has zero effect, a single-copy floor suffices in the nominal schedule.

\begin{lemma}\label{fc:mean-plan}
For each one-signed exceptional ray there are a threshold $1\le A_*\le P$ and a positive integer of at most $P$ bits (the \emph{clearance}), both independent of the rates. Suppose $r,s\in H\cap\N^d$, $s-r\in F$, $B=B(r,s)>0$ and $D_1=\phi(s-r)\ge A_*B$. For every positive multiple $K$ of the clearance there is an integer schedule for the \emph{whole pair} $(Kr,Ks)$ with floor at most $P$, using at most $PK(B+D_1)$ cycle edges. Its travel satisfies
\begin{equation}\label{fc:travel}
 \begin{aligned}
 c(\theta)&\le D_1/(\mu B)+P(1+\log(2+KB)),\\
 |\theta|&\le P(1+D_1/B+\log(2+KB)).
 \end{aligned}
\end{equation}
The coefficient of the logarithm is polynomial in $G$, not in the clearance.
\end{lemma}

\begin{proof}
Describe the amounts before multiplication by $K$. Rotate a maximising circuit $\gamma$ in~\eqref{fc:mu} to start with a switch. Its switches alternate. With mass $z$ in its starting colour, move all $z$ at each switch by $z/b$ copies of its cycle. The other edges are genuine travel. Each switch contributes its reward times $z$ to the report. The colours return to their initial values, so the nominal effect is $zR(\gamma)a$ by the coordinates on $H$. One can use any portion of an available mass and leave the rest idle. At every completed switch both colours are nonnegative, and between them this holds by interpolation at copy boundaries. At those boundaries the nominal stock is in $H$, so every $J$-row is nonnegative. Within a copy the deficit on these $J$-rows is at most $P$. The absolute variation at cycle boundaries on the support of $a$ is at most $Pz$ in one turn, since each $b\ge1$ and the circuit is simple.

We must provide stock on that support before a large turn. Put $U_0=W(r)$ and $b_0'=|W(s)-W(r)|$. We describe the mass change and the initial provision together. For either direction of transfer use the corresponding cycle of the profitable pair in the proof of Lemma~\ref{fc:price}. We specify rational amounts now and group the copies after scaling.

\emph{Growth.} Normalise a simple effect in $F$ of positive mass to mass one. Add a nonnegative multiple of one transfer on $E$ to obtain colours $(1/2,1/2)$, then add enough of a fixed simple-effect representation of $a$ to obtain a vector $v$ at least $H_0$ on every support row. Here $H_0$ is a polynomially bounded integer chosen below. Such a simple effect exists since $F$ is generated by its simple effects and $W$ does not vanish on $F$. Use $b_0'$ units of $v$, leaving the old stocks idle. The two positive colours give positive gains on all $J$-rows active on $H$. After clearing by a factor of magnitude at most $P$, one unit gains at least one on every active row of $H$. Use~\eqref{fc:groups}.

\emph{Both signs.} Produce at least $H_0 U_0$ more on each support row using the larger of the two old colours, of amount at least $U_0/2$; skip this if $U_0=0$. Use the positive pair joined by simple paths, starting in that colour, \emph{not} necessarily the maximising circuit. A unit of mass returns to its colour and gains at least $1/P$ on every support row. A polynomial number of passes on the chosen amount therefore suffices. Within each pass divide the amount into groups by~\eqref{fc:groups}, using the support gain of a cleared mass unit. Each group has the required colour available and returns it, so the $J$-rows need only the single-copy floor. This pair has clearance of polynomial magnitude. Each support row now has at least $H_0B$ extra: in growth $B=U_0+b_0'$, in loss $B=U_0$. Move the mass to the starting colour of $\gamma$ by one transfer.

\emph{Final work.} For growth reserve one transfer from that colour to $M(s)$. For loss normalise a simple effect of negative mass in $F$ to mass $-1$ and balance it by a transfer to obtain $M(v)=(-1/2,-1/2)$. Reserve a transfer to
$M(s)+(b_0'/2,b_0'/2)$,
then $b_0'$ units of this $v$. Schedule these last units from the end: the reverse unit gains on every active $J$-row, so~\eqref{fc:groups} in reverse order suffices for them. We need no support gain of $-v$. The total support variation of the final work, the transfer to the circuit, and any one circuit on mass at most $B$ is at most $PB$ before scaling, independently of $H_0$. Choose $H_0$ to cover this bound. All preparations and final work now have total absolute report at most $PB$. Choose $A_*$ last so that the report $D_2$ still required is nonnegative, with $|D_2-D_1|\le PB$.

\emph{Delivery.} Use
$j=\lfloor D_2/(B R(\gamma))\rfloor$ full turns and one further turn on mass $D_2/R(\gamma)-jB$
if the remainder is nonzero. Successive full turns only add stock on the support. Finish with the reserved work. Both colours and the report now agree with $s$; these are three coordinates on $H$, so every nominal entry is exact.

All counts are integral after multiplication by a fixed clearance. Indeed the preparations use polynomial denominators from fixed-order representations, and $D_2$ has denominator dividing a fixed product of these and the report denominator. Division by the variable $B$ occurs only inside the integer floor for $j$. The remaining division is by the fixed $R(\gamma)>0$. Its numerator and denominator and the product of the switch transfer amounts $b$ have at most $P$ bits. Scale the amounts, not the number of delivery turns. Preparation units retain their own polynomial sizes. In particular consecutive delivery turns meet at the same control, without an intervening return to a global root. Their cost is at most $D_2/(\mu B)+c(\gamma)$. All other trips use simple connecting paths and the polynomial-size units of the preparations, in at most $P(1+\log(2+KB))$ groups. Since $R(\gamma)=\mu c(\gamma)\ge1/P$, there are at most $1+PD_1/B+P$ turns, each using at most $PKB$ cycle edges. The preparations and final work together use at most $PKB$ such edges. This gives~\eqref{fc:travel} and the length bound. In a reversed orientation reverse the whole resulting walk; the nominal stocks are read in reverse order and the actual toll is unchanged.
\end{proof}

\paragraph*{Several exchanges of moderate size}
If no report is high, several exchanges may need the same stock. We make disjoint reservations from the rates left after the common initial preparation.

\begin{lemma}\label{fc:helpers}
Let $r,s\in H\cap\N^d$ with $g=s-r\in\operatorname{relint}F$. Suppose $\phi g\le A_*B(r,s)$ in each one-signed exceptional orientation, with its threshold from Lemma~\ref{fc:mean-plan}. Decompose $(r,s)$ into diagonal pairs $(e_i,e_i)$ and pairs $(a^-,a^+)$ on independent rays in one orthant of $g$. One can reserve parts of these pairs so that all exceptional rays, including the mixed ones, together with their reservations have integer schedules after multiplication by $K$, of floor at most $P$ and travel length at most
$P(1+\log(2+K)+\log(2+\|r\|_1+\|s\|_1))$.
The schedules use at most $PK(\|r\|_1+\|s\|_1)$ cycle edges. The remainder consists only of diagonals and rays passing a test of Lemma~\ref{fc:rays}. The required divisibility of $K$ can be fixed in advance with at most $P$ bits, also for the remaining pairs.
\end{lemma}

\begin{proof}
Subtract the coordinatewise common part and take a basic conic expression for $g$ in its orthant. There is no cancellation of signs, so this decomposes the port pair using at most three rays and $d$ diagonals. For each exceptional $a$ used with coefficient $n_a>0$ put $w_a=W(r+s)$. Since $g\in\operatorname{relint}F$ and $W$ kills the facet $E$, $w_a\ge |Wg|>0$. Conformity of signs gives $n_a\le\phi g$, in production orientation for a one-signed ray. Thus $n_a\le P w_a$ by the hypothesis or the mixed-sign estimate.

Return to the original orientation. One of the two colours of $r+s$ is at least $w_a/2$. Every $J$-row of its sign class on $U$ has reading at least $w_a/P$: its nonnegative expression on $H$ uses this colour with coefficient at least $1/P$. Thus each such row receives a contribution from a column of coefficient at least $\epsilon w_a$, for some $1/\epsilon\le P$, since there are at most $d+3$ columns of polynomial norm. Call these coefficients large.

We form a packet with one copy of $a$ and one of each of certain large columns. Let $T$ be the span of the smallest face of $F$ containing the packet's net effect. Since $a$ is a summand, $U=\operatorname{span} E\subseteq T$. We choose a nonnegative middle positive on all rows active on $T$, with both increments in that face.

If a large ray $b$ is outside $E$, use it: $a+b\in\operatorname{relint} F$ since the only facet of $F$ containing $a$ is $E$. Perturb the midpoint of the combined ports in $H$ as in Lemma~\ref{fc:rays}. Otherwise, if a large ray in $E$ changes some $J$-row, it changes every such row active on $U$, by rank one. Use this ray with the unperturbed midpoint. Otherwise every row of the chosen sign class has a large diagonal. Use one per row and perturb the midpoint in $U$ towards the other class. The two increments remain in $E$ since $a/2\in\operatorname{relint} E$. In all cases the cycle lists and denominators are polynomial by the same basic solutions as in Lemma~\ref{fc:rays}.

Reserve $\rho_a$ packets for $a$, taking one sixteenth of the minimum of $n_a$ and the selected helper coefficients. Each request uses a column at most once and there are at most three requests. Hence they can all be met and $n_a/\rho_a\le P$. Grow the $K\rho_a$ middles from both ends by~\eqref{fc:groups}. Between the halves insert the copies of $a$ left after \emph{all} reservations, including its use as a helper, by a cleared simple-effect list in $E$. Take groups of a sufficiently small inverse-polynomial fraction of $K\rho_a$ in ray units, rounding down to whole lists. The middle covers the loss within a group on every active row of $U$; elsewhere each cycle has zero net change. At group boundaries the extra ray stock interpolates between its nonnegative ends. This takes at most $P(1+n_a/\rho_a)$ groups. The other accounts remain at their nonnegative inputs or outputs.

The nonzero basic coefficients are at least $1/P$, with denominators dividing minors of bounded order; minima introduce no new denominators. There are only polynomially many packets: a ray chooses one other ray or one entire sign class. Clear all coefficients, reservations and lists by a product over these minors and choices, including the factor $16$, enlarged by a polynomial factor so each group can hold a cleared list. This uses at most $P$ bits. Simple connecting paths give the travel bound. The cycle edges number at most $PK(\|r\|_1+\|s\|_1)$ by conformity of signs and the list bounds.
\end{proof}

\paragraph*{The comparison needed after a subtraction}
For a fixed integer $L\ge1$ with $\tau>2L$, the comparison needed on rates is
\begin{equation}\label{fc:discount}
 \phi(s-r)\le\mu(\tau-L)B(r,s)
\end{equation}
in each one-signed exceptional orientation. We shall require this of \emph{every} nonnegative homogeneous solution of the local system, since both a chosen direction and part of the integer base will contribute to the rates. The following argument only needs the comparison for the pairs actually used.

\begin{lemma}\label{fc:residual}
Let $(r,s)$ and $(u_X,u_Y)$ be pairs in $H\cap\N^d$ satisfying~\eqref{fc:discount}, with $s-r\in\operatorname{relint} F$ and $u_Y-u_X\in F$. In a reversal interchange the ports of both pairs. There are $r_0,s_0,m_0\in H\cap\N^d$ of norm at most $P$, with $r_0,s_0$ supported respectively on $r,s$, $m_0$ positive on every active row of $H$, and $m_0-r_0,s_0-m_0\in F$. For integers $b_0\ge1$ and $R\ge P(1+\tau)$ with a sufficiently large polynomial factor, put
\begin{equation}\label{fc:rates}
 (r',s')=(u_X,u_Y)+b_0\bigl(R(r,s)-(r_0,s_0)\bigr).
\end{equation}
These rates are nonnegative in $H$ with $s'-r'\in\operatorname{relint}F$. In every one-signed exceptional orientation,
\begin{equation}\label{fc:after}
 \frac{\phi(s'-r')}{\mu B(r',s')}\le\tau-L+P.
\end{equation}
\end{lemma}

\begin{proof}
To obtain the triple, start with $r,s$ and perturb $(r+s)/2$ in $H$ towards a vector positive on its active rows. The two increments remain in $F$ by relative interior. Scale to require unit margins on the middle, retain only the zero restrictions of the outer stocks, and take a basic solution and clear it. There are only nine variables in coordinates on $H$, with polynomial coefficients and no rates on the right. This gives the small triple, with polynomial integral cycle lists for both increments after a further clearance. Each positive entry of $r,s$ and each relative integral facet reading of $s-r$ in $F$ is at least one. This proves nonnegativity and relative interior in~\eqref{fc:rates} for large $R$.

Before subtracting $b_0(r_0,s_0)$,~\eqref{fc:discount} holds by addition, since $B$ is linear in the indicated port. This mass is at least $b_0R$ because $|W(s-r)|\ge1$. Subtraction changes mass and report by at most $Pb_0$ each, leaving at least half the mass. Hence
$\phi(s'-r')\le\mu(\tau-L)B(r',s')+P(1+\tau)b_0$,
which gives~\eqref{fc:after} since $1/\mu\le P$.
\end{proof}

\paragraph*{From a schedule to a run}
Choose paths $P_-,P_+$ of length at most $P$ inwards from the two ends to a common root, the latter in reverse. Require at the respective ports $Z$ that
$Z\ge g_{P_\pm}$ and $Z+\eff(P_\pm)\ge b_{\rm arm}$.
On the active rows of $H$ the arrival floor pays the preparations of Lemma~\ref{fo:cover}. On protected rows it covers the potential and state oscillations after~\eqref{fc:primary}; elsewhere it is zero. A uniform polynomial floor suffices. By Lemma~\ref{sm:heights} on the active rows of $V$ and a simple final journey, these conditions hold on the reference run for suitable paths if the initial separate heights are large enough. They impose no restriction on nonnegative directions.

We set aside $j$ copies of the direction to pay for travel and exact correction. The rest supplies the middle stock. The supplementary pair $(u_X,u_Y)$ allows us to schedule part of the base itself.

\begin{lemma}\label{fc:pay}
Suppose $x_b,y_b$ lie in the prescribed translates of $V$ and are the ports of a nonnegative integral flow satisfying~\eqref{tt:flow}, the primary pins and the two arm conditions. Let $(r,s)$ and $(u_X,u_Y)$ satisfy the hypotheses of Lemma~\ref{fc:residual}, with $s-r$ the effect of a nonnegative integral circulation. For positive integers $K,b_0,R,j$ put
\[
 N=Kb_0,\quad S=1+\tau+\|u_X\|_1+\|u_Y\|_1+R(\|r\|_1+\|s\|_1),\quad (x,y)=(x_b,y_b)+j(r,s).
\]
There is a graph-dependent clearance of at most $P$ bits such that for $K$ divisible by it, $R\ge P(1+\tau)$ and sufficiently large polynomial factors in
\begin{equation}\label{fc:room}
\begin{aligned}
  \tau>2L,\qquad L&\ge P\bigl(1+\log(2+N)+\log(2+S)\bigr),\\
  j\ge PS,\qquad N&\ge P(S+\|x\|_1+\|y\|_1),
\end{aligned}
\end{equation}
there is a run of length at most $PNS$ through the visit from $x+Ku_X+NRr$ to $y+Ku_Y+NRs$.
\end{lemma}
\begin{proof}
Use the triple of Lemma~\ref{fc:residual} to write the extra pair over $(x,y)$ as $N(r_0,s_0)+K(r',s')$ by~\eqref{fc:rates}. After the two arms, apply Lemma~\ref{fo:cover} inwards to the cycle lists for $m_0-r_0$ and $m_0-s_0$, the second in reverse. Both sides have nominal middle $Nm_0$. The floor pays the actual connecting tours, leaving at least $3N/4$ on the active rows of $H$, besides the untouched residual stocks.

\emph{Scheduling the residual pair.} Its unscaled norm is at most $b_0 S$. If a report meets the threshold of Lemma~\ref{fc:mean-plan}, schedule the whole pair $(Kr',Ks')$ by that lemma, reversing the schedule back if necessary. By~\eqref{fc:after} and~\eqref{fc:travel} the primary toll of the travel is at most
$\tau-L+P(1+\log(2+N)+\log(2+S))$.
Otherwise use Lemma~\ref{fc:helpers}. The remaining diagonals are idle. For test (i) of Lemma~\ref{fc:rays} grow the two halves of the middle by~\eqref{fc:groups}. For test (ii) take a cleared cycle list of variation at most $A_1\le P$ in the single zero-primary component, with $A_1\ge1$. Use groups of $\lfloor N/(16A_1)\rfloor$ lists, filling all but the last. The ray stock interpolates between its nonnegative ends at group boundaries. Thus the nominal deficit is at most $P+N/16$, including the other schedules, since idle stocks and accounts not in use remain at their nonnegative inputs or outputs. There are at most $PS$ groups by conformity of signs: all ray units together number at most $PK b_0 S$. Connect the roots within the component at zero primary toll and enter and leave it only once per ray.

The clearance is fixed before the rates are known. Take the product for the two scheduling lemmas and the remaining ordinary lists, using the polynomially many rays, possible reservations and bounded-order minors. No factor depends on a mass or report. The total number of cycle edges is at most $PNS$. After the residual schedule, but before undoing the right preparation, insert a short correction tour visiting a root for every simple effect. Let $\theta$ consist of the connecting walks in forward order, including the travel of both preparations and this tour, but excluding the arms and all nominal cycle copies. Even with the arms and tour included, the primary toll satisfies the preceding bound, omitting $\tau-L$ when no report is high. Their total travel length is at most $PS$: the logarithms are absorbed by $L<\tau/2$, and in~\eqref{fc:travel} the ratio is at most $P(1+\tau)$.

\emph{Correcting the displacement.} Add $j$ copies of the assumed nonnegative integral circulation of effect $s-r$ to the base flow. This gives an integral flow from $x$ to $y$. The nominal cycles account for the entire difference between the two added stocks. The displacement to insert on the correction tour is therefore
\[
             \xi=y-x+\eff(P_+)-\eff(P_-)-\eff(\theta).
\]
It belongs to the simple-effect group: the path $P_-\theta P_+^{-1}$ and the flow have the same incidence, so closing both by the same return gives two circulations. Let $c_0$ be the conductor of Lemma~\ref{lem:conductor} in $V$. For each relative facet of $\mathcal K$ fix one small integral inward normal $p'$ and a potential as in~\eqref{eq:cost}, using the original normal and tolls on the primary facet. Write $c'$ for the resulting tolls and $\tau'$ for their total on the flow from $x$ to $y$. Telescoping gives
\[
 p'(\xi-c_0)=\tau'-c'(P_-)-c'(P_+^{-1})-c'(\theta)-p'c_0 .
\]
For the primary facet $\tau'=\tau$ since $p(s-r)=0$ and the base satisfies the primary pins. Thus~\eqref{fc:room} absorbs the additive toll and conductor cost. Each other facet has $p'(s-r)\ge1$ by relative interior, hence $\tau'\ge j$ pays its costs. Thus $\xi-c_0\in\mathcal K$. Since $c_0$ belongs to the simple-effect group, Lemma~\ref{lem:conductor} now supplies the correction $\xi$ in at most $P(1+\|\xi\|_1)$ cycle edges.

Write $A_-,A_+$ for the two inward preparations, $\Sigma$ for the residual schedule and $C_\xi$ for the tour with the correction inserted. The forward word is $P_-A_-\Sigma C_\xi A_+^{-1}P_+^{-1}$. If $v_-,v_+,v_s,v_c$ are the travel effects of $A_-,A_+,\Sigma,C_\xi$ in their own orientations, then $\eff(\theta)=v_-+v_s+v_c-v_+$. Since $\eff(\Sigma)=K(s'-r')+v_s$ and $\eff(C_\xi)=\xi+v_c$, the stocks meet exactly:
\[
 x+\eff(P_-)+Nm_0+Kr'+v_-+\eff(\Sigma C_\xi)
 = y+\eff(P_+)+Nm_0+Ks'+v_+ .
\]
Travel and correction together cost at most $P(S+\|x\|_1+\|y\|_1)\le N/4$ in variation. On the active rows of $H$ the middle reserve thus leaves at least $3N/4-(P+N/16)-N/4>0$ throughout the central schedule and correction. By~\eqref{fc:primary} each protected row can be checked from its increasing end. Rows inactive on $V$ use their legal state offsets.
\end{proof}

\subsection{Concentration and planar reduction}\label{fc:planar}

The discount in~\eqref{fc:discount} may exclude the reference ports. Near the upper bound of Lemma~\ref{fc:price} we instead change the run at fixed ports, confining all large secondary tolls to short intervals of dates. Between them the two tolls reduce the cycle space to a plane.

Keep the hypotheses on $V,H$ and the state offsets from Section~\ref{fc:faces}, with translate bound $A$. Unless otherwise specified, active rows are those active on $H$. Fix a one-signed exceptional ray in production orientation and write $X,Y$ for the given physical stocks, $B=B(X,Y)$ and $D_1=\phi(Y-X)$. The length of a date interval is the number of integers in it.

\begin{proposition}\label{fc:concentration}
There exist $P_1,P_2,P_3\le G^{O(1)}$ with the following property. Suppose the pair is attainable at the specified controls and, for $L\ge1$,
\begin{equation}\label{fc:near}
 D_1\ge\mu(\tau-L)B,\qquad
 B\ge P_1(1+A+\tau^2+|pX|+|pY|).
\end{equation}
There is a run between the same two configurations in which every occurrence of secondary toll greater than $P_2$ lies in the union of an initial interval, a final interval and at most one further interval of dates. Their total length is at most $P_3(1+L)$. This holds for both signs in~\eqref{fc:sign}.
\end{proposition}

We may assume that $\tau$ exceeds a sufficiently large polynomial multiple of $1+L$, since otherwise the entire date interval suffices. Choose, among runs at the prescribed ports, one maximising the integer
\begin{equation}\label{fc:moment}
 I=\sum_e c_e W(Z_e).
\end{equation}
This maximum exists by~\eqref{fc:erasure}. We will move mass to earlier dates while keeping the report exact. Between the two dates, packets of equal gain can be deleted to absorb a surplus or repeated to pay a deficit.

\paragraph*{Stocks and opportunities on long intervals}
For any run satisfying~\eqref{fc:near}, every segment $\pi$ of toll $s_1$ satisfies
\begin{equation}\label{fc:segment}
 \mu s_1B-P(1+L)B\le \phi\eff(\pi)\le \mu s_1B+PB.
\end{equation}
Indeed the upper bound is~\eqref{fc:dated} and the lower one follows by applying the upper bound to the two complementary parts. In particular, for \emph{any} attainable exit $Y+Ta$ at the same control and entrance, with $T\ge0$,
\begin{equation}\label{fc:excess}
 T\le P_0(1+L)B
\end{equation}
for a polynomial $P_0$ fixed now: $p,W$ annihilate $a$, so the upper bound in~\eqref{fc:dated} is unchanged. Also
\begin{equation}\label{fc:shortfall}
 \sum_e c_e\bigl(B-W(Z_e)\bigr)_+\le P(1+L)B.
\end{equation}
Here $x_+=\max(x,0)$. Indeed~\eqref{fc:near} and the first inequality of~\eqref{fc:dated} give $\mu\sum_e c_e(B-W(Z_e))\le\mu LB+P(1+B+\tau)$. By~\eqref{fc:erasure} the negative part costs at most $P\tau(1+\tau)$.

Choose a small $\eta>0$ with $1/\eta\le P$, and a desired support margin $H_1 B$ with $H_1\le P$. Outside end intervals of $P(1+L)$ dates each, the following hold:
\begin{enumerate}[(i)]
\item Every stock on the support of $a$ is at least $H_1 B$.
\item The mass is at least $(1-\eta)B$, and the total secondary toll in this central part is at most $\eta B+P(1+\tau)$, with coefficient independent of $\eta,H_1$.
\end{enumerate}
For (i), the distance estimate for $Z-X$ after~\eqref{fc:primary} and inversion in~\eqref{fc:colours} give
\[
 \|Z-X-\phi(Z-X)a\|_1\le P\bigl(1+\tau+W(Z)+W(X)\bigr)\le PB
\]
by~\eqref{fc:erasure}. Apply the prefix lower bound in~\eqref{fc:segment}, using $a_i\ge1$ on the support. This margin holds from the end of the initial interval all the way to the exit. For (ii), if $W(Z)<(1-\eta)B$, all earlier masses in growth, or all later masses in loss, are at most $(1-\eta/2)B$ by~\eqref{fc:secondary} for $P_1$ large enough. Equation~\eqref{fc:shortfall} bounds the toll on that side by $P(1+L)$. The secondary bound now follows from~\eqref{fc:secondary} and~\eqref{fc:erasure} at the central endpoints.

Enlarge the end intervals so that every protected row exceeds any required polynomial floor in the central part. Indeed, measured from the appropriate end, its gain is at least the elapsed toll divided by $P$, up to the bounded offsets after~\eqref{fc:primary}. This also covers new zero-primary walks. Rows inactive on $V$ have legal offsets.

Here the checkpoints are all physical positions of the run, including those inside powers. Call a checkpoint \emph{high} if both colours are at least $\beta B$, for a fixed $\beta\ge1/P$. Every active $J$-row there is then at least $\beta'B$ for some $\beta'\ge1/P$. Its nonnegative combination of the colours on $H$ has a coefficient at least $1/P$, and by the absolute distance estimate after~\eqref{fc:primary} the error is at most $P(1+A+|pX|+\tau)$, absorbed by the choice of $P_1$.

Every central segment of toll at least $h_*=P_4(1+L)$ contains a high checkpoint, for some $P_4\le P$. Otherwise the same colour stays below $\beta B$ throughout: the total mass is at least $(1-\eta)B$ and a step changes a colour by at most $P$. Over part of an occurrence the change of the other colour is at most $\beta B+\kappa+P$ in absolute value. Thus~\eqref{fc:occurrence} and~\eqref{fc:secondary} bound the report above by $P((1+s_1)(1+\beta B)+B)$. Choose $\beta$ small, then $P_1,P_4$ large. This contradicts~\eqref{fc:segment}. The fractions $\beta,\beta'$ work uniformly for sufficiently small $\eta$.

\paragraph*{Capacity between high checkpoints}
Fix a central interval between high checkpoints of toll $s_1\ge h_*$. Keep the primary separating edges and, within each occurrence, the positive secondary steps and crossings of the zero-secondary condensation. On each remaining piece the cycle effects lie in $H\cap\ker W=U$. Apply Lemma~\ref{sm:scheme} at its actual ports, with all guards. Render the powers by~\eqref{eq:norm}. The number of slots and the total fixed length and variation are at most
\begin{equation}\label{fc:fixed}
 P(1+\tau+\eta B).
\end{equation}
Indeed each piece costs at most $P$ and the number of cuts is bounded by the two tolls and the sizes of the two acyclic condensations. Use (ii) above. Scheme replacement preserves the masses at positive primary steps and each occurrence's secondary toll. So does any subsequent change to free counts, since their effects lie in $U$. Take $\eta$ sufficiently small and $P_1$ large so that even after the factors for fixed variation and unmatched copies below,~\eqref{fc:fixed} costs less than $\beta'B/4$.

\begin{lemma}\label{fc:layers}
After increasing $P_4$ there is a choice of counts at the same ports with the following properties.
\begin{enumerate}[(i)]
\item For some integer $1\le q\le P$, every change of report in
\begin{equation}\label{fc:capacity}
             q\Z\cap[-s_1 B/P,\ s_1 b/P]
\end{equation}
is possible, changing the effect only along $a$. Decreases need no additional stock. Increases use an extra $b$ units on each active $J$-row, returned at the end, for any integer $b\le B$ above a graph-dependent polynomial threshold.
\item For any polynomially bounded positive integers $m,Q$, one can instead secure a floor $m$ on every active $J$-row throughout, losing only $Ps_1$ report in multiples of $Q$, again changing the effect only along $a$. Both directions of transfer remain available at visited roots, by closed walks of length at most $P$ with effects in $E$.
\end{enumerate}
In both cases no support row falls more than $PB$ below its entering value. Choose the central margin $H_1B$ to cover this loss. Here the factors in (i) and the support loss bound are independent of $m,Q$; in (ii) the report cost is polynomial also in $m,Q$, and $P_1$ may be enlarged accordingly.
\end{lemma}
\begin{proof}
Let $z$ be the cumulative first-colour change of the free copies alone. Apply Lemma~\ref{lem:layers} with fixed changes zero. At instruction boundaries $|z|\le PB$ by~\eqref{fc:erasure} and~\eqref{fc:fixed}. Each packet has at most $P$ copies and effect $d a$ for an integer $|d|\le P$: its effect in $U$ kills both colours. A positive gain $d$ requires two opposite transfers, since a single closed walk would give test (ii) of Lemma~\ref{fc:rays}.

At every boundary, erasing arbitrary packets preserves the $J$-guards. Indeed each such row has the form $Z_i^0+\gamma_i z$, where $Z_i^0$ counts only the entrance and fixed steps. It lies between the original reading and $Z_i^0$ after erasures. On active rows $Z_i^0\ge\beta'B/2$. If all packets are erased, the reading is still at least $\beta'B/2$: the residual $z$ lies between its two ends up to $P$ times the slot count, so use both high ends and~\eqref{fc:fixed}. The coefficients $\gamma_i$ have polynomial magnitude and inverse magnitude when nonzero. Inactive rows are unchanged at retained instructions.

The unpaired copies have total variation at most $PB$ by Lemma~\ref{lem:layers}. The total packet gain therefore lies between $s_1B/P$ and $Ps_1B$ by~\eqref{fc:segment}, increasing $P_4$. Apply the cancellation bound following Lemma~\ref{lem:layers} to retain the same gain with negative total magnitude at most $P$. There are now at most $Ps_1B$ packets. In any subcollection of this reduced family, completed packets can cost at most $P$ on the support since $a\ge0$. At most $PB$ packets are open at a cut, each costing at most $P$. Including unpaired copies and fixed steps gives the claimed support bound. By~\eqref{eq:norm} any floor met at both rendered ends of a slot is met inside every physical copy: its entrance pays the guard in addition to the floor.

Order the nonempty packet spans by nesting, breaking ties of equal spans consistently. Spans at a common depth are disjoint; at each cut the open packets occupy consecutive depths starting at one. Some positive gain $q\le P$ occurs at least $s_1B/P$ times. Delete any number of these packets for the negative half of~\eqref{fc:capacity}. Since there are at most $PB$ depths, one depth contains at least $s_1/P$ such packets. Repeat them at their own two slots. One repetition temporarily costs at most $D_0\le P$ on each active $J$-row, then returns all this stock. These are disjoint positions of~\eqref{sm:calendar} with supply $b$, input $D_0\ge1$, zero offsets and zero supply gain. The positive $q$ here is the report per packet, not a supply gain. For $b\ge2D_0$ they allow every count up to $s_1 b/P$. At a cut only one of these positions can be open, with at most $\lfloor b/D_0\rfloor$ extra repetitions. Hence the temporary support cost is at most $Pb\le PB$.

For (ii) we can thin each positive gain class separately. To delete $j$ of its $n$ packets, number the depths within this class alone. Select depth $h$ whenever $\lfloor hj/n+\theta\rfloor$ increases from $h-1$, with $0\le\theta<1$. Averaging over $\theta$ gives a choice selecting at most $j$ packets; add arbitrary packets to reach $j$. At any cut with $r$ open packets of this class, at least $rj/n-1$ of them are selected because their depths are $1,\ldots,r$.

For $0\le\alpha\le1$ choose $j=Q\lfloor\alpha n/Q\rfloor$ in each class. At a rendered instruction boundary where an active $J$-reading is below $\beta'B/4$, full erasure raises it to at least $\beta'B/2$. Hence at least $B/P$ packets are open, all erasures shift the reading in the same direction, and each shift has magnitude at least $1/P$. Only $P$ packets are nonpositive. Since $rj/n-1\ge\alpha r-Q-1$, summing over the positive gains gives a floor $\alpha B/P-P(1+Q)$, also inside the physical copies by~\eqref{eq:norm}. Larger readings already have the required margin since they move towards the fixed reading. Take $\alpha=k/B$ for a polynomially bounded integer $k$ large enough to pay $m$, and $P_1$ large enough that $\alpha\le1/2$. The lost report is at most $\alpha Ps_1B$ and positive packets remain, giving both transfer directions.
\end{proof}

\paragraph*{Moving mass between two dates}
We finish the proof of Proposition~\ref{fc:concentration}. Suppose two occurrences of secondary toll greater than $P_2$ have dates $t_1<t_2$, separated from each other and from the ends of the central part by sufficiently large polynomial multiples of $1+L$. Enclose them in the first and last of five consecutive intervals between high checkpoints, all of toll at least $h_*$. The second and fourth will correct the colour split; call the third the gap. The four outer intervals have total toll at most $P(1+L)$ and the gap has toll $s\ge t_2-t_1-P(1+L)$. Indeed choose one high cut before the first occurrence, two just after it, two just before the second and one after it. Use windows of toll $h_*$ separated from each other and the two dates by at least $h_*$, allowing an overshoot of $\max_e c_e$ per cut.

Take the modulus $q$ of Lemma~\ref{fc:layers}(i) on the gap. Use (ii) on the four outer intervals with $Q=q$ and a polynomial floor $m$ specified below. The resulting loss is at most $P(1+L)$ in multiples of $q$. Translate subsequent stocks by the accumulated changes along $a$. These cost less than $B$ in norm for $P_1$ large; the support margin applies all the way to the exit.

We add mass $\Delta$ at the first occurrence and withdraw it at the second. In growth insert copies of a positive-secondary simple cycle at the first and remove copies at the second; in loss do the reverse. For their effects $z_j$ put $w_j=\sigma W(z_j)>0$. The extra colours just after the first change and required just before the second are respectively $U_j=\sigma\Delta M(z_j)/w_j$ for $j=1,2$. Each pair sums to $\Delta$ but one entry may be negative. In the second of the five intervals adjust $U_1$ to $(\Delta/2,\Delta/2)$ and in the fourth adjust this to $U_2$. For each adjustment use a transfer of the required sign from (ii), with absolute first-colour change $h_j$, or put $h_j=1$ for no adjustment. Take $\Delta=2q N w_1 w_2 h_1 h_2$. Then both $\Delta/w_j$ and the adjustment counts $|(U_j)_1-\Delta/2|/h_j$ are multiples of $q$. The extra stock across the gap on each active $J$-row is at least $\Delta/P$ by the colour coordinates on $H$. Choose a polynomially bounded integer $N$ so this pays a fixed integer $b$ meeting the threshold in (i). This gives a polynomial upper bound $\Delta_{\max}$ before selecting the cycles.

At the insertion site simple-path erasure supplies a positive-secondary cycle at a visited root. At the removal site such a cycle need not be a factor. Take a contiguous part of secondary toll between $T_0$ and $T_0+P$ by first crossing. Mark its endpoints and the first visit to each state in it. Erase simple cycles separately between marks. The retained path visits a root of every erased cycle and has polynomial length independent of $T_0$. The positive-secondary cycles have integral tolls at most $P$ and total toll at least $T_0-P$. Choose $T_0$ polynomially large compared with $\Delta_{\max}$ so some rooted effect occurs at least $\Delta_{\max}$ times, and take $P_2$ to cover both operations.

Omit $\Delta/w_j$ copies of this effect at the removal site. Classify the zero-secondary cycles by rooted effect. Discard zero transfers in groups of $q$ of one type, and opposite transfers in $q$ times their primitive balancing proportions until impossible. Each discarded group has effect in $q\Z a$ with nonpositive report, since all roots are in one zero-primary component failing test (ii) of Lemma~\ref{fc:rays}. Reinsert every remaining cycle at its root on the retained path. Apart from polynomially many exceptions all remaining transfers have one sign: otherwise two opposite types would still have enough copies to balance. The first-colour change between the two cuts before erasure, adjusted for the omitted copies, bounds the number of same-sign transfers by $PB$: all other steps have polynomial total length. Their cumulative contribution to each $J$-row is monotone at cycle boundaries, since on $U$ the row is proportional to the first colour. The actual reading is therefore at least the smaller endpoint value minus the variation of all other steps and the loss within one cycle, both polynomial. The support variation is at most $PB$.

Take $m$ above the polynomial deficits just found, including both colour adjustments and shifts, and $H_1$ above the support costs. Outside the rebuilt part the gain from discarded groups can only help on the support. Protected rows use the interior date margin and inactive rows of $V$ their legal offsets. With the gap still unchanged apart from translation, this gives a run to $Y+Ta$. Indeed the total change belongs to $H$, kills both colours and is coordinatewise divisible by $q$, so $T\in q\Z$ by primitivity. The four floor costs and the prescribed changes give $T\ge-P(1+L)$. If $T>0$, then $T\le P_0(1+L)B$ by~\eqref{fc:excess}. For sufficiently large separation, $-T$ belongs to~\eqref{fc:capacity} on the gap. Make this change there. The extra colours pay for any increase, while the incoming support pays the $PB$ bound of the lemma. After the gap the shift is now $-Ta$ relative to the preliminary run. If $T>0$, that run still satisfies~\eqref{fc:near} with the same $B,\tau$. By the prefix estimate~\eqref{fc:segment} and the inversion used in (i) above, at every date $t\ge s$ its support readings are at least $\mu tB-P(1+L)B$ once this is positive. Choosing $s$ sufficiently large compared with $1+L$ pays $T\|a\|_1$ throughout the suffix. The final stock is exactly $Y$.

Only the two mass changes affect~\eqref{fc:moment}. The pre-step mass has increased by $\Delta$ on the positive-primary edges between the occurrences and is unchanged elsewhere, a strict improvement of $\Delta(t_2-t_1)$. This contradicts maximality.

Fix the high fractions and the packet bounds first. They determine the required $b$, hence the bounds on $\Delta$ and $T_0$. Now choose the floor $m$ and the support margin. Enlarge $P_1$ and the end and separation factors last. All factors are polynomial in $G$. Outside the two end intervals, all occurrences above the secondary threshold thus fit in one interval of $P(1+L)$ dates. This proves Proposition~\ref{fc:concentration}.\hfill$\square$

\paragraph*{The local choice}
A short list consists of occurrences and their separating edges. Pin $pZ$ at each entrance: together with the parent translate this anchors the list in $H$. An ordered plane list consists of fixed edges and positive path schemes in their actual order, with all repeatable effects in a common plane. Its fixed cost counts positions, fixed variation and one copy of each displayed word, including its guard tests. Neither list prescribes the full internal stocks.

\begin{proposition}\label{fc:alternative}
At a three-dimensional face with both primary readings available, for any integer $L\ge1$ one of the following choices is possible.
\begin{enumerate}[(i)]
\item Two physical counters are bounded throughout the reference visit by $P(1+A+\tau^2+|pX_*|+|pY_*|)$.
\item A run between the reference configurations splits into at most three short anchored lists of total size at most $P(1+L)$ and at most two ordered plane lists of fixed cost at most $P(1+\tau)$ each. The readings on the short lists satisfy~\eqref{fc:primary}. Each plane list has $U\le P$ in Lemma~\ref{sm:list}, independently of $\tau,L$ and the prescribed readings.
\item The visit retains its private flow and port equations, the two primary pins and at most $P$ true port comparisons. Here $\tau$ exceeds a sufficiently large polynomial multiple of $1+L$, and every local nonnegative homogeneous solution satisfies~\eqref{fc:discount} in each one-signed exceptional orientation.
\end{enumerate}
In four counters $A=0$ and in (iii) $p$ has entries of both signs or exactly one nonzero entry. In arbitrary dimension assume the positivity and offset conditions of Section~\ref{fc:faces}; the two counters in (i) can then be taken active on $H$. The comparisons have coefficient bit lengths at most $P(1+\log(2+\tau))$ and can be fixed once, independently of later increases of $L$. They can be dropped on replacement. All pieces meet at identical physical stocks, with both ends of each crossing retained.
\end{proposition}

\begin{proof}
In four counters a one-signed primary normal of support at least two gives (i) by~\eqref{fc:primary}. Otherwise, if $\tau\le P(1+L)$ take the actual occurrences and all separating edges as one short list. Choose the cutoff so that $L<\lfloor\tau/2\rfloor$ on the remaining branch.

For each one-signed exceptional ray use its production orientation. If the mass test in~\eqref{fc:near} fails, both coloured counters are bounded as in (i) by~\eqref{fc:erasure}. Otherwise compute $B_*=B(X_*,Y_*)$, $D_* =\phi(Y_*-X_*)$ in this orientation and put
\begin{equation}\label{fc:slack}
 l=\min\left\{\lfloor\tau/2\rfloor,\ \left\lfloor\tau-\frac{D_*}{\mu B_*}\right\rfloor\right\}.
\end{equation}
For $l\ge0$ store the true affine row
\begin{equation}\label{fc:comparison}
 \phi(Y-X)\le\mu(\tau-l)B(X,Y).
\end{equation}
For $l<0$ store no row. This uses the stated coefficient bits by Lemma~\ref{fc:price}; a possibly large negative slack need not be recorded. Whenever $l<L$, including on a later test, either the short-list cutoff applies or $D_*>\mu(\tau-L)B_*$. In the latter case apply Proposition~\ref{fc:concentration}. If no replacement applies, every comparison is present with $l\ge L$. Homogenising with nonnegative slacks gives~\eqref{fc:discount} since $B(r,s)\ge0$. The pins preclude enlargement beyond $F$; a subsequent drop to a proper subface leaves at most a plane.

In the concentration case take the occurrences at the exceptional dates as short lists. They and their separating edges number at most $P(1+L)$ by acyclicity at each date. Retain each boundary edge with both end vectors and its signed update. On either complementary interval keep the primary separating edges and, within each occurrence, the positive secondary steps and the zero-secondary component crossings. The secondary toll per occurrence is at most $P_2$, so there are at most $P(1+\tau)$ pieces. Use Lemma~\ref{sm:scheme} at the actual ports as in~\eqref{fc:fixed}. Each scheme is taken in a subgraph of the original graph, so individual cycle lengths and prefix norms are bounded by $P$. All repeatable effects lie in $H\cap\ker W$, giving one ordered plane list for the entire interval.

Return to the original orientation. On reversing $e:u\to v$ the charge is $(-p)(-\delta_e)-h(u)+h(v)=c_e$; the same identity applies to the signed secondary row and its local potential. The zero components reverse and the plane is unchanged. Reverse the lists and words when necessary and pin the new entrance readings in the original order. The constructed run witnesses all common ports, and any compatible expansions concatenate on the original edges without the old private equations or comparisons.
\end{proof}

\subsection{A common scale for all scalar cuts}\label{fo:scale}

Return to $P$ as in Section~\ref{fo:trial}. An \emph{outer change} installs the primary pins and comparisons of an original visit, removes an original visit, or expands a deferred capacity test. The first two operations occur at most once each per original visit. By Proposition~\ref{fc:alternative} and Lemma~\ref{sm:list}, each removal introduces at most a constant number of long planar lists, each with $(2+d)^{O(1)}$ tests, each expanded at most once. The possibly much more numerous anchored children introduce \emph{none}. Thus the number of outer changes is polynomial in $n$, and $O(|Q|)$ for an ordinary four-counter route, since support refinement gives at most $|Q|$ original visits and the number of tests per list is then constant. Between outer changes, in a \emph{stretch}, anchored children can be replaced by charts and individual scalar ends can be fixed at their reference values. Neither operation creates a new open visit.

\paragraph*{Scale and budget}
At each outer change retain the installed records, permanent pins, comparisons still in force and expanded tests, with their common reference assignment. Discard the temporary scalar pins and the auxiliary system used for estimates. Start the sweep of Section~\ref{sec:scale} afresh on the resulting affine intervals. A chart already installed remains valid at its reference ports even if the pins that justified its size are no longer imposed.

At the start of each stretch take a budget $b\ge n+2$ bounding the total number of installed short-list occurrences and permanently expanded productive positions, and the total bit length of primary comparisons and two-label lift parameters. For right sides, link allowances, private list costs and individual readings bound the \emph{maximum} bit length, not the sum over children. Allow factors $P$ outside $b$ and reserve room for all anchored children. We distinguish three such factors, fixed for the entire inspection: $P_{\rm mat}$ for the matrices, $P_{\rm face}$ for the face threshold and $P_{\rm step}$ for the change of budget, chosen in that order. Take
\begin{equation}\label{fo:budget}
                     w=P_{\rm mat} b,\qquad H=2^w,\qquad C=2^{O(w)}.
\end{equation}

Only anchored children can be replaced by charts within a stretch. For each such replacement use~\eqref{sm:chart} in the auxiliary system, taking $N$ from the preceding private flow.

There are at most $Pb$ rows and columns after enlarging $P$. In a long plane record of cost $F_0$ there are at most $P(1+\log(2+F_0))$ columns and only polynomially many such records in $n$ occur. Entries of $P(1+\log(2+F_0))$ bits occur in at most $P$ ordinary rows per record. The records of Lemma~\ref{sm:law}, two-label charts and retained comparisons likewise contribute at most $P$ rows of $Pb$ coefficient bits each. Expanded positions cost constantly many sparse rows with $P$ coefficient bits; fixed offsets go on the right. Each anchored child costs at most $P$ rows and columns of at most $P$ coefficient bits, including~\eqref{sm:chart}. Its rows use only its own variables and ports. The anchor readings occur only on the right. Thus~\eqref{fo:weight} fits~\eqref{fo:budget}: the column-count logarithm is paid only in the dense ordinary rows. Unit pins and the sum of logarithms of the step bounds fit as well. This fixes $P_{\rm mat}$ independently of the new threshold: earlier short lists are already counted in $b$.

Use the same integer throughout the stretch in Proposition~\ref{fc:alternative}, namely
\begin{equation}\label{fo:threshold}
            L=\left\lceil P_{\rm face}\bigl(1+(1+C_0+C_1)w\bigr)\right\rceil .
\end{equation}
Retest each retained facet against this $L$ before the first new pin. Neither the slacks~\eqref{fc:slack} nor the comparison coefficients need updating. Stop the sweep at any high return or outer change. At threshold $t$ the estimate $Ct$ of Section~\ref{sec:scale} applies to the current data, bounded columns and absolute dual readings on separated visits. Converting to the small integral facet row by~\eqref{sm:level} thus uses only $O(w)$ bits per new numerical bound, up to factors absorbed in $P$. Otherwise finish the sweep and apply Lemma~\ref{fo:base} at its selected stage, including the inward floors, which are bounded by $P$.

\subsection{A common multiplier}\label{fo:realize}

Lemma~\ref{fo:base} leaves room for a linear increase in $t$. We now prove that a square-root increase suffices. We need no common multiple of the clearances for different visits. Each visit absorbs its own rounding error without changing either prescribed port.

\begin{lemma}\label{fo:payment}
Take the integral base and matched direction of Lemma~\ref{fo:base}. On an open visit denote their ports by $(X_b,Y_b)$ and $(r,s)$. Put $U=\|f_b\|_1$ for an Euler visit, with base edge counts $f_b$, and $U=\|X_b\|_1+\|Y_b\|_1$ for a retained three-face. There is a $C=2^{O(w)}$ independent of $t$ such that for \emph{every} integer $\lambda\ge C\sqrt{1+U}$ there is a run of length at most $C(U+\lambda)$ through the visit from
\begin{equation}\label{fo:delivery}
                 X_b+\lambda r\qquad\text{to}\qquad Y_b+\lambda s,
\end{equation}
provided on a retained face that $\tau>2L$ and $L\ge P(1+\log(2+\lambda))$ for a sufficiently large factor fixed by the graph.
\end{lemma}
\begin{proof}
For Euler visits use~\eqref{eq:amplify}, since the return lengths and the norm of the matched direction are at most $2^{O(w)}$. Consider a retained face. A covering direction gives $s-r\in\operatorname{relint}F$ by Section~\ref{sec:surviving}. Use only the local system:~\eqref{tt:flow}, the anchor, primary pins, comparisons~\eqref{fc:comparison} and arm conditions. Do not fix the selected ports. Its right side $b'$ and the factor $J$ of~\eqref{eq:pieces} are bounded by $2^{O(w)}$: the readings were fixed before this stretch, and the arm floors are graph bounds. In particular no threshold pin enters here. Every nonnegative homogeneous solution has both port rates in $\operatorname{span}F$, their difference in $F$, and satisfies~\eqref{fc:discount}.

For an integer $K$ divisible by the clearance $\kappa$ of Lemma~\ref{fc:pay}, apply~\eqref{eq:residue} to the local base $z_b$. Write $z_b=\bar z+Ku$, with ports $(\bar x,\bar y)$ and $(u_X,u_Y)$ for $\bar z$ and $u$ respectively. By nonnegativity,
\[
 \|\bar x\|_1+\|\bar y\|_1\le J(1+\|b'\|_1)+KJ^2,\qquad
 \|u_X\|_1+\|u_Y\|_1\le U/K.
\]
The remainder still satisfies the anchor, pins and arm conditions, and $u$ supplies the supplementary pair in Lemma~\ref{fc:pay}. The two costs to balance are thus $K$ for the remainder and $U/K$ for each of the $K$ equal parts, up to factors independent of $U$.

Choose $R$ as in Lemma~\ref{fc:pay}. Let $D\ge8$ be an integer bounding $J,1+\|b'\|_1,\kappa,1+\tau,R,\|r\|_1+\|s\|_1$ and the polynomial factors in that lemma. We may take $D\le2^{O(w)}$. Put $b_0=D^4$, $a=1+b_0R$ and take $K$ to be the greatest multiple of $\kappa$ not exceeding $\lambda/a$. This leaves $j=\lambda-Kb_0R=K+(\lambda-Ka)$ copies for correction. Taking $C=D^{14}$ suffices: since $a\le D^6$, we have $K\ge\lambda/a-\kappa\ge D^7\sqrt{1+U}$. Thus $K\ge a\kappa$ and $K\le j\le2K$. Also $S\le 2D^2+U/K$ gives $DS\le K$. With $(x,y)=(\bar x,\bar y)+j(r,s)$ we have $\|x\|_1+\|y\|_1\le 3D^2K$. Thus $N=KD^4$ meets~\eqref{fc:room}, including its logarithmic requirement since $N,S\le\lambda$. Lemma~\ref{fc:pay} gives exactly~\eqref{fo:delivery}, as $j+NR=\lambda$. Its length bound is at most $D^5K(2D^2+U/K)\le C(U+\lambda)$.
\end{proof}

\subsection{Counting bits in one inspection}
\begin{proof}[Completion of the proof of Proposition~\ref{ds:inspection}]
By Lemma~\ref{fo:base} every $U$ in Lemma~\ref{fo:payment} is at most $Ct$. Take $\lambda$ to be the ceiling of the largest required lower bound, or one if there are no open visits. It is at most $2^{O(w)}\sqrt t$. Increasing $C_0$ once gives $2^{O(w)}\sqrt t\le t/C$, so this single multiplier respects all links. The constants here do not depend on the new $L$: all comparison coefficients are fixed and the arm floors depend only on the graph. After fixing $C_0,C_1$ choose $P_{\rm face}$ in~\eqref{fo:threshold} to cover $1+\log(2+\lambda)$ with the required margin. The retained alternative gives $\tau>2L$.

Check the deferred capacity tests on this assignment. If one fails, it has at most $P(1+w)$ productive positions by Lemma~\ref{sm:list}, since its demand has $O(w)$ bits. Expand it permanently and start another stretch. The reference assignment still satisfies the expansion. Otherwise all records decode, and Lemma~\ref{fo:payment} supplies the open visits at the very same ports. In particular every named crossing uses its own pair $Z,Z+\delta_e$.

At an outer change the new bit budget satisfies
\begin{equation}\label{fo:recurrence}
                   b'\le P_{\rm step} b.
\end{equation}
Indeed the sweep bounds each new reading by $Ct$, hence by $O(w)$ bits. The readings of different children enter right sides, so a single right-side column in a minor charges their maximum bit length up to a logarithmic term for the number of rows. A two-label lift costs only the logarithm of its unary size. A long planar list contributes its logarithmic cost, and the entries of Lemma~\ref{sm:law} also cost at most $P(1+w)$ bits. The short lists contain at most $P(1+L)$ occurrences by Proposition~\ref{fc:alternative}, with a factor at most $P$ per occurrence for support and height preparation. Thus the new budget is at most $P(1+w+L)$, also for a capacity expansion. Substituting~\eqref{fo:budget} and~\eqref{fo:threshold} gives~\eqref{fo:recurrence} with a sufficiently large $P_{\rm step}$, which also covers the final selected bit length.

After $J_0$ outer changes the budget is at most $P_{\rm step}^{J_0}b_0$. For the general inspection, $P=2^{(2+n)^{O_k(1)}}$ covers the initial budget $b_0$, including the endpoint bit lengths. Since $J_0$ is polynomial in $n$, $2^{\mathrm{poly}(n)}$ bits suffice. On a high return this allows doubly exponential size to write the lift or the list of bounded occurrences and intervening itineraries, including the inherited pins. Otherwise the total length is at most doubly exponential by Lemmas~\ref{fo:payment}, \ref{sm:list}, \ref{sm:law} and~\ref{lem:planar-linear}: even the exponent in Lemma~\ref{sm:list} is at most $P$. Shorten whole private lists at the selected ports, reuniting split powers before undoing~\eqref{eq:norm}. The peak is at most the initial maximum plus $W$ times the length.
\end{proof}

\begin{proof}[Proof of Theorem~\ref{thm:low} in dimension four]
Refine the route by support. Every rank-four visit is anchored since its space is $\R^4$, so there is no high return. Here $P=G^{O(1)}$ and $J_0=O(|Q|)$. The initial lifts use only graph bounds, so we may take $b_0\le P(1+\log_2(2+B))$, counting the endpoints separately. By~\eqref{fo:recurrence} the final bit budget is at most $G^{O(|Q|)}\log_2(2+B)$. Decoding multiplies this bit bound by at most another factor $G^{O(1)}$, including the exponent in Lemma~\ref{sm:list}. Thus length and peak are at most $(2+B)^{G^{O(|Q|)}}$, as required since $\log_2 G=O(\binsize)$. The lower bound is~\cite[Theorem~11]{CLLLM20}.
\end{proof}

\begin{proof}[Proof of Corollary~\ref{cor:pspace}]
Guess a run of length and peak at most the bound $L$ of Theorem~\ref{thm:low}, checking both bounds and nonnegativity at each step. Accept only at the target. One configuration and a step count use $O(\binsize+\log(2+L))$ bits in either dimension. Savitch's theorem~\cite{Savitch70} at most squares this bound. For hardness add an idle counter to a binary two-counter instance~\cite{BFGHM15,BEFGHLMT21}.
\end{proof}
\section{Upper bounds from the route rank}\label{sec:descent}

\subsection{Counting rank decreases}\label{ds:count}

The two contributions to~\eqref{sm:route} play different roles. A rank decrease of one suffices if the parent translate is unknown. If it is fixed, we must also fix the child's translate or lose another dimension. At the highest weight we shall also count how many visits can require such a decrease \emph{after} the initial flow trial.

For $k\ge5$ consider just the visits with $h_i(V_i)=k$. At visit $i$ test whether a direction of the split system~\eqref{tt:split} can satisfy
\begin{equation}\label{ds:full}
        f_i^-+f_i^+>0 \quad\text{on every internal edge},\qquad
        m_{i,j}>0 \quad\text{on every row $j$ active on $V_i$},
\end{equation}
where $m_i$ is the middle stock rate. Test first on the original route, then in isolation, setting both port rates to zero. These are polynomial-time linear programming tests: replace each strict lower bound by one, by homogeneity. A local solution extends by zero to the rest of the route.

Let $t$ count the visits at this weight that pass~\eqref{ds:full} on the route but not in isolation. There is one convention when $d>k$: for a visit at this weight with an inactive row, count its number of states instead if it passes the route test, irrespective of the local test. Thus $t\le |Q|$. For $d=k$ no such convention is needed.

\begin{theorem}\label{ds:bounds}
Fix $k\ge3$ and allow the number of counters to vary. Every feasible route of rank $h\le k$ admits a run on that route with length and peak at most
\[
 \begin{cases}
    2^{\mathrm{poly}(n)} & k=3,\\
    2^{2^{\mathrm{poly}(n)}} & k=4,\\
    F_{k-2}(C_k(n+1)) & k\ge5.
 \end{cases}
\]
More generally it suffices that, for each visit $i$,
\begin{equation}\label{ds:test}
                h_i(V_i)\le k\qquad\text{or}\qquad h_i(W_i)< k .
\end{equation}
For $k\ge5$ a more precise length and peak bound is
\begin{equation}\label{ds:profile}
 D_k^{t+1}\bigl(2^{p_k(n)}\bigr),\qquad
 D_k(x)=\begin{cases}
  2^{2^{p_k(x)}} & k=5,\\
  F_{k-3}(C_k(x+1)) & k\ge6,
 \end{cases}
\end{equation}
for a polynomial $p_k$ and a constant $C_k$. Existence of a successful route satisfying the chosen restriction is in PSPACE, EXPSPACE and $\mathcal F_{k-2}$, respectively.
\end{theorem}
\begin{proof}
For $k=3$ the length and peak bounds are Proposition~\ref{sm:flow}. For $k\ge4$ give a visit weight equal to its rank if anchored and its rank plus one otherwise. We use only the anchors actually imposed, without recomputing the route rank. Use $V_i$ whenever the first alternative in~\eqref{ds:test} holds and cut down to $W_i$ otherwise. Section~\ref{sec:surviving} gives weights at most $k$, strictly below $k$ on visits introduced by cutting. Keep both stocks at each crossing with their signed update. For $k\ge5$ postpone support refinement at weight $k$.

\paragraph*{Weight at most four}
For $k=4$ there is no high visit in Proposition~\ref{ds:inspection}. With only direct refinements the prepared chain has polynomial size. If cuts are used, we need the bound in terms of the \emph{original} input, not the expanded size. All visits introduced by cutting have weight at most three: rank at most two, or rank three with an anchor. For the count of outer changes in Section~\ref{fo:scale}, treat them as children from the outset, not as original visits. Use the explicit schemes and the anchored child rule of Section~\ref{fo:trial}, just as for initial lifts.

Indeed their number is at most $2^{\mathrm{poly}(n)}$, their graphs are subgraphs of the input, and each inherited anchor has polynomial bit length. Hence even the initial lifts needed for a lack of positivity have singly exponential size. Their aggregate graph and matrix costs fit the factor $P$ in~\eqref{fo:budget}, with $\log(2+P)$ polynomial in the original $n$. Later readings in~\eqref{sm:chart} enter only on the right. The additional visits introduce no deferred tests or outer changes. Only the polynomially many directly refined visits can incur those costs. Thus~\eqref{fo:recurrence} still applies polynomially many times and gives the claimed double exponential.

\paragraph*{The first decrease at weight $k\ge5$}
Take as high exactly the visits of weight above four. Every replacement in Proposition~\ref{ds:inspection} strictly lowers weight. For unanchored parents the rank drop suffices. For anchored parents of rank $j$, children of rank $j-1$ inherit anchors and the rest have rank at most $j-2$.

Test all weight-$k$ visits on the \emph{original} system before any cuts. Failure of~\eqref{ds:full} means a covering direction misses an edge or an active middle coordinate. Make all such replacements and all separate-height replacements of Section~\ref{fo:trial} on the same reference run. Separation gives~\eqref{sm:level} with the initial anchor readings. Total size is singly exponential: the trial has polynomial bit size, Lemma~\ref{sm:trial} gives singly exponential occurrence and reading bounds, and the height thresholds are polynomial in unary graph size for fixed $k$.

For the remaining visits of weight $k$, first refine by support those for which we counted all states. This gives at most the indicated number of visits, of weight at most $k$. Keep each other visit intact whenever its inactive rows have legal offsets at all states. Otherwise some inactive row $j$ has $X_{*,j}+o_j(q)<0$ at a state $q$. Here $d=k$ and the rank is $k-1$, since rank $k$ would leave no inactive row. Hence $V_i=\ker e_j^{\mathsf T}$. Pinning $X_{*,j}<|Q|W+1$ to its reference value gives an anchor. Now refine by support: even children of rank $k-1$ inherit this anchor by the state offsets, so all weights are below $k$.

An intact visit passing~\eqref{ds:full} in isolation never causes a return. Its local direction extends by zero in every later trial since both port rates vanish and the edge counts are private. Its edges and active middle coordinates therefore stay unbounded. For this local direction the two half-flows, in their respective orientations, gain strictly on all active rows. With the fixed local threshold we obtain positive returns on all these rows at once, covering any subset with zero port rate in a later trial. All other intact visits of weight $k$ were counted once. This leaves at most $t$ returns of weight $k$.

\paragraph*{Counting inspections}
Iterate the construction of Proposition~\ref{ds:inspection}, always lifting the same reference run and keeping the high designation on unchanged high visits. Each return decreases the vector of counts of weights $k$ down to five lexicographically. A successful run projects edge for edge. For $5\le i\le k$ write $D_i$ as in~\eqref{ds:profile} with the same polynomial and constant throughout, chosen for rank bound $k$. First choose $D_5$ for one inspection. For sufficiently large $x$ and a fixed $a\ge3$ we have
\begin{equation}\label{ds:rec}
        D_i(x)\le F_{i-3}^{a}(x),\qquad
        D_i^{x+1}(x)\le F_{i-2}(a(x+1)).
\end{equation}
Indeed a constant number of $F_2$ iterations covers $D_5$, and for $i\ge6$ already $F_{i-3}(x)\ge C_k(x+1)$. The second bound follows by iteration. Take $C_k\ge a$.

Starting with chain size at most $x$, $D_i(x)$ bounds the size through and \emph{including} the first inspection that succeeds or replaces a parent of weight at least $i$. For $i=5$ this is one inspection. For the step from $i$ to $i+1$, at most $x$ returns of weight $i$ can intervene, since lower returns create none of this weight. Each such return ends one block already bounded by $D_i$; the last block ends with success or a higher return. Thus $D_i^{x+1}(x)\le D_{i+1}(x)$ by~\eqref{ds:rec}. This argument bounds the entire chain, including all unchanged visits, and the length and peak on success.

At the top use only $t+1$ blocks. A singly exponential starting size covers preparation and the fixed lower threshold on $x$. Replacing the two polynomials in the starting size and $D_5$ by a common majorant $p_k$ can only increase the bound. This proves~\eqref{ds:profile}. Since $t\le |Q|\le n$,~\eqref{ds:rec} and a constant number of extra $F_{k-3}$ iterations for the initial size give $F_{k-2}(C_k(n+1))$, enlarging the final constant if necessary.

\paragraph*{Decision}
Test $h\le k$ or~\eqref{ds:test}, as required, on the original route by~\eqref{sm:cone} before searching for a run. Compute $t$ there as well when using~\eqref{ds:profile}. For $k=3,4$ guess the route and use the bounded search of Corollary~\ref{cor:pspace}, checking that the run follows the route. There are at most $n$ physical counters. For $k\ge5$ enumerate the routes and walks deterministically up to the length bound. Evaluation of $F_j(x)$ by nested iterations costs polynomial time in its value for fixed $j$: each leaf increments by one and the tree has depth $j$. Enumeration takes at most an exponential of a polynomial in the bound and $n$, absorbed by a constant number of additional $F_{k-3}$ iterates. No reference stocks or anchors have to be computed by this search.
\end{proof}

\begin{proof}[Dimension bounds in Theorems~\ref{thm:fixed} and~\ref{thm:scc}]
Apply Theorem~\ref{ds:bounds} with $h\le\min\{g,g_{\rm scc}+1\}$ and $g\le d$. For fixed $m\ge4$, $g_{\rm scc}\le m$ gives $\mathcal F_{m-1}$, hence TOWER for $m=4$. The restriction $g\le m$ gives EXPSPACE for $m=4$ and $\mathcal F_{m-2}$ for $m\ge5$. At $g\le3$ we obtain PSPACE, with hardness already for two counters~\cite{BFGHM15,BEFGHLMT21}. TOWER-hardness for $g_{\rm scc}\le4$ follows from~\cite[Theorem~29]{CGOSZ26} or Proposition~\ref{sx:hard} below.
\end{proof}

\subsection{Few visits of maximum weight}

For $d=k$, form a chain with zero-update crossing edges. Take a state with loops $e_1,\ldots,e_k$, then arbitrarily many states with loops $\pm e_1,\ldots,\pm e_k$ each, and finally a state with loops $-e_1,\ldots,-e_k$. All visits have weight $k$ and pass~\eqref{ds:full} by carrying $\one$ across the crossings. Only the first and last fail in isolation, so $t=2$.

An extra inactive row can prevent such a count. Take $r$ copies of the pair consisting of the first and last states. Join the $2r$ states in order by zero edges and close the chain by two edges $-e_{k+1},+e_{k+1}$ through a new state. The single SCC passes~\eqref{ds:full} in isolation: take the first state's loops in the first half and all remaining edges in the second, once each. Yet at zero exterior stocks the return is disabled. A path from the first to the last state using every loop once splits into $2r$ visits of weight $k$ on its support.

\begin{corollary}\label{ds:joint}
For fixed physical dimension $d\ge5$, take $k=d$ in~\eqref{ds:profile} and consider existence of a successful route subject to the following restrictions. Weights refer to the original $h_i(V_i)$.
\begin{enumerate}[(i)]
\item For $d=5$ the problem is elementary for any fixed bound on $t$, in particular for a fixed bound on the number of SCCs.
\item For $d\ge6$ the problem belongs to $\mathcal F_{d-3}$ on routes with $t=0$, or with at most one visit of weight $d$ and all others of weight at most $d-2$.
\end{enumerate}
In particular the improved bounds apply to strongly connected control graphs.
\end{corollary}
\begin{proof}
For $d=5$,~\eqref{ds:profile} iterates a double exponential a bounded number of times. For $d\ge6$ and $t=0$, it applies $F_{d-3}$ just once to an elementary argument. On a single component the route and local tests coincide, so $t=0$.

If the unique weight-$d$ visit loses weight in preparation, one $D_d$ block suffices. Otherwise it stays intact and all other visits start at weight at most $d-2$. No weight $d-1$ can arise before the top replacement. Thus $D_{d-1}$ covers the search through that replacement or earlier success, and one $D_d$ block suffices thereafter. By~\eqref{ds:rec} the preliminary $D_{d-1}$ costs only constantly many $F_{d-4}$ iterations, admissible in the input function for $\mathcal F_{d-3}$. Test the restrictions before searching each route. For $j=d-3\ge3$ the enumeration overhead on a bound $F_j(y)$ is absorbed by $F_{j-1}^{c}(F_j(y))\le F_j(y+c)$ for some constant $c$ and sufficiently large $y$, by the defining iteration. This uses just one application of $F_j$ to the enlarged argument.
\end{proof}
\section{Exponential-space hardness in five dimensions}\label{sec:five}

Czerwi\'nski and Orlikowski~\cite{CO22} proved EXPSPACE-hardness for binary $6$-VASS. We prove Theorem~\ref{thm:fixed}\textup{(i)} in the following form.

\begin{proposition}\label{fv:hard}
There is a fixed five-counter control graph with designated states $p_{\rm in},p_{\rm out}$ in which only two updates depend on a positive integer $q$. They are $+q e_u$ and $+q e_E$ on distinct counters; every other update is zero or a signed coordinate unit. Given $q$ in binary, deciding
$p_{\rm in}(\mathbf 0)\reach p_{\rm out}(\mathbf 0)$
is EXPSPACE-hard under deterministic logspace many-one reductions.
\end{proposition}

\paragraph*{Matching two programs}
The generator starts at $p_{\rm in}$ and the machine at $p_{\rm out}$, both with all counters zero. Each has a single exit with no outgoing edges. Identify the two exits, keeping the programs otherwise disjoint, and reverse the machine, negating its updates. Reversal visits the same configurations in reverse order. Thus reachability is equivalent to a \emph{match}: the two forward programs reach the same vector at their common exit. We denote the five counters by
$(a,t,L,E,u)$ in the generator and $(S,X,Y,C,D)$ in the machine, in that order.
Only the generator uses $q$. For $N=2^q$ it aims to produce $N^2$ units, then halve $a$ exactly $q$ times, leaving $N$ units in $a$ and $N(N-1)$ in $u$. The intended machine run records $N$ units in $D$ for each of $N-1$ simulated zero tests. Neither program alone enforces these values. An incomplete division leaves credit in $E$; at a match, the same amount in $C$ reduces the number of tests available to the machine.

We write $+kR$ and $-kR$ for adding and subtracting $k$ units on counter $R$, omitting the coefficient one, and $V\to W$ for a unit transfer. Commas within an update denote simultaneous changes, semicolons denote succession, and superscripts $*$ and $+$ allow respectively zero or more and one or more repetitions. We implement fixed updates by private paths of signed coordinate units, decrements first. Counter values refer to instruction boundaries. Finite control records permutations and residues.

\subsection{Counting assertions on the machine side}
Set $G=64$. Execute $(+GS,+C)^+$ and let $M$ be the resulting value of $S$. Subtract one from $S$, leaving $C=M/G$ and $D=X=Y=0$. The machine preserves $S+X+Y=M-1$ until it restores the unit at the exit.

To \emph{assert} $U=0$, where $(U,V,W)$ is a permutation of $(S,X,Y)$, execute
\[
       (+D);\quad (V\to U,+D)^*;\quad (W\to V,+D)^* .
\]
Then read the logical tuple $(U,V,W)$ from the old positions $(W,U,V)$. The increase in $D$ is at most $1+V_{\rm in}+W_{\rm in}=M-U_{\rm in}$. It equals $M$ exactly when $U$ was zero and both loops ran to exhaustion. Such an \emph{exact} assertion restores the logical data. We allow any of the six initial assignments of the data counters before the first additions and require the displayed order at the common exit. This loses no computation: permuting the initially zero positions permutes the final assignment in the same way.

The first group contains $G-1$ assertions and each subsequent group $G$, independently of machine steps. Decrement $C$ just before the first assertion of each group. Only an accepting state leads to the exit sequence: execute $(X\to S)^*;(Y\to S)^*$, then pad with assertions of $Y=0$. Finish only at a group boundary after at least one group, adding one back to $S$. No other instructions change $C,D$. Thus the number of assertions at exit is $G(M/G-C)-1$, and
\begin{equation}\label{fv:machine}
 S+X+Y=M,\qquad GC\le M-1,\qquad D\le M(M-1-GC).
\end{equation}
Equality in the last bound certifies that every assertion was exact. Conversely, let $M$ be a positive multiple of $G$. Given an accepting computation respecting the data budget $M-1$ and using at most $M-1$ genuine zero tests, we can implement them by exact assertions, clear $X,Y$ and pad to $M-1$ assertions, reaching $(M,0,0,0,M(M-1))$.

\subsection{Restoring tests and division}\label{sx:transfers}
The generator and the reductions in Sections~\ref{sec:six} and~\ref{sec:higher} use the same division round. They differ in how they charge its transfers. We first analyse the three counters on which the division acts.

In the multiplication-triple construction~\cite[arXiv version, Algorithm~1]{CO22}, take $m=2$ and $(x_1,x_2,b)=(v,w,y)$. Keeping only the transfers gives
\[
 J(v;w,y)=(w\to v)^*;\ (y\to w)^*;\ (w\to y)^*;\ (v\to w)^* .
\]
Put $X=v+w$, $W=X+y$. Write $r_j$ for the amount left in the source of loop $j$ immediately after that loop. The first two loops transfer $W-v_{\rm in}-r_1-r_2$ units in all, the last two $W-r_2-r_3-r_4$. Thus the shortfall $\eta$ from $2W$ transfers satisfies
\begin{equation}\label{sx:loss}
 \eta=v_{\rm in}+r_1+2r_2+r_3+r_4,\qquad X_{\rm out}=X_{\rm in}-r_1+r_3,\qquad v_{\rm out}=r_4 .
\end{equation}
It vanishes exactly when $v$ was zero and all four loops ran to exhaustion, restoring all three counters. We call such a test exact.

For $\lambda\in\{2,9\}$ put $U_\lambda=(-\lambda w,+v,+(\lambda-1)y)$ and define
\[
 D_\lambda(v,w;y)=(v\to w)^*;\ \langle w\ge3\rangle;\ J(v;w,y);\ U_\lambda^*;\ J(w;v,y).
\]
The check $\langle w\ge j\rangle$ subtracts $j$ and immediately refunds it on a private path. A round preserves $W$.

\begin{lemma}\label{sx:division}
If $e$ is the sum of the two shortfalls in a round, then
$X_{\rm out}\le X_{\rm in}/\lambda+e\le X_{\rm in}\lambda^{e-1}$,
with the second inequality strict for $e>0$. For $e=0$ the round divides $X_{\rm in}$ exactly by $\lambda$ and leaves $w=0$.
\end{lemma}
\begin{proof}
Let the two shortfalls be $\eta_1,\eta_2$. Just after the first test,~\eqref{sx:loss} gives $X_1\le X_{\rm in}+\eta_1$ and $v_1\le\eta_1$. Just before the second test, $v$ is therefore at most
$v_1+(X_1-v_1)/\lambda\le X_{\rm in}/\lambda+\eta_1$.
By~\eqref{sx:loss} with $v,w$ interchanged, $X_{\rm out}$ is at most this value plus $\eta_2$, since the second shortfall includes all remaining $w$. Exact tests force the initial transfer and the division to run to exhaustion. Conversely exhaustive choices give exact tests whenever $X_{\rm in}\ge3$ is divisible by $\lambda$.

The check ensures $X_{\rm in}\ge3$. For $e\ge1$ we have $X_{\rm in}/\lambda+e<X_{\rm in}(1+e)/2\le X_{\rm in}\lambda^{e-1}$.
\end{proof}

\subsection{Generating the total and paying for divisions}
Start with $(+q u);(+a)$ and execute $m\ge1$ rounds of
\[
      (u\to L);\quad (a\to t)^*;\quad \bigl((-t,+4a);(+q E)\bigr)^+ .
\]
The last loop uses a single private path, with a choice only at its end to repeat or finish the round. Thus $+q u$ occurs once at initialisation and $+q E$ on just one edge of a fixed simple cycle. Each traversal adds three to $a+t$ and $q$ to $E$. Since the loop consumes $t$ without replenishing it, it runs at most as many times as the value of $a+t$ at the start of the round. Put $r=q-m$ and let $z=a+t$ after the rounds. Then
\[
  1+3m\le z\le4^m,\qquad u=r,\qquad L=m,\qquad
  E=\frac{q(z-1)}3 .
\]
From now on $Z=a+t+u=z+r$ is conserved. Each growth round has supplied one unit of $L$ for a division; the unused $r$ units in $u$ still count towards $Z$.

On $(a,t,u)$ the conserved sum is $W=Z$. Require at least two transfers per test and exempt the first two from payment. Count the others modulo twelve, carrying the residue from one test to the next, starting at zero. Subtract one from $E$ on each twelfth counted transfer and ignore the final residue. An exact test meets the minimum since $Z\ge4$.

Execute $h\ge0$ blocks $(-L);\,D_2(a,t;u)$. Then $h\le m\le q$ and $L=m-h$. Let $\Delta$ be the total shortfall of the $2h$ tests. They count $4h(Z-1)-\Delta$ transfers after exemptions. Since $z\equiv1\pmod3$, the remaining credit is
\begin{equation}\label{fv:credit}
 E=\frac{q(z-1)}3-\left\lfloor\frac{4h(Z-1)-\Delta}{12}\right\rfloor
  =\left\lceil\frac{(q-h)(z-1)-hr}{3}+\frac{\Delta}{12}\right\rceil .
\end{equation}

\begin{lemma}\label{fv:match}
For $N=2^q$ the generator can reach $(N,0,0,0,N(N-1))$ in the order $(a,t,L,E,u)$. At any match the common vector is this one, $M=N$ and every machine assertion is exact.
\end{lemma}
\begin{proof}
Take $q$ exhaustive growth rounds, giving $(a,t,u)=(N^2,0,0)$, then $q$ exact halvings. Even the last starts with $2N\ge4$. The $4q(N^2-1)$ counted transfers cost exactly the initial credit. As $E$ only decreases in this phase, every payment is enabled.

Conversely, at a match, \eqref{fv:machine} gives
\begin{equation}\label{fv:cost}
 M=a+t+L,\quad GE\le M-1,\quad Z=M-L+D\le M^2-GME-L .
\end{equation}
Suppose $s=q-h\ge1$. Then $r\le s$ and $h+1\le3z/4$ since $h\le m$ and $z\ge1+3m$. By~\eqref{fv:credit},
\[
 12E\ge4s(z-h-1)\ge sz,\qquad M-1\le Z+L-1=z+s-1\le sz .
\]
This contradicts $GE\le M-1$ since $G=64$. Thus $h=m=q$, $r=L=0$, $Z=z\le N^2$ and $E=\lceil\Delta/12\rceil$.

Iterating the additive bound of Lemma~\ref{sx:division} gives
$M=a+t\le Z/N+\Delta\le\sqrt Z+\Delta$.
On the other hand, \eqref{fv:cost} gives $M\ge\sqrt Z$ and
\[
 GME\le M^2-Z=(M-\sqrt Z)(M+\sqrt Z)\le2M\Delta .
\]
Since $12E\ge\Delta$ and $G>24$, we have $\Delta=E=0$. Now $\sqrt Z\le M\le Z/N\le\sqrt Z$, so $M=N$ and $Z=N^2$. The last division leaves $t=0$, whence $a=N$ and $u=D=N(N-1)$. This attains equality in~\eqref{fv:machine}.
\end{proof}

\subsection{Reading the input from the tape length}
\begin{proof}[Proof of Proposition~\ref{fv:hard}]
By Lemma~\ref{fv:match} we need only analyse the machine for $M=N$ and exact assertions. It has $P=N-1$ data units and may use $P$ assertions including padding.

\paragraph*{A circular tape}
Represent a $q$-bit word of value $v$ by $(X,Y,S)=(v,0,P-v)$, initially with $v=0$. To read the leading bit $b$ and append a bit $e$, guess $b$, choose $e$ according to the control, and run $(-X,+2Y,-S)^*$. Then assert and rename as follows, using the logical positions after the assertion:
\[
\begin{array}{cccc}
 b & \text{assert} & \text{new }(X,Y,S) & \text{new value of }X\\ \hline
 0 & X=0 & (Y,X,S) & 2v\\
 1 & S=0 & (X,S,Y) & 2v-P
\end{array}
\]
The first assertion forces $v$ iterations, possible if and only if $2v\le P$; the second forces $P-v$ iterations, possible if and only if $2v\ge P$. Since $P=2^q-1$ is odd, exactly the true leading bit works. Transfer $e-b$ units from the new $S$ to the new $X$, reversing direction if negative. This is enabled: $2v-bP$ is even and hence below $P$ for $b=0$, and odd and hence positive for $b=1$. The result $2v-bN+e$ implements one shift with one assertion.

\paragraph*{Decoding}
Use cells of a fixed width $w$, a power of two, with room for a fixed alphabet and several tracks. Blank is all zeros; reserve $10^{w-1}$ for a boundary cell. Write this cell, checking that the old bits are zero, then copy bits until the first return of its leading one. Require the zeros copied after the write to form an integral number $d\ge2$ of blank cells. Thus $q=w(d+1)$: only one bit was set, and if $q<w$ it would have returned during the write.

A scan guesses an old cell before rewriting it and verifies all its bits before proceeding, even on the last step. With a head mark on one track this implements a one-tape step in $O(q)$ shifts. A right move marks the next cell. For a left move leave a temporary mark at the old head, scan from the boundary guessing and marking its predecessor, and require the very next cell to carry the temporary mark, which is then erased. Reject premature encounters with that mark and moves across the boundary.

To recover $d$, mark all ordinary cells active. On each lap keep every second active cell, starting with the second, and remember the parity of the old count. On a separate lap append this bit to an output track with a distinct unwritten symbol. Stop when no active cells remain. This writes the binary digits of $d$ least significant first, in at most $d$ cells. Reverse them by successive scans and parse them as $1\,x\,1\,0^\ell$, using the last one as delimiter. Reject a failed parse. Place $x$ at the start of the tape and clear the scratch tracks. Decoding takes polynomially many shifts in $q$.

\paragraph*{Reduction}
Fix a deterministic one-tape decider for an EXPSPACE-complete binary language, with a left end that the head never crosses. For instance, ask whether a deterministic one-tape machine accepts its input using at most $2^j$ cells, including the input, with $j$ supplied in unary. A universal simulator can stop after the number of bounded configurations, using exponential space. Hardness follows by fixing any exponential-space decider and writing its polynomial exponent in unary in logspace. On inputs of length $k$ our fixed decider uses at most $H(k)=2^{p(k)}\ge k+2$ cells for a fixed polynomial $p$ with nonnegative integer coefficients, and at most $2^{cH(k)}$ steps by configuration counting. Run this decider on the decoded word, allowing clearing and padding only upon acceptance.

For a word $x$ of length $k$ output the graph with
$d=(1\,x\,1\,0^{p(k)+c_0})_2$ and $q=w(d+1)$.
Choose the positive constant $c_0$ so that $d\ge H(k)$, $q\ge6$ and the number of assertions before padding is at most
$\operatorname{poly}(q)+O(q\,2^{cH(k)})\le 2^q-1$.
Indeed, increasing $c_0$ makes $q\ge2cH(k)$ uniformly in $k$, so the simulation costs $O(q\,2^{q/2})$ assertions and we can take the minimum $q$ arbitrarily large. Since $G=64$ divides $N$, acceptance permits an exact simulation, clearing and padding to the generator's exit vector. Conversely, a match forces all shifts to be exact by Lemma~\ref{fv:match}, so the decoded input is $x$ and the decider accepts it.

To write each of the two labels the transducer counts polynomially many padding bits, changes the final zero of $d$ to one and appends $\log_2 w$ zeros. This takes deterministic logspace and gives an ordinary binary $5$-VASS instance of total bit length $n=O(p(k)+k+1)$.
\end{proof}
\section{Tower hardness in six dimensions}\label{sec:six}

Czerwi\'nski and Orlikowski~\cite[arXiv version, Theorem~4]{CO22} proved TOWER-hardness with eight counters using multiplication triples. Czerwi\'nski et al.~\cite[Theorem~29]{CGOSZ26} obtained hardness at SCC dimension four without fixing the number of counters. The following proves Theorem~\ref{thm:fixed}\textup{(ii)} and strengthens the hardness part of Theorem~\ref{thm:scc}.

\begin{proposition}\label{sx:hard}
Reachability in unary $6$-VASS is TOWER-hard under elementary many-one reductions, even with $g_{\rm scc}\le4$, signed coordinate unit updates and both endpoint vectors zero.
\end{proposition}

We use five counters to transform triples and one to check zeros at prescribed cuts. We allow a surplus $\Delta\ge0$ in a triple $(B,C,4BC+\Delta)$. An exact step divides $C$ by $2^B$ and replaces $B$ by $2^B$. Each transfer missing from the tests during division costs one doubling in the construction of $2^B$. This more than offsets any increase in the quotient: the new triple has positive surplus, which no later step can remove.

\subsection{Conventions for both reductions}\label{sx:conventions}

\paragraph*{Source programs}
We use two nonnegative registers, initially zero, and acceptance by final state. Instructions are unit increments, unit decrements, zero tests and control moves. A decrement requires a positive register; a test requires zero and leaves it unchanged. We count executions of test instructions, not decrements. Put
$B_0=1$ and $B_{j+1}=2^{B_j}$.
Here we bound the register sum throughout by $B_H$, with $H$ given in unary (cf.~\cite[full version, Theorem~38]{CGOSZ26}). In Section~\ref{sec:higher} we bound only the number of tests. Increasing a bound on an arbitrary program may turn rejection into acceptance. The following choice of source programs allows us to increase either bound.

\begin{lemma}\label{sx:source}
Fix $k\ge3$ and a language in $\mathcal F_k$. On a source word of length $n_0$ one can produce a program with $O(n_0+1)$ instructions and a positive unary parameter $s$ in time below level $k$, elementary for $k=3$. On a negative input there is no accepting run, even without bounds. On a positive input there is an accepting run on which both the maximum register sum and the number of tests are at most
\[
 S_k(s)=\begin{cases} B_s & k=3,\\ F_k(s) & k\ge4.\end{cases}
\]
\end{lemma}
\begin{proof}
Take a fixed deterministic decider with time bound $T=S_k(p(n_0))$, where $p$ is computable below level $k$ and may be increased so that $T\ge n_0+2$. At level three we use the tower characterisation of~\cite{Schmitz16}: explicitly, $F_2(B_j)\le B_{j+2}$ for $j\ge2$, so $F_3(x)\le B_{3x+4}$ by starting at $B_{x+2}\ge x$.

Represent each tape by two stacks, keeping the scanned symbol in control. Store a stack in a fixed base with nonzero digits, top digit least significant and empty stack zero. To push, multiply by the base and add the digit; to pop, divide with remainder, returning a blank on empty. Transfers through an empty auxiliary register suffice, with residues in control. Initialising the input takes $O(n_0+1)$ pushes. Since stack lengths are $O(T)$, the constant number of registers have values at most $2^{O(T)}$ and the simulation takes $2^{O(T)}$ unit operations including the transfers.

Encode these register values $r_i$ by $\prod_i p_i^{r_i}$ for distinct fixed primes $p_i$, starting at one and using the second register for transfers. An increment multiplies by $p_i$. To branch on zero versus decrement, divide by $p_i$. On remainder zero keep the quotient and take the decrement branch; otherwise restore the dividend and take the zero branch. Each transfer loop exits by a zero test and continues by a decrement, so the simulation is faithful without bounds. Each fixed-factor operation takes time linear in the encoded value plus one. Thus both the register sum and the number of instructions executed are at most $2^{2^{O(T)}}$.

A constant increase of $p(n_0)$ absorbs this overhead: at level three it adds tower levels, and otherwise $F_k(z+1)\ge F_{k-1}(F_k(z))$ with $F_{k-1}(z)\ge2^z$ for $z\ge1$. Take $s=p(n_0)+O(1)$. Writing $s$ in unary is still below level $k$, since converting the binary output of the computation of $p$ takes at most exponential time in its length. The program has constant size apart from input initialisation.
\end{proof}

\paragraph*{VASS programs}
Use the notation and private unit paths of Section~\ref{sec:five}. Each syntactic call site has a private copy of the program. Repetitions reuse the same copy.

After adding any controlling counter, replace each nonzero update $u$ by a private path of $\|u\|_1$ signed coordinate units, monotone in each coordinate. For a zero move increment and then decrement one counter. The path is enabled precisely when the edge is, with the same effect. Every closed walk meeting an intermediate state rotates to a concatenation of complete paths. Thus neither subdivision nor the private debit and refund of a check adds a cycle direction within an SCC. For cycle effects only, we may therefore count each check as a zero update before expansion.

\subsection{Charging the transfers}
We use $J$ and $D_\lambda$ of Section~\ref{sx:transfers} without the credit rule. Let $d$ be a counter distinct from $v,w,y$. For simulation write $Z(v;w,y)$ for $J(v;w,y)$ with each transfer debiting $d$ by one. For division charge each test transfer to $d-y$: when $y$ changes by $\delta y$, change $d$ by $\delta y-1$. The four loops then change $d$ by $-1,-2,0,-1$ per transfer. The division update $U_\lambda$ adds $\lambda-1$ also to $d$, preserving $d-y$.

The enclosing program debits $d$ once immediately before each $D_\lambda$. This is the only extra debit per round. For $P\ge0$ rounds of total shortfall $E$, summing the debits and iterating Lemma~\ref{sx:division} gives
\begin{equation}\label{sx:rounds}
 (d-y)_{\rm out}=(d-y)_{\rm in}-(4W+1)P+E,\qquad
 X_{\rm out}\le X_{\rm in}\lambda^{E-P},
\end{equation}
with strict inequality if $E>0$.

For $P\ge1$ exact rounds starting with $y=0$ and $d=4WP-\rho$, $\rho\ge0$, it suffices for the guards on $d$ that the intended final $y$ be at least $\rho+P$. Indeed, after the $j$-th extra debit and until the next, if $R$ test transfers remain in all, then
\begin{equation}\label{sx:guard}
 d=R+y-\rho-j .
\end{equation}
Until the last test starts, $R\ge2W$ and $\rho+j\le W$. During that test $d$ is nonincreasing and ends at $y_{\rm out}-\rho-P\ge0$. Thus the actual counter $d$ stays nonnegative throughout.

\subsection{One exponential step}\label{sx:step}
Use five counters in the roles $(p,d,x,t,s)$ and a sixth counter $z$. Put
\[
 I(B,C,\Delta)=(B,4BC+\Delta,C,0,0),\qquad B\ge1,\ C\ge3,\ \Delta\ge0 .
\]
A bracket such as $[p,t]$ requires the listed counters to be zero at a fixed cut.

\paragraph*{Fixed cuts}
Lay out all steps in sequence. Every bracket occurs once, in the same order on all complete paths. Use the controlling counter of~\cite[arXiv version, Lemma~9]{CO22}: for physical counter $i$ let $n_i$ count the remaining brackets listing it. On every ordinary update $u$, including initialisation, add $\sum_i n_i u_i$ to $z$. A bracket has zero effect and decreases the corresponding coefficients by one. Let $U_j$ list the physical counters at bracket $j$ and $X^{(j)}$ be the vector there. Starting at zero, at any boundary with current vector $X$ after $r$ brackets we have
\[
 z=\sum_{j=1}^r\sum_{i\in U_j} X_i^{(j)}+\sum_i n_i X_i .
\]
An update changes only the last sum, and at a bracket the terms removed from that sum pass into the first. Hence $z$ never blocks a run and, frozen after the last bracket, is zero exactly when all required zeros held. Within an SCC the coefficients are constant, so the effect on $z$ is a fixed linear combination of the other effects. Renaming roles does not change the physical counters.

\begin{lemma}\label{sx:step-lemma}
From $I(B,C,\Delta)$ the following program, subject to its brackets, outputs $I(B',C',\Delta')$ in the new order $(x,p,t,d,s)$:
\[
\begin{array}{@{}l@{}}
 \bigl( (-p,-d);\ D_2(x,t;s);\ \langle x\ge3\rangle \bigr)^*;\quad [p,t];\\[2pt]
 (-s,-d,+4p)^*;\quad [d];\quad (-x,+t,+4p)^*;\quad [x];\\[2pt]
 (+x);\quad \bigl( (-s,+4p);\ (x\to d)^*;\ (-d,+2x)^* \bigr)^*;\quad [s,d].
\end{array}
\]
If $\Delta'=0$ then $\Delta=0$, $B'=2^B$ and $C'=C/2^B$. Conversely, for $\Delta=0$ and $C=2^B C'$ with integral $C'\ge3$, this output with $\Delta'=0$ is attainable.
\end{lemma}
\begin{proof}
The bracket $[p,t]$ forces $B$ rounds and leaves $x=C'\ge3$, $s=C-C'$ by the checks and conservation of $x+t+s$. With total shortfall $E$,~\eqref{sx:rounds} gives
$d-s=\Delta+E-B$ and $C'\le C2^{E-B}$,
strictly for $E>0$. The bracket $[d]$ forces cancellation of all $d$ against $s$, leaving $K=B-E-\Delta\ge0$ units of $s$. The bracket $[x]$ forces all $C'$ units of $x$ into $t$.

Starting from $x=1,d=0$, the last body runs $K$ times by $[s,d]$. Each repetition at most doubles $x+2d$: the first loop adds at most the entering $x$, and the second preserves the sum. Thus $1\le B'=x_{\rm out}\le2^K$ even with incomplete returns. Each of the $C$ units in $s,x$ at the first bracket contributes four to $p$, so $p=4C$ and
\[
 B'C'\le 2^{B-E-\Delta}C2^{E-B}=C2^{-\Delta}\le C .
\]
This gives $\Delta'=4(C-B'C')\ge0$. Equality forces $\Delta=E=0$, all divisions exact and $B'=2^B$.

Conversely, divide exhaustively in every round. Each quotient is at least three, and the intended final $s=C-C'=(2^B-1)C'\ge B$ suffices for~\eqref{sx:guard} with $W=C$, $P=B$, $\rho=0$. Cancellation leaves $K=B$. Save the quotient and perform $B$ full doublings. All brackets hold and $p=4C=4B'C'$.
\end{proof}

\subsection{Using the triple}
\begin{proof}[Proof of Proposition~\ref{sx:hard}]
From zero set $p=1$ and repeat $(+x,+4d)$ at least three times. Concatenate $H$ copies of the program of Lemma~\ref{sx:step-lemma}, permuting names in the next copy rather than moving the data. Every complete run of these copies satisfying the brackets outputs $I(b,c,\Delta)$ in the final roles $(p,d,x,t,s)$. If $\Delta=0$, backwards induction gives $b=B_H$. Conversely any $c\ge3$ is possible with zero surplus: choose $C_H=c$ and $C_j=B_{j+1}C_{j+1}$ backwards, then take $C_0$ initial repetitions.

Simulate the source registers in $t,s$, offsetting each unit change by the opposite change in $p$, so $p+t+s=b$. For a test of $t$ use the group
$(-x);\,Z(t;s,p);\,Z(t;s,p)$,
interchanging $s,t$ for the other test. Each transfer now debits $d$ by one. From an accepting state allow transfers of $t,s$ back to $p$, followed by any number of the same test groups on $t$. Finally drain only $p$ and require the zero vector.

The target forces all brackets by $z=0$ and exactly $c$ groups by $x=0$. Each group spends at most $4b$ from $d$, yet together they must spend $4bc+\Delta$. Hence $\Delta=0$ and every test is true and restoring by~\eqref{sx:loss}. The source run accepts with register sum at most $b=B_H$. Conversely, choose $c\ge3$ at least the number of source tests, simulate the bounded accepting run, return both registers to $p$ and pad to exactly $c$ groups. Each exact group spends $4b$, so all transfers are enabled and the final drain reaches zero.

In each exponential step the first repeated body preserves $x+t+s$ and the last changes only four of the five counters. The intervening loops are separate components. The simulation preserves $p+t+s$ until the separate final drain. Since $z$ adds no cycle direction, $g_{\rm scc}\le4$. The coefficients of $z$ are $O(H+1)$ and vanish throughout the simulation. For a source program $\mathcal A$ the unit graph has $O((H+1)^2+|\mathcal A|)$ states and edges. The reduction from the unary-height source is polynomial; taking $H$ to be the unary parameter of Lemma~\ref{sx:source} gives an elementary reduction from any language in TOWER.
\end{proof}
\section{Lower bounds in higher dimensions}\label{sec:higher}

Czerwi\'nski et al.~\cite[Theorem~1]{CLLMO24} obtained hardness in dimension $2k+3$ by nesting programs with conserved sums. We prove Theorem~\ref{thm:fixed}\textup{(iii)} in the following form.

\begin{proposition}\label{hi:hard}
For every fixed $k\ge4$, reachability in unary $(2k+1)$-VASS is $\mathcal F_k$-hard under many-one reductions below level $k$, even with $g_{\rm scc}\le2k-1$, signed coordinate unit updates and both endpoint vectors zero.
\end{proposition}

The recursion starts with a six-counter program $P_2$ and adds two counters from $P_i$ to $P_{i+1}$. In $P_2$ we first accumulate a number of divisions in one counter. We then exchange its role with that of the timer, reusing the old timer as the third work counter for division. The error estimate must therefore allow for a nonempty timer. It must also survive arbitrarily many calls of an inner program, even if some quotient remains in a temporary counter.

\subsection{The inductive statement}
Put $m_r=(9^r-1)/4$ for $r\ge0$. The recurrence $m_{r+1}=9m_r+2$ gives $m_r\ge r2^r\ge r(r+1)$ by induction. For $r\ge1$ define
\begin{equation}\label{hi:growth}
 G_2(r)=r+m_r,\qquad G_{i+1}(r)=G_i^{r-1}(2).
\end{equation}
These functions are strictly increasing and $G_i(r)\ge2r$: the induction step gives $G_{i+1}(r)\ge2^r$. The program $P_i$ uses $2i+2$ counters
$a,c,t,b$ and $d_j,h_j$ for $2\le j\le i$.
Write $X=a+t$ and $M_i=X+c+\sum_{j=2}^i d_j$. A completion is \emph{clean} if $d_2,\ldots,d_i$ are all zero on exit. This is a condition on a run, not an instruction.

\begin{lemma}\label{hi:program}
For every $i\ge2$ there is a program $P_i$ preserving $M_i$ on arbitrary inputs. Start it with
\begin{equation}\label{hi:input}
 a=A,\qquad d_i=A(9^B-1)+\Delta,\qquad h_i=B,
\end{equation}
all other counters zero, where $A,B\ge1$ and $\Delta\ge0$. Every clean completion leaves all $h_j=0$ and satisfies
\begin{equation}\label{hi:ineq}
 a,b\ge1,\qquad M_i\ge X9^b .
\end{equation}
Equality in the last bound requires $\Delta=0$ and gives
\begin{equation}\label{hi:exact}
 b=G_i(B),\qquad t=0,\qquad a=A9^{B-b},\qquad c=M_i-a .
\end{equation}
Conversely, if $\Delta=0$ and $9^{G_i(B)-B}\mid A$, a clean completion attaining equality exists.
\end{lemma}

A swap $b\leftrightarrow h_j$ exchanges names in finite control, not counter values by a sequence of transfers. The control records the assignment of $b,h_2,\ldots,h_i$ to physical counters, including on return from a call. None of these counters occurs in $M_i$.

\subsection{The six-counter base}
Write $h=h_2$ and $d=d_2$. Use $D_9(a,t;b)$ with the debits of Section~\ref{sec:six} and add one to $c$ on each test transfer. Thus a transfer changes $d$ by $\delta b-1$ and $c$ by one, and the division update is $(-9t,+a,+8b,+8d)$. Take for $P_2$ the program
\[
\begin{array}{@{}l@{}}
 \bigl( (-h,-d,+c);\ (-b,-a,+t)^*;\ (-t,+a,+9b)^*;\ (+2b) \bigr)^*;\\[2pt]
 b\leftrightarrow h;\quad \bigl( (-h,-d,+c);\ D_9(a,t;b) \bigr)^*;\\[2pt]
 (-b,-d,+c)^*;\quad \langle a\ge1\rangle;\quad \langle b\ge1\rangle .
\end{array}
\]
Every update preserves $M_2=a+t+c+d$, taking a check together with its refund. In particular, a test transfer changes $a+t$ by $-\delta b$. The first line preserves $X=a+t=A$ and the division rounds preserve $W=X+b$.

\paragraph*{Forcing the two loop counts}
Let $r$ count the first-line rounds, $q=B-r$ the unused time, and $p$ the number of division rounds. In a first-line round $b+9t$ grows to at most nine times its old value plus two: each execution of the first inner loop adds eight and consumes a unit of the old $b$, and the second loop preserves $b+9t$. Thus before the swap $b+9t\le m_r$. The swap gives $b=q$ and $h\le m_r$, so $p\le m_r$. Write $m=m_B$ and $g=m-p$. The identity $m=m_r+9^r m_q$ gives
\begin{equation}\label{hi:counts}
             g\ge 9^r m_q\ge (4p+1)q .
\end{equation}

At the swap $X=A$ (including any remaining $t$), $W=A+q$ and $d-b=4Am+\Delta-r-q$. Apply~\eqref{sx:rounds} with $P=p$, $y=b$ and total shortfall $E$. The final cancellation preserves $d-b$, so at a clean exit $d=0$ and the final value $f$ of $b$ satisfies
\begin{equation}\label{hi:balance}
          f=r+p+(4p+1)q-4Ag-E-\Delta .
\end{equation}
Also $X_{\rm out}\le A9^{E-p}$, strictly if $E>0$. If $g\ge1$, then~\eqref{hi:counts} and~\eqref{hi:balance} imply
\[
  9\le X_{\rm out}9^f\le A9^{r-3Ag}\le9^{r-2Ag} .
\]
Hence $r-1\ge2Ag$. But in the last first-line round the first inner loop runs at most $A$ times, so $p\le m_{r-1}+8A+2$. Since $m\ge9m_{r-1}+2$, this gives $m_{r-1}\le A+g/8<2Ag\le r-1$, a contradiction.

Thus $p=m$, $q=0$ and the timer finishes at zero. Substituting $f=B+m-E-\Delta$ gives
$X_{\rm out}9^f\le A9^{B-\Delta}\le A9^B+\Delta=M_2$.
Equality forces $E=\Delta=0$. All divisions are exact, so $t=0$ at exit and~\eqref{hi:exact} holds.

Conversely let $\Delta=0$ and $9^m\mid A$. In growth round $j$ execute both inner loops $m_{j-1}$ times, obtaining $b=m_j$ and restoring $a=A$, $t=0$. There is enough $a$ since $A\ge9^m>m$. After $B$ rounds the swap gives $h=m$, $b=0$ and $d=4Am-B$. Divide exactly $m$ times. Even the last round starts with at least nine units. The final $b$ before cancellation is $A-A/9^m\ge9^m-1\ge B+m$. Thus~\eqref{sx:guard} applies with $W=A$, $P=m$, $\rho=B$. Cancel all of $d$, leaving $b=B+m$. This proves Lemma~\ref{hi:program} for $i=2$.

\subsection{Adding two counters}
Assume Lemma~\ref{hi:program} for $P_i$. With $D=d_{i+1}$ and $h=h_{i+1}$, take for $P_{i+1}$ the program
\[
\begin{array}{@{}l@{}}
 (-h,+2b);\quad (-9a,+9t)^*;\quad (-9t,+a,+80c,-72D)^*;\\[2pt]
 \bigl( (-h);\ (a\to t)^*;\ (-t,+9a,-8D)^*;\ (-c,+9d_i,-8D)^*;\ (b\leftrightarrow h_i);\ P_i \bigr)^* .
\end{array}
\]
The first line is one step and each repetition of the second line is a further step. Every update preserves $M_{i+1}=M_i+D$. Each step multiplies $M_i$ by at most nine. In the first step every nine units taken from $t$ bring in $72$ from $D$. In a repeated step only the entering $a+t$ and $c$ can bring in eight extra units each, and the call preserves $M_i$ even on arbitrary inputs. Thus the factor is strictly less than nine if any $d_j$ with $j\le i$ was positive at the start of a repeated step.

From~\eqref{hi:input} at level $i+1$ there are at most $B$ steps. A clean exit requires $D=0$, hence
$A9^B+\Delta=(M_i)_{\rm out}\le A9^B$.
It follows that $\Delta=0$, all $B$ steps occur, $h$ finishes at zero and every step attains factor nine. Every call is clean: otherwise the next factor is too small, or the last exit is not clean. This argument does not require the calls to have inputs of the form~\eqref{hi:input}.

The first full step leaves $a=A/9$, $c=80A/9$, $b=2$ and all other inner counters zero. Thus $M_i=X9^b$. Suppose after a step that $R=b\ge1$, $a\ge1$, all inner $d_j,h_j$ are zero and $M_i=X+c\ge X9^R$. To attain factor nine in the next step, all of $X$, including any old $t$, and all of $c$ must be processed. Thus the call starts with $t=c=0$ and, in terms of the values before the step,
\[
 a_{\rm call}=9X,\qquad (d_i)_{\rm call}=9c=(9X)(9^R-1)+9(M_i-X9^R).
\]
Swapping $b,h_i$ gives exactly~\eqref{hi:input} with parameters $9X,R$ and surplus $9(M_i-X9^R)$. The call is clean, so the same conditions hold on return. Equality requires the incoming surplus to be zero, hence a strict inequality persists through every later call. At the last step $M_{i+1}=M_i$, proving~\eqref{hi:ineq} at the new level.

If equality holds at the end, it holds after each step. Since $M_i=A9^j$ after step $j$, the first step and~\eqref{hi:exact} for the calls give
$b=R_j:=G_i^{j-1}(2)$, $t=0$ and $a=A9^{j-R_j}$.
In particular $R_B=G_{i+1}(B)$. Conversely, $R_j-j$ is nondecreasing since $G_i(R)\ge R+1$. Thus $9^{R_B-B}\mid A$ suffices for the first division by nine and for every subsequent call: at step $j\ge2$ its input $9X=A9^{j-R_{j-1}}$ is divisible by $9^{R_j-R_{j-1}}$. With $\Delta=0$ the debits of $D$ are $8A9^{j-1}$ in step $j$, summing to the initial $A(9^B-1)$, so every prefix is enabled. Taking the equality runs of the calls proves the converse and completes the induction.

\subsection{Forcing equality by the simulation}
\begin{proof}[Proof of Proposition~\ref{hi:hard}]
Fix a positive parameter $N$. Use $P_k$ with $B=N$, $\Delta=0$. Omit $h_k$ by writing out the first step and exactly $N-1$ repeated steps, dropping their decrements of $h_k$. These are precisely the paths on which $h_k$ runs from $N$ to zero. From the zero vector initialise by
$(+a,+(9^N-1)d_k)^+$.
This chooses $A\ge1$ in~\eqref{hi:input}. Freeze all $d_j$ after the program, so the zero target forces a clean exit. Write $M_*=M_k$, $b_0=b$ and $L_0=a+t$ at this exit, allowing $t$ to be positive.

Use $x=h_2,y=h_3$ as the two source registers. Both are present since $k\ge4$ and zero by Lemma~\ref{hi:program}. Offset their unit changes by opposite changes in $a$. Until the final drain, $L=a+x+y+t$ satisfies $L+c=M_*$. For a test of $x$ use
\[
\begin{array}{@{}l@{}}
 (-b);\quad (-a,-2c,+3t)^*;\quad (-y,-2c,+x,+2t)^*;\\[2pt]
 \phantom{(-b);\quad}(-t,-2c,+3a)^*;\quad (-x,-2c,+y,+2a)^* ,
\end{array}
\]
interchanging $x,y$ to test $y$. The first two loops increase $L$ by at most $2(a_{\rm in}+y_{\rm in})$, since each iteration consumes one of these units. Thus they multiply $L$ by at most three, as do the last two loops with $t,x$ in place of $a,y$. A factor of nine requires $x=t=0$ initially, exhaustion of $a,y$ in the first half and of $t,x$ in the second. This restores both registers and leaves $t=0$.

From an accepting state allow transfers of $x,y$ to $a$ and then any number of tests of $x$. Finally drain only $a$. Write $L_{\rm end}$ for the value of $L$ immediately before this drain. The zero target requires exactly $b_0$ tests and $c=0$ by then. Thus
\[
 M_*=L_{\rm end}\le L_0 9^{b_0}\le M_*,
\]
where the last bound is~\eqref{hi:ineq}. Equality forces~\eqref{hi:exact}, so $b_0=G_k(N)$ and the simulation started with $t=0$. Every test was true and restoring. Hence the source program accepts with at most $G_k(N)$ tests.

Conversely, given such an accepting run, take $A=Q9^{G_k(N)-N}$ with $Q$ larger than the maximum register sum. The equality run starts the simulation with $a=Q$ and $c=L(9^b-1)$. Exact tests preserve this relation, since each spends $8L$ from $c$, multiplies $L$ by nine and decrements $b$. The debit is available whenever $b\ge1$ at test entry. At source instruction boundaries $t=0$ and $L\ge Q$, so $a$ suffices for every simulated increment. Return both registers to $a$ and pad to exactly $G_k(N)$ tests. Then $b=c=0$ and draining $a$ reaches the target.

\paragraph*{Choice of $N$}
For all $i\ge2$ and $z\in\N$ we claim
\[
 G_i\bigl(2(z+1)\bigr)\ge 2\bigl(F_i(z)+1\bigr).
\]
For $i=2$ this follows from $m_r\ge r2^r$ and $F_2(z)+1=(z+1)2^{z+1}$. By~\eqref{hi:growth}, $G_{i+1}(2(z+1))$ iterates $G_i$ exactly $2z+1$ times from two. The first $z$ iterations reach at least $2\cdot2^z\ge2(z+1)$. By the induction hypothesis the remaining $z+1$ reach at least $2(F_i^{z+1}(z)+1)$, as required. For the parameter $s$ of Lemma~\ref{sx:source} take $N=2(s+1)$. The allowance suffices on positive inputs and no increase of it can help on negative inputs.

\paragraph*{Size and rank}
Omitting $h_k$ leaves $2k+1$ counters. Each unrolled copy of $P_{k-1}$ has private control. The assignment of the timer names has only constantly many possibilities for fixed $k$ and never changes the set of counters in $M_{k-1}$. A closed walk meeting its interior stays there, uses at most $2k$ counters and preserves $M_{k-1}$. The connecting loops are separate components and the simulation uses only six counters. Thus $g_{\rm scc}\le2k-1$. Only the initial loop has a nonconstant update. Let $n_0$ be the input word length and $m$ the number of source instructions. After the unit expansion of Section~\ref{sx:conventions} the total number of states and edges is $R=O_k(9^N+N+m)$. The bit length including state names is $O_k(R\log(2+R))$. By Lemma~\ref{sx:source}, $s+m+n_0\le F_{k-1}^c(n_0)$ for a constant $c$ depending on the fixed decider and $k$. Writing the graph therefore takes time at most $F_{k-1}^{c+O(1)}(n_0)$. Neither $G_k(N)$ nor the chosen $A$ is written into the instance.
\end{proof}
\section{Conclusion and open problems}\label{sec:conclusion}
With binary data, the least number of counters that can force doubly exponential length is four. The least bound on SCC dimension that permits non-elementary decision complexity is also four. These thresholds concern different parameters: reachability with four counters is in EXPSPACE.

\paragraph*{Four counters}
Is binary $4$-VASS reachability PSPACE-complete? The doubly exponential lower bound on length precludes a direct extension of the bounded-length search for three counters. It does not rule out a polynomial-space algorithm that represents large intermediate configurations implicitly.

\paragraph*{Five counters}
Is reachability in $5$-VASS elementary? A positive answer would make six the least physical dimension admitting non-elementary complexity. The five-counter lower bound uses binary updates, whereas the six-counter construction already works with unit updates.

\paragraph*{Higher dimensions}
For $k\ge4$, can one obtain $\mathcal F_k$-hardness with $2k$ counters and two prescribed configurations? Conversely, can one lower the upper index $d-2$ by accounting for several successive rank decreases together? The distinction between the dimension of a cycle space and the freedom to choose its translate suggests studying which changes of translate are possible along a single run.

\section*{Disclosure of AI assistance}
Generative AI helped us edit the text, check references, close gaps in the proofs, and write scripts to test finite examples. We reviewed the revisions and code before adopting them.

\end{document}